\documentclass[a4paper,11pt]{article}
\usepackage{graphicx}
\usepackage{amsfonts}
\usepackage{physics,amsmath}
\usepackage{amssymb}
\usepackage{mathtools}
\usepackage{colortbl}
\usepackage{cite}
\usepackage{here}
\usepackage{hyperref}
\usepackage{mathrsfs}
\usepackage{algpseudocode}
\usepackage{xcolor}
\usepackage[normalem]{ulem}
\usepackage{comment}
\usepackage{threeparttable}
\usepackage{adjustbox}
\usepackage{soul}

\numberwithin{equation}{section}
\usepackage[left=2cm,right=2cm,top=3.5cm,bottom=3.5cm]{geometry}

\allowdisplaybreaks[1]
\definecolor{ceruleanblue}{rgb}{0.0, 0.2, 0.6}
\hypersetup{
	colorlinks=true,
	linkcolor=ceruleanblue,
	filecolor=ceruleanblue,
	urlcolor=ceruleanblue,
	citecolor=ceruleanblue,
}

\newcommand{\de}{{\rm d}}
\definecolor{midblue}{rgb}{0,0,0.5}

\newcommand{\be}{\begin{equation}}  
\newcommand{\ee}{\end{equation}}
\newcommand{\bem}{\begin{bmatrix}}
\newcommand{\eem}{\end{bmatrix}}
\newcommand{\Mpl}{M_{\rm Pl}}

\newcommand{\mJ}{\mathcal{J}}

\newcommand{\mQ}{\mathcal{Q}}

\newcommand{\Ms}{M_*}

\newcommand{\dK}{\delta K}
\newcommand{\dN}{\delta N}
\newcommand{\Kb}{\bar K}

\newcommand{\sib}{\bar\sigma}
\newcommand{\rb}{\bar r}
\newcommand{\pKtwo}{\delta\mathcal K_2}
\newcommand{\Dz}{\Delta z}
\newcommand{\DK}{\Delta K}
\newcommand{\Dsig}{\Delta\sigma}
\newcommand{\DR}{\Delta R}
\newcommand{\Dr}{\Delta r}
\newcommand{\DKtwo}{\Delta\mathcal K_2}
\newcommand{\DKthree}{\Delta\mathcal K_3}
\newcommand{\DGtwo}{\Delta\mathcal G_2}
\newcommand{\DKKtl}{\Delta K^{\langle\mu}_\rho\,\Delta K^\rho_{\nu\rangle}}

\newcommand{\Ktwo}{{\cal K}_2}
\newcommand{\Kthree}{{\cal K}_3}
\newcommand{\Gtwo}{{\cal G}_2}
\newcommand{\R}{{}^{(3)}\!R}
\newcommand{\barKtwo}{\bar {\cal K}_2}
\newcommand{\barKthree}{\bar {\cal K}_3}
\newcommand{\barGtwo}{\bar {\cal G}_2}
\newcommand{\barR}{{}^{(3)}\!\bar R}
\newcommand{\mGtwo}{m_{{\cal G}_2}}
\newcommand{\Rfour}{{}^{(4)}\!  R}
\newcommand{\Rfourcal}{{}^{(4)}\!  {\cal R}}

\newcommand{\bRfourcal}{{}^{(4)}\!  \bar  {\cal R}}
\newcommand{\fourR}{{}^{(4)}\!{\cal R}}

\date{\today}

\begin{document}

\begin{flushright} {\footnotesize RESCEU-34/26, YITP-26-176, IPMU26-0040}  \end{flushright}

\begin{center}
\LARGE{\bf Effective Field Theory of Compact Objects\\
with Timelike Scalar Profile 
}
\\[1cm] 

\large{Shinji Mukohyama$^{\,\rm a, \rm b, \rm c}$, Filippo Vernizzi$^{\,\rm d, \rm a}$, and Vicharit Yingcharoenrat$^{\,\rm e, \rm c}$}
\\[0.5cm]

\small{
\textit{$^{\rm a}$
Research Center for the Early Universe (RESCEU), Graduate School of Science, The University of Tokyo,
Hongo 7-3-1, Bunkyo-ku, Tokyo 113-0033, Japan}}
\vspace{.2cm}

\small{
\textit{$^{\rm b}$
Center for Gravitational Physics and Quantum Information, Yukawa Institute for Theoretical Physics, 
\\ Kyoto University, 606-8502, Kyoto, Japan}}
\vspace{.2cm}

\small{
\textit{$^{\rm c}$
Kavli Institute for the Physics and Mathematics of the Universe (WPI), The University of Tokyo Institutes for Advanced Study (UTIAS), The University of Tokyo, Kashiwa, Chiba 277-8583, Japan}}
\vspace{.2cm}

\small{
\textit{$^{\rm d}$
Universit\'e Paris-Saclay, CNRS, CEA, Institut de Physique Th\'eorique, 91191 Gif-sur-Yvette, France}}
\vspace{.2cm}

\small{
\textit{$^{\rm e}$
Center of Excellence in High Energy Physics, Department of Physics, Faculty of Science, Chulalongkorn University, Pathumwan, Bangkok 10330, Thailand}}
%\vspace{.2cm}
\end{center}

\vspace{0.2cm} 

\begin{abstract}\normalsize
We formulate the effective field theory of perturbations around compact objects, such as neutron stars and black holes, in scalar-tensor theories with a timelike scalar profile.
In the unitary gauge the scalar background spontaneously breaks time diffeomorphisms, and invariance under the residual spatial diffeomorphisms on an inhomogeneous background imposes consistency relations among the EFT coefficients.
We show that the tadpole coefficients resum the entire tower of operators of the EFT of dark energy, evaluated on the background deviation from cosmology.
For spherically symmetric backgrounds, a prescribed metric, scalar profile and matter distribution fix the EFT governing perturbations up to at most two free functions in GLPV theories, and none in quartic Horndeski theories, except on degenerate backgrounds.
Imposing cosmological boundary conditions on the consistency relations, we derive Vainshtein screening around de Sitter in cubic Horndeski theory directly from the tadpole sector, and find that EFT coefficients governing perturbations are strongly enhanced in the screened region, while the metric potentials remain weak.
Our framework enables us to consistently incorporate the local strong-gravity system and the global cosmological background into a single EFT. Demonstrated here for a two-level configuration, it is extendable to nested multiscale hierarchies.
The EFT thus provides a model-independent approach for testing gravity beyond general relativity in the vicinity of compact objects.

\end{abstract}

\vspace{0.3cm} 

\vspace{2cm}

\newpage
{
\hypersetup{linkcolor=black}
\tableofcontents
}

\flushbottom

\vspace{1cm}

\newpage
%	Introduction
%%%%%%%%%%%%%%%%%%%%%%%%%%%%%%%%%%%%%%%%%%%%%%%%%%%%%%%%%%%%%%%%%%%%%%%%%%%%%%%%%%%%
%%%%%%%%%%%%%%%%%%%%%%%%%%%%%%%%%%%%%%%%%%%%%%%%%%%%%%%%%%%%%%%%%%%%%%%%%%%%%%%%%%%%
\section{Introduction}
\label{sec:intro}
Compact objects such as black holes and neutron stars provide powerful laboratories for testing gravity in the strong-field regime.
This has become particularly evident with the rapidly growing catalogue of gravitational-wave events from compact binary coalescences observed by the LIGO--Virgo--KAGRA Collaboration, see e.g.~\cite{LIGOScientific:2026wfs,LIGOScientific:2025brd,LIGOScientific:2025rid,LIGOScientific:2021qlt}.
While the observations to date are broadly consistent with general relativity (GR), it remains both theoretically and phenomenologically important to investigate possible deviations from GR that can be tested with current and future observations, and potentially constrained or ruled out.
See \cite{Koyama:2015vza,Ferreira:2019xrr} for reviews of tests of modified gravity theories. 
This motivates the development of a unifying framework for describing theories beyond GR and parametrizing their effects systematically in the vicinity of compact objects, while allowing for a connection to physics on cosmological scales.
The effective field theory (EFT) approach provides precisely such a framework: given a specific symmetry-breaking pattern and set of physical degrees of freedom, it captures the most general dynamics of perturbations around a fixed background, enabling model-independent predictions.

The EFT of cosmological perturbations was originally formulated in the context of inflation \cite{Cheung:2007st} (see also \cite{Creminelli:2006xe,Piazza:2013coa}), as a generalization of the EFT of ghost condensation \cite{Arkani-Hamed:2003pdi,Arkani-Hamed:2003juy} to a Friedmann--Lema\^{\i}tre--Robertson--Walker (FLRW) background, and was subsequently extended to dark energy (DE) \cite{Gubitosi:2012hu,Gleyzes:2013ooa,Gleyzes:2014rba,Gleyzes:2015pma,Bloomfield:2012ff}. 
The key idea is that a time-dependent scalar background, $\bar{\phi}(\tau)$ with $\tau$ being a time direction, spontaneously breaks the time diffeomorphism invariance. Working in the so-called unitary gauge, where the scalar fluctuation is set to zero ($\delta\phi = 0$), the EFT action can then be constructed systematically as the most general action invariant under the residual spatial diffeomorphisms.\footnote{Note that different symmetry breaking patterns lead to different EFTs. For example, in solid inflation \cite{Endlich:2012pz}, the scalar background spontaneously breaks spatial diffeomorphisms while preserving time-translation symmetry. 
See also \cite{Aoki:2021wew} for the EFT formulation of vector-tensor theories on cosmological backgrounds as a generalization of gauged ghost condensation~\cite{Cheng:2006us} to a FLRW background, and \cite{Aoki:2023bmz} for its extension to arbitrary backgrounds.}
It is worth emphasizing that this EFT accommodates the scalar-tensor theories commonly studied in the literature, including Horndeski theory \cite{Horndeski:1974wa}, beyond-Horndeski theories \cite{Gleyzes:2014dya,Gleyzes:2014qga}, also known as the Gleyzes--Langlois--Piazza--Vernizzi (GLPV) theories, and degenerate higher-order scalar-tensor (DHOST) theories \cite{Langlois:2015cwa,Crisostomi:2016czh,BenAchour:2016fzp}. See \cite{Langlois:2018dxi,Kobayashi:2019hrl} for comprehensive reviews.
More recently, the EFT with a timelike scalar profile was further generalized to arbitrary backgrounds in \cite{Mukohyama:2022enj,Mukohyama:2022skk}.\footnote{See \cite{Hui:2021cpm} for an EFT of perturbations with spacelike scalar profile around black hole backgrounds and \cite{Mukohyama:2025jzk} for its generalization to arbitrary backgrounds.} 
See also \cite{Khoury:2022zor} for the shift-symmetric formulation of the EFT. 
 On such generic backgrounds, the inhomogeneous background is not invariant under spatial
diffeomorphisms, and individual terms of the expansion break them explicitly.
Therefore, a set of consistency relations among the EFT coefficients must be imposed to ensure that the resulting EFT action is invariant under the spatial diffeomorphism.  
It is worth mentioning that linear black hole perturbations within this EFT, in both the odd- and even-parity sectors, have been studied extensively, together with their associated observables such as quasinormal-mode frequencies and tidal Love numbers \cite{Mukohyama:2022skk,Mukohyama:2023xyf,Barura:2024uog,Mukohyama:2024pqe,Mukohyama:2025owu}. 
Since the EFT assumes that the scalar-field gradient is everywhere non-vanishing and timelike, the scalar field can naturally be associated with dark energy on cosmological scales.
The EFT therefore provides a unified framework for describing perturbations across a wide range of scales, from cosmology down to the vicinity of compact objects such as black holes and neutron stars.\footnote{This EFT may break down at sufficiently small scales, such as those near black holes, where the relevant physics is described by a different EFT. Consistently connecting the EFTs valid in different regimes then requires a matching procedure or a UV completion.}
In this sense, one can potentially acquire some information about dark energy from observations of black holes and neutron stars.

Modifying gravity on cosmological scales by introducing additional degrees of freedom can generally lead to conflicts with solar-system experiments and astrophysical tests if the resulting modifications persist down to smaller scales.
To reconcile these modifications with local constraints on gravity, one typically invokes a screening mechanism that suppresses the fifth force mediated by the extra field within a certain distance from a source.
Several screening mechanisms have been proposed in the literature, such as the Vainshtein mechanism \cite{Vainshtein:1972sx,Babichev:2013usa}, chameleon screening \cite{Khoury:2003aq}, and k-mouflage \cite{Babichev:2009ee}, which differ in the type of nonlinear self-interactions of the scalar field responsible for the screening.
Within the EFT of dark energy in the presence of matter, it has been shown that, once higher-derivative operators are included, the Vainshtein mechanism operates outside matter sources but can be partially broken inside them \cite{Kobayashi:2014ida,Cusin:2017mzw,Crisostomi:2017lbg,Langlois:2017dyl,Dima:2017pwp,Takadera:2025oyf}.\footnote{This partial breaking arises from the presence of the beyond-Horndeski parameter $\alpha_{\rm H}$ or the DHOST parameter $\beta_1$. See \cite{Crisostomi:2019yfo,Hirano:2019scf} for further discussion.} 
See also \cite{Kobayashi:2025bdh} for an analysis of the gravitomagnetic tidal Love numbers of relativistic stars in partially screened scalar-tensor theories.
Note, however, that most studies to date assume a spherically symmetric scalar profile and adopt the quasi-static approximation.
%\footnote{For recent work going beyond spherical symmetry in DHOST theories and the EFT of dark energy, see \cite{Kobayashi:2026mnz} and references therein.}
All these known examples therefore motivate us to develop the EFT of perturbations around compact objects, which incorporates screening mechanisms directly into the EFT coefficients.

Building on \cite{Mukohyama:2022enj}, in this paper we develop the EFT of compact objects for generic
backgrounds and establish three main results. First, using the background equations and the
consistency relations, we show that a given background solution for the metric, scalar field and
matter fixes the quadratic action up to a few free functions that we identify. Second, we relate
the EFT of compact objects to the EFT of dark energy: the background coefficients of the former resum the
nonlinear interactions of the scalar field and its derivatives, which are responsible for
screening. The consistency relations fix how these coefficients vary along the background, and at
large distances they reduce to those of the EFT of dark energy, which supplies their
boundary values. Third, starting from these background coefficients, we show that screening solutions can be
derived directly from the background equations of the EFT of compact objects. We illustrate this with the
Vainshtein mechanism around de Sitter in cubic Horndeski theories. Inside the Vainshtein radius, some EFT coefficients are strongly enhanced by the large background extrinsic curvature, even though the metric potentials remain small.

In particular, in Sec.~\ref{sec:EFTCO}, we briefly review the formulation of this EFT and its extension to compact objects, with particular emphasis on the consistency relations among the EFT parameters required by spatial diffeomorphism invariance.
In Sec.~\ref{sec:reconstruction}, focusing on spherically symmetric backgrounds, we follow the EFT logic: given a metric, scalar profile and matter distribution, we determine how much freedom is left in the action governing perturbations around them.
We then derive the independent tadpole cancellation conditions in the quasi-static limit. 
In Sec.~\ref{sec:DEconnection}, we establish the connection between the EFT of dark energy and the EFT of compact objects, taking into account deviations of compact-object backgrounds from the FLRW background, and show that each tadpole coefficient resums an entire tower of operators of the EFT of dark energy.
In Sec.~\ref{sec:application}, we apply our EFT to cubic Horndeski theory and derive the corresponding master equation governing screening by using the tadpole cancellation conditions and the consistency relations subject to cosmological boundary conditions.
In the subhorizon, weak-field limit the resulting equation reduces to the standard
cubic-Vainshtein equation, and outside the Vainshtein radius it reproduces the linear
quasi-static result of the EFT of dark energy.
Finally, we draw our conclusions and discuss future directions in Sec.~\ref{sec:conc}.

Technical details are collected in the appendices.
In App.~\ref{app:GLPV}, we derive the EFT coefficients of the compact-object EFT for covariant GLPV theories, which shows explicitly how their tensor structures are inherited from the background.
App.~\ref{app:einstein} collects useful formulae, including the geometric quantities of a static background in an arbitrary radial parametrization.
In App.~\ref{app:examples}, we demonstrate the EFT reconstruction with three explicit examples: a cubic-Galileon relativistic star, a quartic Horndeski model and a quartic beyond-Horndeski star.
Lastly, in App.~\ref{app:dictionary}, we provide the quadratic-sector dictionary of Sec.~\ref{sec:GLPVdict} and introduce the $\alpha$-parametrization.
%%%%%%%%%%%%%%%%%%%%%%%%%%%%%%%%%%%%%%%%%%%%%%%%%%%%%%%%%%%%%%%%%%%%%%%%%%%%%%%%%%%%
\section{Effective field theory of compact objects}
\label{sec:EFTCO}

The EFT of dark energy \cite{Gubitosi:2012hu,Gleyzes:2014rba} describes the most general
dynamics of perturbations around a \emph{cosmological} background, for a scalar field with a
timelike gradient. Around a compact object this description is in general impractical: in
theories equipped with a screening mechanism the scalar field near the object enters a
nonlinear regime, where the deviations of the low-energy operators from their cosmological
values are of order one, even though the metric potentials may remain weak. The perturbations
of a screened object---its tidal response, its oscillation modes, the radiation it emits---are therefore governed by an effective theory expanded around the \emph{inhomogeneous}
background of the object itself. 

In this section we construct this theory, following
\cite{Mukohyama:2022enj,Mukohyama:2022skk}: we work in the unitary gauge, keep the background
completely arbitrary (it need not be spherically symmetric nor static at this stage), and
organize the action in powers of perturbations around it. The key  result from \cite{Mukohyama:2022enj,Mukohyama:2022skk} is that
the coefficients of this expansion are not independent: the residual spatial diffeomorphisms
tie the gradients of the coefficients of the linear (tadpole) operators to the coefficients of
the quadratic ones (Sec.~\ref{sec:CR}). This structure is what will allow us, in the following
sections, to connect the EFT of the compact object to the EFT of dark energy and to describe screened
solutions.

\subsection{The action}
\label{sec:theaction}

We consider scalar-tensor theories in which the scalar field $\phi$ has a timelike gradient
everywhere in the region of interest. We can then choose the time coordinate $\tau$ so that $\tau=const$ hypersurfaces coincide with the uniform-$\phi$ slicing,
\be
\phi = \bar \phi ( \tau) \; ,
\ee
where $\bar \phi (\tau)$ is a fixed monotonic function of $\tau$. This choice, known as the \emph{unitary gauge}, fixes the time diffeomorphisms completely, while
spatial diffeomorphisms, $x^i \to \tilde x^i(\tau, x^j)$, remain unbroken. The geometric
objects available to build the action are those of the ADM decomposition adapted to the
$\tau$-slicing: the normal vector
\be
n_\mu = -\frac{\nabla_\mu \phi}{\sqrt{-X}} = -\frac{\delta^\tau_\mu}{\sqrt{-z}} \;, \qquad
z \equiv g^{\tau\tau}  \;,
\ee
with $X = g^{\mu\nu}\partial_\mu\phi\partial_\nu\phi$, the induced metric
$h_{\mu\nu} = g_{\mu\nu} + n_\mu n_\nu$, the extrinsic curvature
$K^\mu_\nu = h^{\mu\rho}h^\sigma_\nu \nabla_\rho n_\sigma$ and its trace $K$, the intrinsic
curvature $\R^\mu_\nu$ of the slices, together with explicit functions of $\tau$. 
We collectively denote the building blocks by
\be
y^A = \big( z, K^\mu_\nu, \R^\mu_\nu \big) \;,
\ee
so that the most general action can be written as
\be\label{eq:gen_uni_eft}
S= \int {\rm d}^4 x \sqrt{-g}\, {\cal L} (\tau, y^A) \;.
\ee
By construction, this action is manifestly invariant under spatial diffeomorphisms and applies to generic background geometries.

Let us now define the perturbations of $y^A$ as follows:
\be\label{eq:pert_uni_gen}
\delta y^A \equiv y^A - \bar y^A(\tau, x^i)\;,
\ee
where the background $\bar y^A(\tau ,x^i)$ is left \emph{unspecified}: in particular it is not assumed to be homogeneous, and the background values are denoted with a bar. 
Substituting the perturbations (\ref{eq:pert_uni_gen}) into Eq.~(\ref{eq:gen_uni_eft}) and expanding to second order about the background $\bar y^A(\tau,x^i)$, we obtain 
\begin{align}
{\cal L} (\tau, y^A) &= \bar{\cal L} + \frac{\partial \bar {\cal L}}{\partial y^A}\, \delta y^A
+ \frac12  \frac{\partial^2 \bar {\cal L}}{\partial y^A \partial y^B}\, \delta y^A \delta y^B + {\cal O}(\delta y^3) \nonumber \\
&= \left( \bar {\cal L} - \bar {\cal L}_A\, \bar y^A \right)
+ \bar {\cal L}_A\, y^A
+ \frac12  \bar {\cal L}_{AB}\, \delta y^A \delta y^B + {\cal O}(\delta y^3) \;,
\label{eq:Taylor}
\end{align}
where in the second line we have used the notation $\bar {\cal L}_A \equiv (\partial {\cal L}/\partial y^A)_{\rm bkg}$, $\bar {\cal L}_{AB} \equiv (\partial {\cal L}/\partial y^A\partial y^B)_{\rm bkg}$,  and  we have replaced $\delta y^A$ with $y^A - \bar{y}^A$ for terms linear in $\delta y^A$. 
Since the Taylor coefficients depend on both $\tau$ and $x^i$, each term of the expansion breaks spatial diffeomorphisms explicitly; the invariance of the full action \eqref{eq:gen_uni_eft} is encoded in consistency relations among them \cite{Mukohyama:2022enj,Mukohyama:2022skk}, discussed in Sec.~\ref{sec:CR}.

So far, we have not specified a particular covariant theory, and the above formulation is general enough to accommodate a broad class of scalar-tensor theories. 
As a concrete example, we consider the unitary-gauge EFT action corresponding to GLPV theories \cite{Gleyzes:2014dya,Gleyzes:2014qga}, expanded to second order in perturbations, which takes the form\footnote{See \cite{Mukohyama:2022skk} for an extension to  the shift- and reflection-symmetric subclass of quadratic higher-order scalar-tensor theories.}
\begin{align}
S = \int {\rm d}^4x& \sqrt{-g}\bigg[ \frac{\Ms^2}{2} f(x)  \Rfourcal - \Lambda(x) - c(x) z 
- \beta(x) K - \alpha^\mu_\nu(x) \sigma^\nu_\mu - \gamma^\mu_\nu(x)\, r^\nu_\mu
\nonumber\\
&+ \frac12 m_2^4(x) \delta z^2
+ \frac12 M_1^3(x)\,\delta z \delta K + \frac12\lambda_1(x)^\nu_\mu\,\delta z \delta K^\mu_\nu  
+ \frac12 \mu_1^2(x)\,\delta z \delta \R  \nonumber\\
&+ \frac12 \mu_2^2 (x)^\nu_\mu\,\delta z \delta \R_\nu^\mu 
- \frac12 m_4^2(x) \delta \Ktwo -  \mGtwo(x) \delta \Gtwo
+ \hat \lambda^\mu_\nu (x) \big( \delta K \delta K_\mu^\nu - \delta K_\mu^\rho \delta K_{\rho}^\nu \big)  
\bigg] \;,
\label{eq:MY}
\end{align}
where we have introduced the 4d Ricci scalar with the boundary term subtracted,
%Following \cite{Mukohyama:2022enj,Mukohyama:2022skk}, it is convenient to define the boundary-subtracted four-dimensional Ricci scalar
\be
\Rfourcal \equiv \R  - K^2 + K^\mu_\nu K^\nu_\mu  =  \Rfour  + 2 \nabla_\mu(n^\nu \nabla_\nu n^\mu - K n^\mu)\;,
\label{fourRicci}
\ee
with $\Rfour$ being the standard 4d Ricci scalar.
Note that on a generic background the EFT coefficients in Eq.~(\ref{eq:MY}) are in general functions of both $\tau$ and $x^i$, i.e., $x \equiv (\tau, x^i)$. 
For convenience, we have also defined the traceless tensors $\sigma^\mu_\nu$ and $r^\mu_\nu$ in Eq.~(\ref{eq:MY}) as
\be
\sigma^\nu_\mu \equiv K^\nu_\mu - \frac13 h^\nu_\mu K \;, \qquad r^\nu_\mu \equiv \R^\nu_\mu - \frac13 h^\nu_\mu \R \;. \qquad
\ee
Notice that on a FLRW background both $\bar{\sigma}^\mu_\nu$ and $\bar{r}^\mu_\nu$ identically vanish. 
Moreover, we have defined the quadratic operators as 
\begin{align}
\delta \Ktwo \equiv \delta K^2-\delta K^\mu_\nu\delta K^\nu_\mu  \;, \qquad
\delta \Gtwo \equiv \delta K^\mu_\nu \delta \R^\nu_\mu - \frac12 \delta K \delta \R \;.
\end{align}
We provide a detailed derivation of all EFT operators corresponding to GLPV theories on a generic background, up to second order in perturbations, in App.~\ref{app:GLPV}. 
We now discuss several key features of the action (\ref{eq:MY}).

The first line is the \emph{tadpole sector}: unlike those in the other lines, each operator in this sector, when multiplied with $\sqrt{-g}$, contains terms linear in $\delta y^A$, and their coefficients
$\{f, \Lambda, c, \beta, \alpha^\mu_\nu, \gamma^\mu_\nu\}$ are functions of
$x = (\tau, x^i)$. 
Varying the tadpole sector yields the background equations---the so-called \emph{tadpole cancellation conditions}---, which remove the terms linear in $\delta y^A$; solved on a given matter distribution, they determine the background of the object, as we will study in Sec.~\ref{sec:reconstruction}. 
Conversely, once the background configuration is specified, the tadpole coefficients are fixed by the background equations of motion. Furthermore, as we will show in Sec.~\ref{sec:CR}, the tadpole coefficients are related to the quadratic coefficients through the consistency relations.
Note that around a cosmological background the tadpole coefficients depend on $\tau$ only, $\alpha^\mu_\nu$, $\gamma^\mu_\nu$ and the
tensorial quadratic coefficients vanish by isotropy, and the action \eqref{eq:MY} reduces to the EFT
of DE, as shown in Sec.~\ref{sec:DEconnection}.\footnote{Note that when $\beta=\beta(\tau)$, the term $\beta(\tau) K$ can be integrated by parts and absorbed into the other EFT operators.} 

\newcommand{\dep}[1]{{\color{gray}\small (\ref{#1})}}
\begin{table}
\begin{center}
\renewcommand{\arraystretch}{1.3}
\setlength{\tabcolsep}{4pt}
\begin{tabular}{ |l||c|c|c|c|c|c||c|c|c|c|c|c|c|c| }
\hline
 \small{Operators} &  $\Lambda$ & $c$ & $\beta$ & $f$ & $\alpha^\mu_\nu$ & $\gamma^\mu_\nu$& $m_2^4$ & $M_1^3$  & $\mu_1^2$ & $m_4^2$ &  $\lambda_1{}^\mu_\nu$ & $\mGtwo$ & $\mu^2_2{}^\mu_\nu$ &$\hat{\lambda}^\mu_\nu$ \\
 \hline \hline
 \small{standard scalar field} & \checkmark & \checkmark &  &  &  &  &  &  &  &  &  &  &  & \\
 \hline
 \small{$P(\phi, X)$} &  \checkmark & \checkmark &  &  &  &  & \checkmark &  &  &  &  &  &  & \\
 \hline
 \small{cubic Horndeski} & \checkmark & \checkmark & \checkmark &  &  &  & \checkmark & \checkmark &  &  &  &  &  & \\
 \hline
 \small{Jordan--Brans--Dicke}  & \checkmark & \checkmark & \checkmark & \checkmark &  &  & \checkmark & \checkmark &   &  &  &  &  & \\
 \hline
 \small{quartic Horndeski}  & \checkmark & \checkmark & \checkmark & \checkmark & \dep{eq:tqid2} &  & \checkmark & \checkmark & \checkmark & \dep{eq:Horncond} & \checkmark &  &  & \\
 \hline
 \small{quartic GLPV}  & \checkmark & \checkmark & \checkmark & \checkmark & \dep{eq:tqid2} &  & \checkmark & \checkmark & \checkmark & \checkmark & \checkmark &  &  & \\
 \hline
 \small{quintic Horndeski}  & \checkmark & \checkmark & \checkmark & \checkmark & \dep{eq:tqid2} & \dep{eq:tqid1} & \checkmark & \checkmark & \checkmark & \dep{eq:Horncond} & \checkmark & \checkmark & \checkmark & \dep{eq:Horncond}\\
  \hline
 \small{quintic GLPV}  & \checkmark & \checkmark & \checkmark & \checkmark & \dep{eq:tqid2} & \dep{eq:tqid1} & \checkmark & \checkmark & \checkmark & \checkmark & \checkmark & \checkmark & \dep{eq:EFTdegGeneral} & \checkmark\\
 \hline
\end{tabular}
\end{center}
\caption{\small Lagrangian operators of the EFT of compact objects with timelike scalar profile allowed in various
theories. A check mark denotes an independent function; an %grey 
equation number denotes a
coefficient that is non-zero but is \emph{not} independent, being determined by the
GLPV tadpole--quadratic identities \eqref{eq:tqid1}--\eqref{eq:tqid2}, by the degeneracy
condition \eqref{eq:EFTdegGeneral}, or---in the Horndeski columns---by
\eqref{eq:Horncond}. A blank entry denotes a vanishing coefficient.}
\label{tab:theories}
\end{table}
The \emph{quadratic sector}, given by the second and third lines of Eq.~(\ref{eq:MY}), governs the perturbations around this background. The coefficients $\alpha^\mu_\nu$, $\gamma^\mu_\nu$, $\lambda_1{}^\mu_\nu$, $\mu_2^2{}^\mu_\nu$, and $\hat\lambda^\mu_\nu$ inherit their tensor structure from the background curvatures, as we show explicitly for GLPV theories in App.~\ref{app:GLPV}; in particular, it follows from Eqs.~(\ref{eq:dict_tadpole_GLPV})--(\ref{eq:dict_quadra_GLPV}) that they are symmetric and traceless.
Note that there are two tadpole--quadratic identities that follow from requiring that the EFT Lagrangian follows from GLPV theories,\footnote{These identities can also be derived from the consistency relations \eqref{eq:CR4}--\eqref{eq:CR5} of Sec.~\ref{sec:CR}, imposed for all backgrounds of a given theory, i.e.\ as identities in the space of invariants. Integrating them along $\sib^\mu_\nu$ and $\rb^\mu_\nu$ leaves only remainders that are traceless tensors built from scalars, which must vanish; this is why the tensorial tadpoles, unlike the scalar ones, are fixed by the quadratic coefficients. On a single background, which probes only the invariant directions it sweeps, Eqs.~\eqref{eq:tqid1}--\eqref{eq:tqid2} must instead be imposed as input, as done in Sec.~\ref{sec:reconstruction}.}
i.e.,
 \begin{align}
  \gamma^\mu_\nu &=\mGtwo\,\bar \sigma^\mu_\nu, \label{eq:tqid1}\\
  \alpha^\mu_\nu
  &=-m_4^2\bar \sigma^\mu_\nu
  +
   \hat\lambda^{\langle \mu}_\rho\bar \sigma^\rho_{ \nu \rangle}
  +\mGtwo\,\bar r^\mu_\nu . \label{eq:tqid2}
\end{align}
Moreover, in order to propagate a single scalar degree of freedom, the GLPV Lagrangian must be supplied with a degeneracy condition, see Eq.~\eqref{eq:covdeg}. As shown in App.~\ref{app:GLPV}, in terms of these parameters this reads
\begin{equation}
 \hat\lambda^\mu_\nu 
 \left(
 \Ms^2f-\frac13\mGtwo\bar K
 -2 \bar z\,\mu_1^2
 \right)
 =
 \bar z
 \mu_2^2{}^\mu_\nu 
 \left(
  \Ms^2 f+  m_4^2
 \right).
\label{eq:EFTdegGeneral}
\end{equation}
The conditions that restrict to Horndeski theories, see Eq.~\eqref{Horndeski}, instead read
\begin{align}
m_4^2 =  - 2 \bar z \mu_1^2 - \frac13 \mGtwo \bar K \;, \qquad \hat \lambda^\mu_\nu = \bar z \mu_2^2{}^\mu_\nu \;, \qquad (\text{Horndeski theories}) \;.
\label{eq:Horncond}
\end{align}
Table~\ref{tab:theories} summarizes the Lagrangian operators of the EFT of compact objects
allowed in various theories. Imposing the consistency relations of the next subsection, and
then the background equations, reduces the number of independent functions; we count them
in Sec.~\ref{sec:imposeCR}.

\subsection{Consistency relations}
\label{sec:CR}

In the EFT of dark energy, time diffeomorphisms are broken by the background and the coefficients
are free functions of $\tau$: no residual symmetry constrains them. Around an
inhomogeneous background the situation is different. The unitary gauge fixes only the time
diffeomorphisms; the spatial ones remain an exact symmetry of the theory,
\emph{spontaneously broken} by the background $\bar y^A(\tau, x^i)$. Since the underlying
covariant action knows nothing about the background, the explicit $x^i$-dependence of the
EFT coefficients cannot be arbitrary: it must arise solely through the background values
of the building blocks, in such a way that the expansion \eqref{eq:MY} resums into a
single scalar function of $y^A$ and $\tau$. At quadratic order in perturbations this requirement
takes the form of one relation per tadpole structure, tying its spatial gradient to the
quadratic coefficients, i.e.\ one relation for each independent component of
$\Ms^2 f,\ \Lambda,\ c,\ \beta,\ \alpha^\mu_\nu,\ \gamma^\mu_\nu$ \cite{Mukohyama:2022enj}.

Before writing these relations for the operator basis of Eq.~\eqref{eq:MY}, we first derive the consistency relations from the general action of Eq.~\eqref{eq:Taylor}. 
In fact, as pointed out in \cite{Mukohyama:2022enj}, the consistency relations are then nothing but
the chain rule associated with spatial derivatives.\footnote{Notice that the chain rule associated with the time direction does not give nontrivial relations among the expansion coefficients since each coefficient is allowed to depend explicitly on $\tau$.
In a shift-symmetric EFT, however, explicit dependence on $\tau$ is forbidden, so this chain rule does lead to nontrivial relations among the coefficients, see \cite{Khoury:2022zor,Finelli:2018upr}.
} 
At leading order in perturbation, applying the chain rule to $\bar{\cal L}$ gives 
\begin{align}\label{eq:zero_consis}
    \partial_i\bar{\cal L} = \bar{\cal L}_{z} \partial_i \bar{z} + \bar{\cal L}_{K} \partial_i \bar{K} +  \bar{\cal L}_{\sigma^\mu_\nu} \partial_i \bar{\sigma}^\mu_\nu + \bar{\cal L}_{{}^{(3)}\!R} \partial_i {}^{(3)}\!\bar{R} + \bar{\cal L}_{r^\mu_\nu} \partial_i \bar{r}^\mu_\nu 
    \equiv \bar{\cal L}_A \partial_i \bar{y}^A \;,
\end{align}
where we have split $K^\mu_\nu$ and $\R^\mu_\nu$ into trace and traceless parts, $y^A = ( z, K, \sigma^\mu_\nu, \R, r^\mu_\nu)$.
We see that the above expression relates the zeroth-order coefficient to those at first order in perturbations. 
Clearly, for a homogeneous background where all the background values only depend on $\tau$, the relation above is trivially satisfied.
It is worth mentioning that Eq.~(\ref{eq:zero_consis}) follows from the spatial projection of the Noether identity associated with the residual spatial diffeomorphisms: once the coefficients descend from a single Lagrangian, it is equivalent to the conservation of the total stress tensor,
$\nabla_\mu T^\mu_{\ i}=0$.

In addition to Eq.~(\ref{eq:zero_consis}), there are infinitely many consistency relations. 
For example, applying the chain rule to the first-order coefficients yields 
\be
\partial_i \bar {\cal L}_A
= \bar {\cal L}_{AB}\, \partial_i \bar y^B \;.
\label{eq:chainrule}
\ee
This relation connects the first- and second-order expansion coefficients.   
The above consistency relations also imply a set of integrability conditions.  
Acting with $\partial_j$ on \eqref{eq:chainrule} and antisymmetrizing in $[ij]$, the left-hand side vanishes, since partial derivatives commute when acting on a scalar. We are then left with
\be
\partial_{[j}  \bar {\cal L}_{AB}
\partial_{i]} \bar y^B = 0 \;.
\label{eq:integrgeneral}
\ee
Contracting \eqref{eq:chainrule} instead with $\partial_j \bar y^A$ and using the symmetry
of the second derivatives implies that
$\bar {\cal L}_A \,\partial_i \bar y^A = \partial_i \bar{\cal L}$ is a
gradient,
\be
\partial_{[i} \bar {\cal L}_A
\partial_{j]} \bar y^A = 0 \;,
\label{eq:closed}
\ee
which only involves the tadpole coefficients and is necessary for them to
descend from a single function. These equations tell us that the spatial dependence of $\bar{\cal L}_A$ and $\bar{\cal L}_{AB}$ is only through $\bar y^A(\tau,x^i)$. The same chain rule applies to the higher-order coefficients; imposing the whole tower ensures spatial diffeomorphism invariance to the order of interest.

So far, our discussion of the consistency relations has not referred to any particular theory. We now apply these relations to the EFT \eqref{eq:MY}, which corresponds to GLPV theories.
To do so, we first match the Taylor coefficients in Eq.~\eqref{eq:Taylor} to the EFT parameters introduced in Eq.~\eqref{eq:MY}. 
For the tadpole terms, we find
\be
\begin{split}
\Lambda &= \bar{\cal L}_A\,\bar y^A - \bar{\cal L} + \bar{\cal L}_{\R}\,\barKtwo \;, \qquad
c = -\bar{\cal L}_z \;, \qquad
\frac{\Ms^2}{2} f = \bar{\cal L}_{\R} \;, \\
\beta &= -\bar{\cal L}_K - \frac43 \bar{\cal L}_{\R}\,\Kb \;, \qquad
\alpha^\mu_\nu = 2\bar{\cal L}_{\R}\,\sib^\mu_\nu - \bar{\cal L}_{\sigma^\nu_\mu} \;, \qquad
\gamma^\mu_\nu = -\bar{\cal L}_{r^\nu_\mu} \;.
\label{eq:tadpolederivs}
\end{split}
\ee
Note that the terms proportional to \(\bar{\cal L}_{\R}\) arise because \(\Ms^2f\Rfourcal/2\) is kept unexpanded in Eq.~\eqref{eq:MY}.
For the quadratic coefficients, the corresponding dictionary is
\be
\begin{split}
m_2^4 & = \bar {\cal L}_{zz}\,,\qquad
M_1^3 = 2\,\bar {\cal L}_{zK}\,,\qquad
\mu_1^2 = 2\,\bar {\cal L}_{z\,{}^{(3)}\!R}\,,\qquad
\lambda_1{}^\mu_\nu = 2\,\bar {\cal L}_{z\,\sigma^\nu_\mu}\,,\\
\mu_2^2{}^\mu_\nu & = 2\,\bar {\cal L}_{z\,r^\nu_\mu}\,, \qquad
m_4^2  = - \frac{3}{2} \bar {\cal L}_{KK} - \Ms^2 f \,, \qquad \mGtwo = 6 \bar {\cal L}_{K\,{}^{(3)}\!R }  \,, \qquad 
\hat \lambda^\mu_\nu = 3 \bar {\cal L}_{K \sigma ^\nu_\mu  } \;.
\label{eq:hessiandict}
\end{split}
\ee
From Eq.~\eqref{eq:tadpolederivs}, the quadratic coefficients are equivalently the derivatives of the tadpole ones with
respect to the background, e.g.\ $m_2^4 = -\partial_{\bar z} c$,
$M_1^3 = -2\partial_{\bar z}\beta -\tfrac43 \Ms^2 \Kb\  \partial_{\bar z} f $, $\mu_1^2 = \Ms^2\partial_{\bar z} f$,
$\mGtwo = 3\,\Ms^2 \partial_{\Kb} f$. 

Let us now explicitly write down the consistency relations in terms of the EFT coefficients.
At leading order in perturbations, using Eq.~(\ref{eq:tadpolederivs}) in (\ref{eq:zero_consis}) gives 
\be
\partial_i \Lambda=-\bar z\,\partial_i c+\frac12\barR\, \Ms^2 \partial_i  f
-\frac13\Kb^2  \Ms^2 \partial_i f - \Kb \,\partial_i \beta
+\frac12\sib^\mu_\nu\big( \sib^\nu_\mu\,\Ms^2 \partial_i f-2\,\partial_i \alpha^\nu_\mu\big)
-\rb^\mu_\nu\,\partial_i \gamma^\nu_\mu \,. \label{eq:CR1} 
\ee
Additionally, using Eqs.~(\ref{eq:tadpolederivs}) and (\ref{eq:hessiandict}) in (\ref{eq:chainrule}) yields the tadpole--quadratic consistency relations:
\begin{align}
\Ms^2 \partial_i f &=\mu_1^2\,\partial_i \bar z+\frac13\mGtwo\,\partial_i \Kb \,, \label{eq:CR0}\\
\partial_i c&=-m_2^4\,\partial_i \bar z-\frac12 M_1^3\,\partial_i \Kb
-\frac12\lambda_1{}^\nu_\mu\,\partial_i \sib^\mu_\nu
-\frac12\mu_1^2\,\partial_i \barR-\frac12\mu_2^2{}^\nu_\mu\,\partial_i\rb^\mu_\nu\,, \label{eq:CR2}\\[3pt]
\partial_i\beta&=-\bigg(\frac12 M_1^3+\frac23\mu_1^2\Kb\bigg)\,\partial_i \bar z
+\bigg(\frac23 m_4^2-\frac29\mGtwo\Kb\bigg)\,\partial_i \Kb
-\frac13\hat\lambda^\nu_\mu\,\partial_i \sib^\mu_\nu-\frac16\mGtwo\,\partial_i \barR\,, \label{eq:CR3} \\
\partial_i \alpha^\mu_\nu&=\bigg(\mu_1^2\sib^\mu_\nu-\frac12\lambda_1{}^\mu_\nu\bigg)\,\partial_i\bar z
+\bigg(\frac13\mGtwo\sib^\mu_\nu-\frac13\hat\lambda^\mu_\nu\bigg)\,\partial_i \Kb
-m_4^2\,\partial_i \sib^\mu_\nu+\mGtwo\,\partial_i \rb^\mu_\nu
+2\,\hat\lambda^{\langle \mu}_\rho\,\partial_i\sib^\rho_{\nu \rangle}\,, \label{eq:CR4}\\[3pt]
\partial_i \gamma^\mu_\nu&=-\frac12\mu_2^2{}^\mu_\nu\,\partial_i\bar z
+\mGtwo\,\partial_i\sib^\mu_\nu \,, \label{eq:CR5}
\end{align}
where we used the fact that $\hat \lambda^\mu_\nu$ is traceless.
Here, $X^{\langle\mu}_{\ \nu\rangle} \equiv X^{(\mu}_{\ \nu)} - \tfrac13 \delta^\mu_\nu X^\rho_\rho$ denotes the symmetric traceless part of a tensor $X^\mu_\nu$.

In Sec.~\ref{sec:reconstruction}, we will use these consistency relations to reconstruct the quadratic
parameters from the tadpole parameters by differentiating the latter with respect to the
background. However, they can be also read in the other direction: the gradients of the tadpole functions can be
 determined by the quadratic coefficients evaluated on the background; the
tadpole functions can therefore be reconstructed by integrating these relations
along the background profile, up to integration functions of $\tau$ alone. The latter are
fixed by boundary conditions at infinity.
Indeed, throughout this paper we consider backgrounds that describe an isolated object embedded in
a cosmology, so that at large distance the background approaches FLRW,
$\bar y^A(\tau, x^i) \;\longrightarrow\; \bar y^A_{\rm c}(\tau) $ for $ r \to \infty$, and every EFT coefficient reduces there to its cosmological, EFT of dark energy value. 
We give the explicit correspondence between the two sets of coefficients in
Sec.~\ref{sec:DEconnection}. In fact, this condition  is what supplies the
integration functions of $\tau$ left free by integrating the consistency relations. 
Together with the integrability conditions noted above, it implies that the EFT of compact
objects contains no functional freedom beyond that of the complete EFT of dark energy. A
given background profile, instead, fixes the coefficients only up to a few functions, which
we identify in Sec.~\ref{sec:imposeCR}.

\subsection{Examples}
\label{sec:kessenceCR}

We illustrate the consistency relations in the two simplest cases: $k$-essence, which involves a single building block, $z$, and the cubic Galileon, which also involves $K$. Both will reappear in Secs.~\ref{sec:DEconnection} and \ref{sec:application}.

\subsubsection{$k$-essence}

The simplest case is
\be
S = \int {\rm d}^4x \sqrt{-g}\bigg[\frac{M_{\rm Pl}^2}{2}\,\Rfour + P(X)\bigg] \;,
\label{eq:Pxaction}
\ee
with $X = (\partial_\mu \phi)^2$.
Here we assume $\bar \phi(\tau) = q \tau$ with $q \neq 0$, giving $\bar{X} = q^2 z$. 
Then, expanding $P(X)$ around a generic background
$\bar z(\tau, x^i)$ order by order in $\delta z = z - \bar z$, we find
\begin{align}
    P(q^2 z) = \sum_{n=0}^\infty \frac{q^{2n}}{n!} P^{(n)}(q^2 \bar{z})\, \delta z^n  \;,
\end{align}
where $P^{(n)}(X) \equiv {\rm d}^n P/{\rm d}X^n$. Thus, matching with the unitary-gauge EFT,
\begin{align}\label{eq:eft_P(X)}
    S_{\rm EFT} = \int {\rm d}^4 x \sqrt{-g}\bigg[\frac{M_{\rm Pl}^2}{2}\,\Rfour - \Lambda(x) - c(x)\, z + \sum_{n=2}^\infty \frac{m^4_n(x)}{n!}\, \delta z^n  \bigg] \;,
\end{align}
we obtain
\begin{equation}
\label{eq:PXdictionary}
    \Lambda = q^2 \bar{z}\, P_X(q^2 \bar{z}) - P(q^2 \bar{z}) \;, \qquad c = -q^2 P_X(q^2 \bar{z}) \;,  \qquad
    m_n^4 = q^{2n} P^{(n)}(q^2 \bar{z}) \;,
\end{equation}
where $P_X(q^2\bar{z}) = {\rm d}P/{\rm d}X$ evaluated at $X = \bar{X} = q^2\bar{z}$.
The expressions above are in agreement with the integrability conditions, Eqs.~\eqref{eq:integrgeneral}--\eqref{eq:closed}: all the coefficients are
functions of position only through $\bar z$, the quadratic and higher coefficients are the
successive derivatives of the tadpole ones, and all the nonlinearities of the underlying
theory are contained in the tadpole sector through its dependence on $\bar z$.
Note that the Einstein--Hilbert term plays no role in this discussion: for constant
Planck mass, $f = 1$, it is separately invariant under all diffeomorphisms, so it neither
contributes to the position dependence of the coefficients nor enters the consistency
relations. 
In particular, the relation (\ref{eq:CR0}) is trivially satisfied with
$\partial_i f = 0$ and $\mu_1^2 = \mGtwo = 0$, consistently with the absence of the
couplings $\delta z\, \delta\R$ and $\delta{\cal G}_2$ in $k$-essence. 

Conversely, one can \emph{derive} Eq.~\eqref{eq:PXdictionary} from the consistency relations
alone, without knowing the covariant theory. 
For the EFT \eqref{eq:eft_P(X)}, the spatial consistency relations form the tower
\begin{equation}\label{eq:consis_spa_PX}
\begin{aligned}
    \partial_i \Lambda + \bar{z}\, \partial_i c &= 0 \;, \qquad \partial_i c + m_2^4\, \partial_i \bar{z} = 0 \;, \qquad \partial_i m_2^4 - m_3^4\, \partial_i \bar{z} = 0 \;, \\
    &\cdots \;, \qquad \partial_i m_{n-1}^4 - m_n^4\, \partial_i \bar{z} = 0 \;, \quad \cdots
\end{aligned}
\end{equation}
whose integrability conditions, $\partial_{[i}m_n^4\,\partial_{j]}\bar z=0$, force every coefficient to be a function of $\bar z$ (and $\tau$) only.
Therefore, integrating the tower [Eq.~(\ref{eq:consis_spa_PX})] downward reproduces Eq.~\eqref{eq:PXdictionary} up to integration functions of $\tau$, fixed by the cosmological boundary conditions at spatial infinity.

\subsubsection{Cubic Galileon}
\label{sec:cubicCR}

The simplest theory activating a second building block, $K$, is the cubic Galileon,
\be
S = \int {\rm d}^4x \sqrt{-g}\bigg[\frac{M_{\rm Pl}^2}{2}\,\Rfour - \frac{1}{2}(\partial_\mu \phi)^2 + \frac{(\partial_\mu \phi)^2 \Box\phi}{\Lambda_3^3}\bigg] \;,
\label{eq:cubicaction}
\ee
where $\Lambda_3$ is some mass scale, typically of order $(\Mpl H^2)^{1/3}$, and $\Box\phi \equiv \nabla_\mu \nabla^\mu \phi$.
The unitary-gauge form of this action is \cite{Mukohyama:2022enj}
\be
S = \int {\rm d}^4x \sqrt{-g}\bigg[\frac{M_{\rm Pl}^2}{2}\,\Rfour - \frac{1}{2}q^2 z + \frac{2q^3}{3 \Lambda_3^3}(-z)^{3/2}K\bigg] \;.
\label{eq:cubicuni}
\ee
Expanding around a generic background $(\bar z, \Kb)$ and matching with \eqref{eq:MY}
gives, for the tadpole sector,
\be
c = \frac{q^2}{2} + \frac{q^3}{\Lambda_3^3} \sqrt{-\bar z}\, \Kb \;, \qquad
\beta = -\frac{2q^3}{3 \Lambda_3^3} (-\bar z)^{3/2} \;, \qquad
\Lambda = \frac{q^3}{ \Lambda_3^3} (-\bar z)^{3/2}\, \Kb \;,
\label{eq:cubictad}
\ee
and, for the quadratic sector,
\be
M_1^3 = -\frac{2q^3}{\Lambda_3^3} \sqrt{-\bar z} \;, \qquad
m_2^4 = \frac{q^3}{2\Lambda_3^3} \frac{\Kb}{\sqrt{-\bar z}} \;.
\label{eq:cubicquad}
\ee
Two new features appear with respect to the case of $k$-essence. First, the coefficients depend on
two invariants, and the dependence on $\Kb$ is linear---a consequence of the operator
content of Eq.~\eqref{eq:cubicuni}. Second, the consistency relations now involve the
$\Kb$-legs. Restricting Eqs.~\eqref{eq:CR1}--\eqref{eq:CR3} to this operator set, we obtain
\be
\partial_i\beta=-\frac12 M_1^3\,\partial_i\bar z \;, \qquad
\partial_i c=-m_2^4\,\partial_i\bar z-\frac12 M_1^3\,\partial_i\Kb \;, \qquad
\partial_i\Lambda=-\bar z\,\partial_i c-\Kb\,\partial_i\beta \;,
\ee
whose integrability conditions force
\be
c=c_0+\beta_{,\bar z}\Kb \;, \qquad m_2^4=-c_{0,\bar z}-\beta_{,\bar z\bar z}\Kb \;, \qquad M_1^3=-2\beta_{,\bar z} \;, \qquad \Lambda=\Lambda_0-\bar z\,\beta_{,\bar z}\Kb \;,
\label{eq:screen_cubic_structure}
\ee
with $\beta=\beta(\tau,\bar z)$, $c_0=c_0(\tau,\bar z)$ and $\Lambda_{0,\bar z}=-\bar z\,c_{0,\bar z}$, so that $\Lambda_0$ is fixed by $c_0$ up to an integration function of $\tau$. Derivatives with respect to $\bar z$ are taken at fixed $\tau$. For the cubic Galileon \eqref{eq:cubictad}, $c_0=q^2/2$ and $\Lambda_0=0$.

%%%%%%%%%%%%%%%%%%%%%%%%%%%%%%%%%%%%%%%
\section{Reconstructing the EFT of compact objects}
\label{sec:reconstruction}
%%%%%%%%%%%%%%%%%%%%%%%%%%%%%%%%%%%%%%%

In this section we take a spherically symmetric metric, scalar profile and matter distribution as given and reconstruct the EFT that governs perturbations around that particular background.
We will show that within the GLPV theory space considered here, the tadpole--quadratic  identities and degeneracy conditions together with the consistency relations allow one to determine all the coefficients of the EFT, evaluated on the prescribed background, up to a small number of residual functions that we specify.\footnote{Distinct covariant theories may  give the same tadpole and quadratic EFT coefficients on one background while differing away from it  at higher order in perturbations.}

The construction involves two complementary sets of equations. First, the consistency relations of Sec.~\ref{sec:CR}, supplemented by the GLPV identities and degeneracy condition, which relate the quadratic coefficients to the radial variation of the tadpole sector. Second, the background or tadpole-cancellation equations, which relate the tadpole coefficients to the prescribed metric, scalar profile and matter distribution.
Both sets of equations apply to the same EFT coefficients and must be imposed simultaneously.
This construction rests on the fact that the action is linear
in the tadpole coefficients so that, on a given configuration, the field equations are
linear relations, of at most second order in derivatives, for the coefficient
functions $\{\Ms^2 f, \Lambda, c, \beta, \alpha^\mu_\nu, \gamma^\mu_\nu\}$ evaluated on
the background. As a consequence the equations can be solved \emph{exactly}, with no
weak-field expansion.

%%%%%%%%%%%%%%%%%%%%%%%%%%%%%%%%%%%%
\subsection{Imposing the consistency relations}
\label{sec:imposeCR}
\label{sec:sphericalCR}
%%%%%%%%%%%%%%%%%%%%%%%%%%%%%%%%%%%%%

It is worth first discussing the general case before specializing to
spherical symmetry.
The consistency relations \eqref{eq:chainrule} can be solved for  the Hessian $ \bar{\cal L}_{AB}$ on the right-hand side. Since this contracts with the \emph{background gradient
matrix} $\partial_i\bar y^B$, \eqref{eq:chainrule} determines the Hessian only on the
span of $\{\partial_i\bar y^B\}$---that is, only along the directions in the space of
building blocks that the background actually explores as one moves through space. The
reconstructible part of the quadratic sector is therefore exactly the part probed by the
region of invariant space swept by the background.

For a background with no symmetry the gradient index runs over three directions, while the
tadpole structures $\{\Ms^2 f,\, c,\, \beta,\, \alpha^\mu_\nu,\, \gamma^\mu_\nu\}$ have
$1+1+1+5+5 = 13$ components: \eqref{eq:chainrule} then provides $13\times3=39$ equations for the
$20$ components of the quadratic sector---the five scalars $m_2^4$, $M_1^3$, $\mu_1^2$,
$m_4^2$, $\mGtwo$ and the three traceless tensors $\lambda_1{}^\mu_\nu$,
$\mu_2^2{}^\mu_\nu$, $\hat\lambda^\mu_\nu$. The system is overdetermined, and the surplus
relations are identities automatically satisfied by any configuration that solves a
genuine covariant theory. Under spherical symmetry, instead, every gradient is
proportional to $\partial_i r$ and every traceless tensor structure collapses to a single scalar: the
background traces out a curve in the space of invariants, only one directional derivative
per tadpole structure survives, and one is left with $5$ equations for $8$ unknowns. 

We now specialize to spherical symmetry, in the  time-dependent case. Thus, every coefficient below may depend on $(\tau, r)$, and a
prime denotes $\partial_r$.
Under spherical symmetry the spatial block of every traceless tensor is proportional to
$d^\mu_\nu \equiv {\rm diag}(0,1,-\tfrac12,-\tfrac12)$.
We use it to define the two
background structures\footnote{Spatiality forces the $\tau$ row of $d^\tau_{\ \nu}$ and 
$\bar\sigma^\tau_{\ \nu}$  to vanish, $\bar\sigma^\tau_{\ \nu} = 0$, but not its $\tau$ column: on the
unitary-gauge metric \eqref{eq:metric4f} one has
$\bar\sigma^r_{\ \tau} = -(\bar n^r/\bar n^\tau)\,\bar\sigma^r_{\ r}$, nonzero whenever the shift
$A_r$ is. This column never contributes to contractions of the form $\alpha^\mu_\nu\sigma^\nu_\mu$,
since a $\tau$ index there always meets a vanishing $\tau$ row, and it is therefore immaterial in
what follows; it does contribute to the tensorial terms of $T^{(\phi)}_{\mu\nu}$,
Eq.~\eqref{eq:Tphi}.}
\be
\bar\sigma^\mu_\nu = \bar\sigma\, d^\mu_\nu \;, \qquad \bar r^\mu_\nu = \bar r\, d^\mu_\nu \;, 
\label{eq:dbasis}
\ee
while for the EFT coefficients it is more convenient to take $\bar\sigma^\mu_\nu$ itself as the reference tensor, since in GLPV theories several of them are proportional to it (see App.~\ref{app:GLPV}),
\be
\alpha^\mu_\nu = \alpha\,\bar\sigma^\mu_\nu \;, \quad
\gamma^\mu_\nu = \gamma\,\bar\sigma^\mu_\nu \;, \quad
\lambda_1{}^\mu_\nu = \lambda_1\,\bar\sigma^\mu_\nu \;, \quad
\mu_2^2{}^\mu_\nu = \mu_2\,\bar\sigma^\mu_\nu \;, \quad
\hat\lambda^\mu_\nu = \hat\lambda\,\bar\sigma^\mu_\nu \;.
\label{eq:sigmabasis}
\ee
 We also record the two contraction identities
$d^\mu_\nu d^\nu_\mu = \frac32 $, $
 d^{ \langle \mu}_\rho\, d^\rho_{ \nu \rangle}  =  d^\mu_\rho\, d^\rho_\nu - \frac{1}{2} h^\mu_\nu = \frac12\, d^\mu_\nu $,
the second following from $(d^2)^\mu_\nu = {\rm diag}(0,1,\tfrac14,\tfrac14)$ upon removing its
three-dimensional trace. With these and \eqref{eq:dbasis}--\eqref{eq:sigmabasis}, the consistency
relations \eqref{eq:CR0}--\eqref{eq:CR5}\footnote{We do not count \eqref{eq:CR1}: by the Noether identity, it follows from these
five relations together with the four background equations of Sec.~\ref{sec:genbg} below.} become, along the radial
direction,
\begin{align}
\Ms^2 f' &= \mu_1^2\, \bar z' + \frac13 \mGtwo\, \Kb' \;, \label{eq:CRsphA}\\
c' &= -m_2^4\, \bar z' - \frac12 M_1^3\, \Kb' - \frac34 \lambda_1\,\bar\sigma\, \bar\sigma'
     - \frac12 \mu_1^2\, \barR' - \frac34 \mu_2\,\bar\sigma\, \bar r' \;, \label{eq:CRsphB}\\
\beta' &= -\frac12 M_1^3\, \bar z' - \frac23 \Kb\, \Ms^2 f' + \frac23 m_4^2\, \Kb'
     - \frac12 \hat\lambda\,\bar\sigma\, \bar\sigma' - \frac16 \mGtwo\, \barR' \;, \label{eq:CRsphC}\\
(\bar\sigma \alpha)'  
   &= \bar\sigma\bigg( \Ms^2 f' - \frac12 \lambda_1\, \bar z'
      - \frac13 \hat\lambda\, \Kb' + \hat\lambda\, \bar\sigma' \bigg) - m_4^2 \,\bar\sigma'
     + \mGtwo\, \bar r' \;, \label{eq:CRsphD}\\
\gamma' &= -\frac12 \mu_2\, \bar z' \;. \label{eq:CRsphE}
\end{align}
Note that in Eq.~\eqref{eq:CR5}, the term $\mGtwo\,\bar\sigma'$ cancels against $\gamma\,\bar\sigma'$ once the tadpole--quadratic relation~\eqref{eq:tqid1} is used [see also Eq.~\eqref{eq:tqid1sph} below]. As a result, $\bar\sigma$ drops out entirely, leaving the relation in Eq.~\eqref{eq:CRsphE}.
These five equations  must be imposed along with the two tadpole--quadratic relations and the degeneracy condition of
Sec.~\ref{sec:theaction}, i.e.,
\begin{align}
\gamma &= \mGtwo \;, \label{eq:tqid1sph}\\
\alpha &= -m_4^2 + \frac12 \hat\lambda\, \bar\sigma + \frac{\mGtwo {\bar r}}{{\bar\sigma} }\;, \label{eq:tqid2sph}\\
\hat\lambda \bigg( \Ms^2 f - \frac13 \mGtwo \Kb - 2 \bar z\, \mu_1^2 \bigg) &= \bar z\, \mu_2\big( \Ms^2 f + m_4^2 \big) \;, \label{eq:degsph}
\end{align}
which we have obtained from Eqs.~\eqref{eq:tqid1}--\eqref{eq:EFTdegGeneral} using the basis \eqref{eq:dbasis}.

Altogether we have eight equations for the eight quadratic coefficients
$\{m_2^4, M_1^3, \mu_1^2, m_4^2, \mGtwo, \lambda_1, \mu_2, \hat\lambda\}$, given the six
tadpole coefficients $\{f, \Lambda, c, \beta, \alpha, \gamma\}$. 
Their solutions can be written in a closed form. It is convenient to give first $\hat\lambda$, i.e.,
\be
\hat\lambda = -\,\frac{2 \bar z\, \gamma'}{\mJ} \bigg(\Ms^2 f - \alpha + \frac{\gamma\, \bar r}{\bar\sigma} \bigg) \;, 
\label{eq:closedlamhat}
\ee
where we have defined 
\be
\mJ \equiv \left( \Ms^2 f - \frac13 \gamma\, \Kb  \right) \bar z' - 2 \bar z \left( \Ms^2 f - \frac13 \gamma\, \Kb  \right) '
+ \bar z\, \gamma' \left( \bar\sigma - \frac23 \Kb \right) \;.
\label{eq:Deltadef}
\ee
Then we have, for the other quadratic coefficients,
\begin{align}
\mGtwo &= \gamma \;, \label{eq:closedfirst}\\
M_1^3 &= -\frac{2}{\bar z'}\bigg[ \beta' + \frac23 \big( \Kb\, \Ms^2 f \big)'
   - \frac23 \Kb'\bigg(\Ms^2 f - \alpha + \frac{\gamma\, \bar r}{\bar\sigma}\bigg)
   + \bar\sigma\, \hat\lambda \left( \frac12 \bar\sigma' - \frac13 \Kb' \right)
   + \frac16 \gamma\, \barR' \bigg] \;, \label{eq:closedA} \\
\mu_1^2 & = \frac{1}{\bar z'}\bigg(\Ms^2 f' - \frac13 \gamma\, \Kb'\bigg) \;, \\
m_4^2 & = -\alpha +  \frac{\gamma\, \bar r}{\bar\sigma} + \frac12 \bar\sigma\, \hat\lambda \;,
\label{eq:closedBlock}\\
\lambda_1 &= -\frac{2}{\bar z'}\bigg[ \alpha' - \Ms^2 f'
   + \hat\lambda \bigg( \frac13 \Kb' - \frac12 \bar\sigma' \bigg)
   - \gamma \Big( \frac{\bar r}{\bar\sigma} \Big)' \bigg] \;, \label{eq:closedlam1}\\ 
\mu_2 &= -\frac{2\,\gamma'}{\bar z'} \;. \label{eq:closedmu2}
\end{align}
Finally, 
\be
m_2^4 = -\frac{1}{\bar z'}\bigg( c' + \frac12 M_1^3\, \Kb'
   + \frac34 \lambda_1\,\bar\sigma\, \bar\sigma'
   + \frac12 \mu_1^2\, \barR' + \frac34 \mu_2\,\bar\sigma\, \bar r' \bigg) \;.
\label{eq:closedZ} 
\ee
This is the complete quadratic sector of a full GLPV theory evaluated on a given
background---the input for any perturbation computation. Note that the quadratic coefficients follow from the tadpoles
and their radial derivatives alone, so the cosmological boundary data enter only through the
$r\to\infty$ limit of the tadpole coefficients, given in terms of the EFT of dark energy
functions introduced in Sec.~\ref{sec:GLPVdict} below.

The closed-form expressions above hold where $\bar z'$, $\bar\sigma$ and $\mJ$ are
nonzero. When these quantities vanish we have three different situations.
 If $\bar z'=0$ on a finite
radial interval, as occurs in constant-$X$ stealth backgrounds (see App.~\ref{app:examples} for an explicit example), the trajectory has no
component in the $z$ direction. The coefficient $m_2^4$ then drops out of the radial
consistency relations, while $\mu_1^2$, $\mu_2$, $M_1^3$ and $\lambda_1$ enter them only
through the single combination appearing in Eq.~\eqref{eq:CRsphB}; $\mu_1^2$ and $\mu_2$ also
enter the degeneracy condition \eqref{eq:degsph}. At the same time, Eqs.~\eqref{eq:CRsphA}
and \eqref{eq:CRsphE} turn into conditions on the input, $\gamma'=0$ and
$\Ms^2f'=\tfrac13\gamma\Kb'$.\footnote{Perturbations of stealth backgrounds are also known to be
strongly coupled or unstable \cite{deRham:2019gha,Takahashi:2021bml,Motohashi:2019ymr}.}
If $\bar\sigma=0$, the scalar
amplitudes defined relative to $\bar\sigma^\mu_\nu$ are no longer well defined. In this case one should  use
$d^\mu_\nu$ as the tensor basis and examine the rank of the unreduced system. Both $\bar z'$ and $\bar\sigma$ also vanish asymptotically, since FLRW is homogeneous and
shear-free; this limit is reached continuously from finite radii.
Finally, when $\bar z'\neq0$ and $\bar\sigma\neq0$, $\mJ$ is proportional to the
determinant of \eqref{eq:tqid2sph}--\eqref{eq:degsph} for $(\hat\lambda,m_4^2)$, and depends
only on the background and the two free functions. Where $\mJ=0$, finiteness of
\eqref{eq:closedlamhat} requires $\gamma'(\Ms^2f-\alpha+\gamma\,\bar r/\bar\sigma)=0$; if this
holds on an interval, $\hat\lambda$ is undetermined and one obtains a one-parameter family of
quadratic sectors, otherwise no GLPV theory reproduces the background.  
(This degeneracy is purely quintic: in quartic theories $\hat\lambda=0$ and
$m_4^2=-\alpha$.)

Restricting to \emph{Horndeski} changes the structure of the inversion. In the basis \eqref{eq:dbasis}--\eqref{eq:sigmabasis} the two conditions
\eqref{eq:Horncond} read
\be
m_4^2 = -2\bar z\, \mu_1^2 - \frac13 \gamma \Kb \;, \qquad
\hat\lambda = \bar z\, \mu_2 \;, \qquad (\text{Horndeski theories}) \;.
\label{eq:Horncondsph}
\ee
Their right-hand sides are already known, since $\mu_1^2$ and $\mu_2$ follow from the
consistency relations alone. Both $\hat\lambda$ and $m_4^2$ are therefore fixed
immediately, without use of Eqs.~\eqref{eq:tqid2sph}--\eqref{eq:degsph}. 
 Indeed, the degeneracy condition
is an identity, while Eq.~\eqref{eq:tqid2sph} 
becomes a constraint on tadpole parameters and the background,
\be
\alpha \;=\; \frac{2\bar z}{\bar z'}\bigg( \Ms^2 f' - \frac13 \gamma \Kb' \bigg)
+ \frac13 \gamma \Kb - \frac{\bar z\, \bar\sigma}{\bar z'}\,\gamma'
+  \frac{\gamma\, \bar r}{\bar\sigma}  \;, \qquad (\text{Horndeski theories}) \;.
\label{eq:hornconstraint}
\ee
This is the extra condition that, in the counting of Table~\ref{tab:counting}, removes one of the two functions
that the GLPV reconstruction leaves free.\footnote{Note that this equation coincides with
$\mJ =\big( \Ms^2 f - \alpha + \gamma\, \bar r/\bar\sigma \big)\, \bar z' $
which is precisely the condition for the general expression \eqref{eq:closedlamhat} to
return the Horndeski value $\hat\lambda = \bar z\,\mu_2$.}

Quartic GLPV theories are recovered by setting $\gamma = \mGtwo = \mu_2 = \hat\lambda = 0$,
so that $\mJ = \Ms^2 ( f\bar z' - 2 \bar z f' )$ and \eqref{eq:tqid2sph} reduces to
$m_4^2 = -\alpha$. The remaining quadratic coefficients can be read off from Eqs.~\eqref{eq:closedfirst}--\eqref{eq:closedZ}. 
For the \emph{quartic Horndeski} subclass one sets $\mGtwo = 0$ in
\eqref{eq:Horncondsph}--\eqref{eq:hornconstraint}, so that $\mu_2 = \hat\lambda = 0$ and
$m_4^2 = -2\bar z\,\mu_1^2 = -2\bar z\,\Ms^2 f'/\bar z'$, while \eqref{eq:tqid2sph} reduces
to $m_4^2 = -\alpha$. The two combine into a differential equation for $f$ alone,
\be
\Ms^2 f' = \frac{\alpha}{2 \bar z}\, \bar z'  \;, \qquad (\text{quartic Horndeski theories}) \;.
\label{eq:fclosure}
\ee
Adjoined to the background system \eqref{eq:exactTT}--\eqref{eq:alphaODE} of Sec.~\ref{sec:staticbg} below, this fixes $f$:
in quartic Horndeski the entire EFT---tadpole and quadratic sectors---is determined by the
profile and the boundary data, with no residual freedom on generic backgrounds. We test this reconstruction on three solutions from the literature in App.~\ref{app:examples}.

It remains to collect how many parameters the reconstruction pins down, depending on the
theory class. Under spherical symmetry the action
\eqref{eq:MY} contains $6$ tadpole and $8$ quadratic scalar coefficients, $14$ in total. The
structural identities remove three of them in GLPV theories, namely
Eqs.~\eqref{eq:tqid1sph}--\eqref{eq:degsph}, and four in Horndeski
theories, where \eqref{eq:degsph} is replaced by the two conditions \eqref{eq:Horncondsph}. Two further sets of relations can now be set against what is left, in increasing
order of dependence on the solution: the five independent consistency relations; and the four background equations of
Sec.~\ref{sec:staticbg}, which are independent because the tadpole coefficients are at this
stage arbitrary functions of $(\tau,r)$ (see the discussion at the end of
Sec.~\ref{sec:genbg}). The result is collected in Table~\ref{tab:counting}.
\begin{table}
\begin{center}
\renewcommand{\arraystretch}{1.3}
\begin{tabular}{|l|c|c|c|c|c|}
\hline
Theory class & unknowns & structural & indep.\ CRs & bg.\ eqs. & free \\
\hline\hline
full (quintic) GLPV      & $14$ & $3$ & $5$ & $4$ & $\mathbf{2}$ \\ \hline
full (quintic) Horndeski & $14$ & $4$ & $5$ & $4$ & $\mathbf{1}$ \\ \hline
quartic GLPV             & $10$ & $1$ & $4$ & $4$ & $\mathbf{1}$ \\ \hline
quartic Horndeski        & $10$ & $2$ & $4$ & $4$ & $\mathbf{0}$ \\ \hline
\end{tabular}
\end{center}
\caption{\small Counting of the functions left undetermined by the reconstruction, under
spherical symmetry, for generic backgrounds ($\bar z'$, $\bar\sigma$, $\mJ\neq0$; see below Eq.~\eqref{eq:closedZ}). The column ``structural'' counts the tadpole--quadratic identities
\eqref{eq:tqid1sph}--\eqref{eq:tqid2sph} together with the degeneracy condition
\eqref{eq:degsph}, the latter being replaced in the Horndeski rows by the two conditions
\eqref{eq:Horncond}. In the quartic rows $\gamma^\mu_\nu$, $\mGtwo$, $\mu_2^2{}^\mu_\nu$
and $\hat\lambda^\mu_\nu$ vanish identically, which removes four unknowns, and both
\eqref{eq:tqid1sph} and \eqref{eq:degsph} become trivial.}
\label{tab:counting}
\end{table}

For theories without quartic or quintic operators the count becomes negative. In cubic
Horndeski, the five coefficients $\{\Lambda,c,\beta,m_2^4,M_1^3\}$
have four background equations and two consistency relations, and the surplus relation
constrains the background profile itself (see  Sec.~\ref{sec:application}).
Imposing further conditions---luminal gravitational waves \cite{Creminelli:2017sry}, or
shift symmetry \cite{Finelli:2018upr,Aoki:2021wew} (which adds the time-like consistency
relations)---likewise yields more relations than unknown coefficients. In such classes not every profile is admissible: the fifth force, encoded in $\{\nu,\mu,\pi'\}(r)$, and the perturbation coefficients it implies must obey definite relations. Measuring both---e.g.\ from orbits or lensing, and from tidal deformability or ringdown---could then falsify the whole class without reference to any specific model.

%%%%%%%%%%%%%%%%%%%%%%%%%%%%%%%%%%%%%
\subsection{Background equations }
\label{sec:genbg}
%%%%%%%%%%%%%%%%%%%%%%%%%%%%%%%%%%%%%%

For a spherically symmetric background there are four independent background equations, as
we verify at the end of this subsection. Since the tadpole sector contains six functions,
two are left undetermined.  We will find that
$\Lambda$ and $c$ follow algebraically, $\beta$ and $\alpha$ by a single integration,
whereas $f$ enters differentially and is not solved for---this is shown explicitly in the
static limit, Sec.~\ref{sec:staticbg}. The second free function is $\gamma$, which does not
appear at all in the quartic action used below; establishing the same statement for
$\gamma$ in the full quintic theory would require the corresponding background equations,
which we do not derive here. We therefore take $\{f, \gamma\}$ as the undetermined pair.

For simplicity, here and in what follows in this section we  specialize to  the quartic GLPV tadpole action (i.e. $\gamma^\mu_\nu=0$) and include matter,
\be
S_{\rm tad}=\int \de^4x\sqrt{-g}\bigg[\frac{\Ms^2}{2}f (x) \,\Rfourcal-\Lambda (x) -c (x) \,z
-\beta (x) K-\alpha ^\mu_\nu(x)  \sigma^\nu_\mu \bigg] + S_{\rm m}\;,
\label{eq:tadaction4}
\ee
where  $S_{\rm m}$ denotes the matter action and assuming spherical symmetry $\alpha^\mu_\nu=\alpha\,\sib^\mu_\nu$, see Eq.~\eqref{eq:sigmabasis}.\footnote{Here we use the basis of $\{K, \sigma^\mu_\nu\}$, which differs from that used in Sec.~4 of \cite{Mukohyama:2022skk}.}
Varying this action \eqref{eq:tadaction4} with respect to the metric yields the modified
Einstein equations
\be
0 = \bar {\cal E}^\mu_{\; \nu} \equiv \Ms^2  ( f\, \bar G^\mu_{\;\nu}  +  \bar F^\mu_{\;\nu} ) - \bar T^{(\phi)\mu}_{\quad\;\nu} - \bar  T^{(\rm m)\mu}_{\quad\;\nu} \;,
\label{eq:modEinstein}
\ee
where $\bar G^\mu_{\;\nu}$ is the background Einstein tensor, while $\bar F^\mu_{\;\nu}$ is a 
 derivative operator which
collects the terms generated by 
 $f\,\fourR$, with $ \fourR$ the boundary-subtracted four-dimensional Ricci
scalar, Eq.~\eqref{fourRicci}. This reads
\begin{align}
\bar F_{\mu\nu} \equiv\ &  \big( \bar h_{\mu\nu}\bar\Box - \bar\nabla_\mu\bar\nabla_\nu \big) f
+ \bar g_{\mu\nu}\, \bar n^\lambda \bar n^\sigma \bar\nabla_\lambda\bar\nabla_\sigma f
- 2\, \bar n^\lambda \bar n_{(\mu} \bar\nabla_{\nu)}\bar\nabla_\lambda f \nonumber\\
& - 2\big[ \bar n_{(\mu}\big(\bar K^\lambda_{\nu)} - \bar K \bar h^\lambda_{\nu)}\big)
+ \bar a_{(\mu}\bar h^\lambda_{\nu)} - \bar h_{\mu\nu}\bar a^\lambda \big]\bar\nabla_\lambda f \;,
\label{eq:Eoperator}
\end{align}
where $\bar a_\mu = \bar n^\lambda\bar\nabla_\lambda \bar n_\mu$ is the acceleration of the
normal congruence.
Moreover, $\bar T^{(\phi)}_{\mu \nu}$ is the background effective stress-energy tensor of the tadpole
coefficients, explicitly given by \cite{Mukohyama:2022enj}
\begin{align}
\bar  T^{(\phi)}_{\mu\nu} =\ & -\big(c\, \bar z + \Lambda + \alpha^\rho_\lambda \sib^\lambda_\rho\big)\bar g_{\mu\nu}
+ 2 c\, \delta^\tau_\mu \delta^\tau_\nu + 2\alpha^\rho_{(\mu} \sib_{\nu)\rho}
+ \alpha^\rho_\lambda \sib^\lambda_\rho\, \bar n_\mu \bar n_\nu \nonumber\\
& + \big[(\bar g_{\mu\nu} - \bar n_\mu \bar n_\nu)\bar n^\lambda - 2\bar n_{(\mu}\delta^\lambda_{\nu)}\big]\partial_\lambda \beta
+ \frac23 \Kb\, \alpha_{\mu\nu}
- 2\bar\nabla_\lambda\!\big(\alpha^\lambda_{(\mu}\bar n_{\nu)}\big) + \bar\nabla_\lambda\!\big(\alpha_{\mu\nu}\bar n^\lambda\big) \;,
\label{eq:Tphi}
\end{align}
and $\bar T^{(\rm m)}_{\mu \nu}$ is the background matter stress-energy tensor.
We assume matter to be a minimally coupled perfect fluid, $
T_{\rm (m)}^{\mu\nu} = (\rho_{\rm m} + p_{\rm m})\, u^\mu u^\nu + p_{\rm m}\, g^{\mu\nu}$, 
where $\rho_{\rm m}$ and $p_{\rm m}$ are respectively the energy density and pressure, and $u^\mu$ is the four-velocity of the fluid elements, normalized to unity, $u^\mu u_\mu = -1$.

For spherically symmetric backgrounds it is convenient to use the following unitary-gauge metric,\footnote{This metric is a Kaluza-Klein decomposition along the 
$\tau$-direction \cite{Kol:2007rx,Kol:2007bc}, with $e^{2 \nu}$ the KK scalar and $A_r$ the KK vector.}
 with $\bar\phi = q\tau$,
\be
\de s^2 = - e^{2 \nu (\tau, r) }  \left[\de \tau - A_r (\tau, r) \, \de r \right]^2 + e^{2\mu (\tau, r)}\, \left( \de r^2 +  r^2 \de\Omega^2 \right) \;,\label{eq:metric4f}
\ee 
where $\de \Omega^2 = \de \theta^2 + \sin^2\theta \, \de \varphi^2$. Exiting the unitary gauge using the coordinate time $t = \tau - \psi/q$, and setting a diagonal  metric, the shift becomes the gradient of the scalar profile,
$A_r = \psi'/q$. For instance, in the static limit this coincides with the
Stueckelberg field, $A_r = \pi'$ with $\pi \equiv \psi/q$. Therefore, with this form of unitary-gauge metric the dependence on the Stueckelberg field is manifestly contained in $A_r$.

The full modified Einstein equations are too long to be reproduced here; their static limit is given in the next subsection, and the Einstein tensor of \eqref{eq:metric4f} for general $\tau$-dependence is collected in App.~\ref{app:einstein}. Note also that
$\sqrt{-g}\,\beta K$ is a total derivative when $\beta$ is constant, so that $\beta$ enters the
equations only through its gradient $\partial_\mu \beta$.

Before concluding this subsection, a word on equation counting is in order. In a diffeomorphism-invariant theory the contracted Bianchi identity makes the components of the field equations linearly dependent and enforces conservation of the total stress tensor. Here, however, the tadpole coefficients are at this stage arbitrary functions of $(\tau,r)$ rather than functions of the background invariants, so no such identity holds: the four independent components of \eqref{eq:modEinstein}, the fifth being fixed by \eqref{eq:GtaurId}, are genuinely independent and can be solved for $\Lambda$, $c$, $\beta$ and $\alpha$ on a prescribed profile. The Bianchi identity, and with it the separate conservation of the scalar and matter stress-energy tensors, is recovered once the coefficients descend from a single Lagrangian, i.e.\ once the consistency relations of Sec.~\ref{sec:imposeCR} are imposed.

\subsection{Quasi-static limit}
\label{sec:staticbg}

An isolated object embedded in a cosmology is not in general exactly static: as explained
at the end of Sec.~\ref{sec:CR}, we require the background of the object to approach at
large $r$ the FLRW solution, which evolves in time. If the background object itself is in
equilibrium, all the residual time dependence is inherited from this embedding. As
we will see explicitly in Sec.~\ref{sec:DEconnection}, the compact object coefficients then
depend on $\tau$ only through the EFT of dark energy coefficients, which evolve over a Hubble time,
$\partial_\tau \sim H$; the background invariants inherit the same slow evolution. Radial gradients, on the other hand, are set by the size of the object,
$\partial_r \sim 1/r$. In the region of interest, $r \ll H^{-1}$, the two are
hierarchically separated,
${\partial_\tau}/{\partial_r} \;\sim\; H r \;\ll\; 1 $,
so that in this subsection we may work at leading order in the quasi-static approximation,
neglecting time derivatives against radial derivatives and against explicit factors of
$1/r$.\footnote{The approximation becomes exact when neither the cosmology nor the EFT coefficients evolve, e.g.\ for a shift-symmetric theory on an asymptotically Minkowski or de Sitter background.
In this case, both the geometric invariants and the EFT coefficients are functions of $r$ alone.}
Note that since $t=\tau-\pi(r)$, staticity with respect to $\tau$ and to $t$ coincide.

On \eqref{eq:metric4f} the background building blocks take the exact static form
\be 
\bar z = -e^{-2\nu} + e^{-2\mu}\pi'^2 \;, \qquad
\Kb = \frac{1}{e^{\nu+3\mu} r^2}\Big( e^{\nu+3\mu} r^2\, \bar n^r \Big)' \;, \qquad
\bar\sigma   =  \frac23 \bigg[ (\bar n^r)' + \bigg(\nu' - \frac1r \bigg)\bar n^r \bigg] \;,
\label{eq:exactblocks}
\ee
with  
\be
\bar n^r = -\frac{e^{-2\mu} \pi'}{\sqrt{-\bar z}} \;.
\label{eq:nr}
\ee
The intrinsic curvatures $\barR$ and $\bar r$ of the anisotropic induced metric
$h_{ij}\,\de x^i \de x^j = (e^{2\mu} - e^{2\nu}\pi'^2)\,\de r^2 + e^{2\mu} r^2 \de\Omega^2$
are given explicitly in App.~\ref{app:einstein}, where the building blocks are also
recorded for an arbitrary radial parametrization.

On \eqref{eq:metric4f}, the independent non-vanishing mixed components of the background Einstein tensor
take the static form
\begin{align}
\bar G^\tau_{\;\tau} &= e^{-2\mu}\bigg( 2\mu'' + \mu'^2 + \frac{4\mu'}{r} \bigg) \;, \\
\bar G^r_{\;r} & = e^{-2\mu}\bigg( \mu'^2 + 2\mu'\nu' + \frac{2\mu'}{r} + \frac{2\nu'}{r} \bigg) \;, \\
\bar G^\theta_{\;\theta} &= e^{-2\mu}\bigg( \mu'' + \nu'' + \nu'^2 + \frac{\mu' + \nu'}{r} \bigg) \;, \\
\bar G^\tau_{\;r} &= \pi'\big( \bar G^r_{\;r} - \bar G^\tau_{\;\tau} \big)
= - 2 e^{-2\mu}\pi' \bigg( \mu'' + \frac{\mu' - \nu'}{r} - \mu' \nu' \bigg) \;.
\label{eq:Gstatic}
\end{align}
The first equality in the last equation follows from the fact that $\bar G^r_{\;\tau} = 0$ on a static
configuration, and that 
for any symmetric tensor $S^\mu_{\;\nu}$ with the symmetries
of the background---and in particular for the field equations \eqref{eq:modEinstein}
themselves---one has
\be
S^\tau_{\;r} \;=\; \pi'\big( S^r_{\;r} - S^\tau_{\;\tau} \big)
+ \big( \pi'^2 - e^{2\mu-2\nu} \big)\,    S^r_{\;\tau} \;.
\label{eq:GtaurId}
\ee

It is convenient to define
\be
\begin{split}
{\cal B} & \equiv \beta' + (\alpha\bar\sigma)' + 3\bigg(\mu' + \frac1r \bigg) \alpha\bar\sigma \;, \\
{\cal F} & \equiv \frac1{r} \bigg[ {2\Ms^{2} f'\,(1+r\mu')\,e^{-2\mu}} \bigg] \;, \label{eq:Bdef} \\
\mQ & \equiv \Ms^{2} f \left( \bar G^\tau_{\;\tau} - \bar G^r_{\;r} \right)
+ {\cal F} + \bar\rho_{\rm m} + \bar p_{\rm m}  \;.
\end{split}
\ee
The combination ${\cal B}$ collects the contributions of $\beta$ and $\alpha$ to the components of \eqref{eq:modEinstein} with an upper $\tau$ index. Since $\alpha^\mu_\nu$ is a spatial tensor, its algebraic terms in \eqref{eq:Tphi} drop out of these components, and $\alpha$ enters them only through the two divergence terms, which combine with $\beta'$ into ${\cal B}$.
The $\bar {\cal E}^\tau_{\ \tau}=0$, $\bar {\cal E}^r_{\ r}=0$ and $\bar {\cal E}^\tau_{\ r}=0$
equations---the last one normalized by a factor $\sqrt{-\bar z}$---read, in the quasi-static
limit,
\begin{align}
\Lambda - c\, \bar z + \frac{e^{-2\mu}\pi'}{\sqrt{-\bar z}}\,{\cal B}
+ {\cal F}\left( 1 + \frac{e^{-2\nu}}{\bar z} \right)
+ \Ms^{2} f\, \bar G^\tau_{\;\tau} + \bar\rho_{\rm m} &= 0 \;, \label{eq:exactTT}\\[4pt]
\Lambda + c\, \bar z - {\cal F}\,\frac{e^{-2\nu}}{\bar z}
+ \Ms^{2} f\, \bar G^r_{\;r} - \bar p_{\rm m} &= 0 \;, \label{eq:exactRR}\\[4pt]
{\cal B}  - \frac{\pi'}{\sqrt{-\bar z}}\, \mQ & = 0  \;,  \label{eq:exactTR}
\end{align}
where $\bar G^\mu_{\;\nu}$ is given by \eqref{eq:Gstatic}, and we have taken the matter fluid to be in equilibrium, $\bar u^\mu = e^{-\nu}\delta^\mu_\tau$, so that it obeys the hydrostatic condition
\be
\bar p'_{\rm m} = -( \bar  \rho_{\rm m} + \bar  p_{\rm m})\, \nu' \;.
\label{eq:hydrostatic}
\ee

The fourth equation, $\bar {\cal E}^\theta_{\ \theta}=0$,  gives a linear first-order ordinary
differential equation for $\alpha \bar\sigma$. To obtain it, one removes $\Lambda$ and $c$ by
subtracting \eqref{eq:exactRR}---they enter the $\bar {\cal E}^\theta_{\ \theta}=0$ and $\bar {\cal E}^r_{\ r}=0$ equations in the same
combination $\Lambda + c\bar z$---and trades $\beta'$ for the quantity that \eqref{eq:exactTR}
actually determines, ${\cal B}$, using Eq.~\eqref{eq:Bdef}.
%\footnote{See more detailed explanation in App.~\ref{app:einstein}.} 
This thus gives
\be
(\alpha\bar\sigma)' + \bigg\{ -\frac{1}{\bar z} \bigg[ \big( e^{-2\nu} - \bar z \big) \nu'
- e^{-2\nu} \bigg( \mu' - \frac{\pi''}{\pi'} \bigg) \bigg] + 2 \bigg( \mu' + \frac1r \bigg) \bigg\}
\, \alpha\bar\sigma = {\cal S}(r)  \;,
\label{eq:alphaODE}
\ee
where the source ${\cal S}(r)$ is given by
\begin{align}
{\cal S}(r) &= \frac{2}{3\sqrt{-\bar z}} \bigg\{ \pi' \mQ
+ \frac{\Ms^2}{\pi'} \bigg[ e^{2\mu}\, \bar z\, f \left( \bar G^r_{\;r} - \bar G^\theta_{\;\theta} \right)
- \bar z \left( \mu' + \nu' + \frac1r \right) f' \nonumber \\
&\qquad\qquad + e^{-2\nu} \left( f'' - \bigg( 3\mu' + \nu' + \frac2r + \frac{\bar z'}{\bar z} \bigg) f' \right) \bigg] \bigg\} \;.
\end{align}

Several remarks are in order. First, notice that in the GR limit ($f = 1$, $\Ms=\Mpl$, all other coefficients
vanishing) one recovers the standard equations, e.g.\ Eq.~\eqref{eq:exactTT} gives
$\nabla^2 \mu = -\bar\rho_{\rm m}/2\Mpl^2$ at leading order in the potentials.  More
generally, in this limit Eqs.~\eqref{eq:exactTT}--\eqref{eq:exactRR}, together with the
hydrostatic condition \eqref{eq:hydrostatic}, are the relativistic stellar-structure
(Tolman--Oppenheimer--Volkoff) equations in isotropic coordinates; the tadpole
coefficients $\{\Lambda,c,\beta,\alpha\}$ deform them into their modified-gravity
extension.
Second, the system can be solved for $\{\Lambda, c, {\cal B}\}$ in closed form:
\eqref{eq:exactTR} gives ${\cal B}$, and
\be
c = -\,\frac{e^{-2\nu}}{2\bar z^{2}}\,\big( \mQ - 2{\cal F} \big) \;, \qquad
\Lambda = \frac{e^{-2\nu}}{2\bar z}\,\mQ + \bar p_{\rm m} - \Ms^{2} f\, \bar G^r_{\;r} \;,
\label{eq:tadsolved}
\ee
all three algebraic in the profile, $f$ and the matter variables. Equation \eqref{eq:alphaODE} then gives $\alpha\bar\sigma$ up to one
integration constant, fixed by $\alpha\bar\sigma \to 0$ at spatial infinity or by regularity at
the center---compatibility of the two being a first, mild constraint on the profile---and
$\beta'$ follows last from Eq.~\eqref{eq:Bdef}. The function $f(r)$ is left undetermined by the
background equations: as discussed in Sec.~\ref{sec:imposeCR}, it is fixed (or left free) by
the consistency relations, depending on the theory class. 
%\textcolor{blue}{We illustrate the reconstruction with three explicit examples from the literature in App.~\ref{app:examples}}.
Finally, eliminating $\mQ$ between \eqref{eq:exactTR} and \eqref{eq:tadsolved} gives the scalar-field equation,
\be
{\cal B} = -\,2\,c\,e^{2\nu}\pi'\,(-\bar z)^{3/2} + 2\,{\cal F}\,\frac{\pi'}{\sqrt{-\bar z}} \;,
\label{eq:scalarEOM}
\ee
the combination of \eqref{eq:exactTT}--\eqref{eq:exactTR} that contains neither second derivatives of the metric potentials nor $\Lambda$ or the matter variables.

%%%%%%%%%%%%%%%%%%%%%%%%%%%%%%%%%%%%%%%%%%%%%%%%%%%%%%%%%%%%%%%%%%%%%%%%%%%%%%%%%%

\section{Connection with  the EFT of dark energy}
\label{sec:DEconnection}

The EFT of dark energy and the EFT of compact objects are expansions of the same
unitary-gauge action around two different backgrounds: the former around FLRW, the latter
around the inhomogeneous background of the object. If the complete tower of cosmological
operators is retained, the relation between them is an exact change of expansion point. 
To make this relation explicit, we split every
perturbation defined with respect to the cosmological background into the deviation of the
object's background from FLRW plus the perturbation around the object,
\be
\begin{split}
\delta X |_{\rm c} &\equiv X - \bar X_{\rm c} = \delta X + \Delta X \;, \\
\delta X &\equiv X - \bar X \;, \qquad \Delta X \equiv \bar X - \bar X_{\rm c} \;,
\end{split}
\label{eq:split}
\ee
where a bar denotes the background of the object, the subscript ${\rm c}$ the FLRW
background, and $\delta X$ (without subscript) the perturbation around the object. In a screened region the background deviations $\Delta X$ need not be perturbatively small, while $\delta X$ remains small. We first illustrate the construction in the $k$-essence
case, where only powers of $\delta z$ appear.

\subsection{$k$-essence}
\label{sec:kessenceDE}

Consider the EFT of dark energy containing arbitrary powers of $\delta z|_{\rm c} = z+1$,
\begin{align}\label{eq:DEkess}
    S_{\rm DE} = \int {\rm d}^4x \sqrt{-g}\bigg[\frac{M_{\rm Pl}^2}{2}\,\Rfour - \Lambda^{\rm c}(\tau)  - c^{\rm c}(\tau)\, z + \sum_{n = 2}^\infty \frac{m_n^{4\,\rm c}(\tau)}{n!} \big(\delta z|_{\rm c}\big)^n \bigg] \;.
\end{align}
Using the split \eqref{eq:split}, $\delta z|_{\rm c} = \delta z + \Dz$ with
$\Dz = 1 + \bar z$, and expanding the powers with the binomial theorem,
$(\delta z|_{\rm c})^n = \sum_k \binom{n}{k} \Dz^{n-k}\, \delta z^k$, the action
reorganizes into the form \eqref{eq:eft_P(X)} of the EFT around the object, with
coefficients
\begin{align}
    c &= c^{\rm c} - \sum_{n\geq 2} \frac{m_n^{4\,\rm c}}{(n-1)!}\, \Dz^{n-1} \;, \nonumber\\
    \Lambda &= \Lambda^{\rm c} + \sum_{n \geq 2} m_n^{4\,\rm c} \left[ \frac{(n-1)\,\Dz^{n}}{n!} - \frac{\Dz^{n-1}}{(n-1)!} \right] \;, \label{eq:kessdict}\\
    m_k^4 &= \sum_{n\geq k} \frac{m_n^{4\,\rm c}}{(n-k)!}\, \Dz^{n-k} \;, \qquad k \geq 2 \;. \nonumber
\end{align}
The tadpole sector carries \emph{all} the nonlinearities: $\Lambda$ and $c$ resum
the entire tower of EFT of dark energy operators evaluated on the background deviation $\Dz$,
while the quadratic and higher coefficients are the re-expansion of one and the same function
about the new background point. This class of theories screens through the kinetic
($k$-mouflage) mechanism \cite{Babichev:2009ee,Brax:2012jr,Brax:2014gra,Kuntz:2019plo,terHaar:2020xxb,Bezares:2021yek,Shibata:2022gec,Lara:2022gof,Boskovic:2023dqk,Cayuso:2024ppe}:
close to the object $\Dz = {\cal O}(1)$, and truncating \eqref{eq:kessdict} at any finite order
in $\Dz$ would discard part of the nonlinear structure responsible for screening. Inserting
\eqref{eq:kessdict} into the background equations yields the nonlinear equation for the scalar
profile; we carry out the analogous derivation for cubic Horndeski in Sec.~\ref{sec:application}.

The dictionary is consistent with the covariant matching of
Sec.~\ref{sec:kessenceCR}: identifying $m_n^{4\,\rm c} = q^{2n}  P^{(n)}(-q^2)$,
$c^{\rm c} = -q^2 P_X(-q^2)$ and $\Lambda^{\rm c} = -q^2 P_X(-q^2) - P(-q^2)$, the sums in
\eqref{eq:kessdict} are the Taylor re-expansions of \eqref{eq:PXdictionary} about
$X = -q^2$.\footnote{As a simple check, for
$P(X) = -X/2 + X^2/\Lambda_2^4$, where $\Lambda_2$ is some mass scale, one finds $m_2^4 = m_2^{4\,\rm c} = 2q^4/ \Lambda_2^4$
and $c = q^2/2 - m_2^4\, \bar z$, in agreement with the direct expansion.}
Equivalently, the coefficients \eqref{eq:kessdict} satisfy the consistency relations
\eqref{eq:consis_spa_PX} identically and reduce to their EFT of dark energy values as $\Dz\to0$:
integrating the consistency relations with these boundary conditions, as in
Sec.~\ref{sec:kessenceCR}, reproduces \eqref{eq:kessdict}.

%\subsection{EFT of dark energy of GLPV theories}
\subsection{GLPV theories}
\label{sec:GLPVdict}

We now repeat the construction of the previous subsection for the full GLPV class. To
specify the EFT of dark energy action, we consider the operators that are most relevant in the
quasi-static limit, expanded around a cosmological background (see
e.g.,~\cite{Creminelli:2017sry}),\footnote{In the notation of Ref.~\cite{Creminelli:2017sry}, the normalizations of the parameters in Eqs.~\eqref{eq:MY} and \eqref{CV} differ at $\Dz=0$: one has $m_4^2(\bar z=-1) = 2m_4^{2\rm c}$ and, because Eq.~\eqref{CV} is written with ${}^{(4)}\!R$ rather than ${}^{(4)}{\cal R}$, $M_1^3(\bar z=-1) = -m_3^{3\rm c} + \Ms^2\dot f^{\rm c}$ and $m_2^4 (\bar z=-1) = m_2^{4\rm c} + \tfrac34\Ms^2\dot f^{\rm c}H$; see Eqs.~\eqref{eq:quaddictfirst}--\eqref{DEtoCOlast}.}
\begin{align}
S_{\rm DE} &=   \int\! \de^4x\sqrt{-g}\bigg[
\frac{\Ms^2}{2}f^{\rm c} (\tau) \,\Rfour -\Lambda^{\rm c} (\tau)   -c^{\rm c} (\tau) z
+\frac{m_2^{4{\rm c}}(\tau)}{2} \delta z^2-\frac{m_3^{3{\rm c}}(\tau) }{2} \delta z \delta K
+\frac{\tilde m_4^{2{\rm c}}(\tau) }{2} \delta z \R
\nonumber\\
&\hspace{4mm} -m_4^{2{\rm c}} (\tau) \,\delta\mathcal K_2 -\frac{m_5^{2{\rm c}}(\tau)}{2}\delta z \delta\mathcal K_2
-\frac{m_6^{\rm c}(\tau) }{3}\delta\mathcal K_3-\tilde m_6^{\rm c} (\tau) \,\delta z \delta\mathcal G_2
-\frac{m_7^{\rm c} (\tau) }{3}\delta z \delta\mathcal K_3\bigg]_{\rm c} \;,
\label{CV}
\end{align}
where the subscript ${\rm c}$ denotes that perturbations are taken with respect to a cosmological FLRW background, i.e., 
\be
\delta z |_{\rm c}= z + 1 \;, \qquad \delta K|_{\rm c} = K - 3 H \;, \qquad \delta K^{\mu}_{ \nu}|_{\rm c} = K^{\mu}_{ \nu} - H h^{\mu}_{ \nu} \;,  
\ee
while we assume a spatially flat universe so that $\R$ has no FLRW background. 
Recall that for Horndeski theories $\tilde m_4^2{}^{\rm c} = m_4^2{}^{\rm c}$ and $\tilde m_6^{\rm c} = m_6^{\rm c}$.
The action \eqref{CV} is a truncation, which retains the operators that dominate the quasi-static, subhorizon dynamics responsible for Vainshtein screening~\cite{Creminelli:2017sry}. Higher powers of $\delta z|_{\rm c}$, generated by the general $z$-dependence of the functions in Eq.~\eqref{full_action}, can be included by the same re-expansion, as done for $k$-essence in Sec.~\ref{sec:kessenceDE}.

To simplify the mapping we can rewrite the term containing the four-dimensional scalar in terms of the Ricci scalar without the divergence term, i.e.,
\be
f^{\rm c}(\tau) \Rfour     = f^{\rm c} (\tau) \Rfourcal - 2 \sqrt{-z} \dot f^{\rm c}(\tau) K  + (\text{boundary terms})\;,
\label{eq:fRrewrite}
\ee
where the equality comes from using Eq.~\eqref{fourRicci} and integrating by parts. Moreover, using the split \eqref{eq:split} for every variable, the background deviations are
now 
\begin{equation}
\Dz=1+\bar z,\qquad \DK^\mu_\nu=\Kb^\mu_\nu-H h^\mu_\nu,\qquad \DR^\mu_\nu={}^{(3)}\!\bar R^\mu_\nu \;.
\end{equation}
Their traceless parts coincide with the object's own,
$\Dsig^\mu_\nu=\sib^\mu_\nu$, $\Dr^\mu_\nu=\rb^\mu_\nu$. Moreover, it is convenient to define the shift invariants  
\begin{align}
\DKtwo &=\DK^2-\DK^\mu_\nu\DK^\nu_\mu \;, \\
\DKthree&=\DK^3-3\DK\,\DK^\mu_\nu\DK^\nu_\mu+2\DK^\mu_\nu\DK^\nu_\rho\DK^\rho_\mu \;, \\
\DGtwo&=\DK^\mu_\nu\DR^\nu_\mu-\frac12\DK\,\DR \;.
\end{align}
Substituting into Eq.~\eqref{CV} and collecting to quadratic order reproduces the operator form \eqref{eq:MY} exactly, within the truncation \eqref{CV}. The resulting compact object coefficients in terms of the EFT of dark energy
ones are, for the tadpole sector,
\begin{align}
\Ms^2 f&=\Ms^2 f^{\rm c} +\Dz\,\mu_1^2,\label{DEtoCOfirst} \\
c &=c^{\rm c} - \frac{\Ms^2 \dot f^{\rm c} \Kb }{2 \sqrt{1- \Delta z}}  -m_2^{4{\rm c}}\Dz+ \frac12 m_3^{3{\rm c}} \DK-\frac12\tilde m_4^{2{\rm c}}\DR
+\frac12 m_5^{2{\rm c}}\DKtwo+\tilde m_6^{\rm c}\DGtwo+\frac13 m_7^{\rm c}\DKthree,\\
\beta&= \Ms^2 \sqrt{1-\Dz} \dot f^{\rm c} - \frac23\Dz\,\mu_1^2\,\Kb + \frac12 m_3^{3{\rm c}}\Dz + \frac43 m_4^{2{\rm c}}\DK
+\frac23 m_5^{2{\rm c}}\Dz\,\DK-\frac16\tilde m_6^{\rm c}\Dz\,\DR \nonumber \\
& \qquad +\frac13\big(m_6^{\rm c}+m_7^{\rm c}\Dz\big)\DKtwo, \label{eq:betaEFTdic}\\
\alpha^\mu_\nu&=\big(\Dz\,\mu_1^2-2m_4^{2{\rm c}}-m_5^{2{\rm c}}\Dz\big)\Dsig^\mu_\nu
+\tilde m_6^{\rm c}\Dz\,\Dr^\mu_\nu
-2\big(m_6^{\rm c}+m_7^{\rm c}\Dz\big)\big[\DK\,\Dsig^\mu_\nu-  \Delta K^{\langle \mu}_\rho \Delta K ^\rho_{\nu \rangle}    \big],  \\
\gamma^\mu_\nu&=\tilde m_6^{\rm c}\,\Dz\,\Dsig^\mu_\nu,  \\
\Lambda  & =\frac{\Ms^2}{2}f \,\bRfourcal -c \bar z-\beta\Kb
-\alpha^\mu_\nu\sib^\nu_\mu-\gamma^\mu_\nu\rb^\nu_\mu-\bar{\mathcal L}_{\rm c } \label{eq:LamCOdict}
\end{align}
where $\bar{\mathcal L}_{\rm c}$ is the Lagrangian of \eqref{CV}, rewritten using \eqref{eq:fRrewrite} and evaluated on the background of the object, i.e.\ with $\delta X|_{\rm c}\to\Delta X$.
The corresponding dictionary for the quadratic-sector coefficients  is given in
App.~\ref{app:dictionary}, Eqs.~\eqref{eq:quaddictfirst}--\eqref{eq:luminalCO}.

The construction above does not assume any symmetry for the background of the object:
Eq.~\eqref{eq:MY} applies to an arbitrary inhomogeneous background, and the mapping
\eqref{DEtoCOfirst}--\eqref{eq:LamCOdict} is the re-expansion of \eqref{CV} around it.
All the information about the change of background is encoded in the dependence of the
tadpole coefficients on the deviations $\Delta X$: replacing them by the cosmological
perturbations, $\Delta X \to \delta X|_{\rm c}$, in
\eqref{DEtoCOfirst}--\eqref{eq:LamCOdict} returns the action \eqref{CV}. 
We have also checked that, written in terms of the $\alpha_i$, this substitution reproduces the quasi-static action of \cite{Crisostomi:2019yfo} (App.~\ref{app:dictionary}).

Therefore, the tadpole equations reproduce the nonlinear field equations of the EFT of dark energy on any configuration. Since the coefficients descend from a single Lagrangian, they automatically satisfy the consistency relations and the tadpole--quadratic identities. On a generic spherical background ($\bar z'$, $\bar\sigma$, $\mJ\neq0$) obeying the degeneracy condition, the quadratic dictionary \eqref{eq:quaddictfirst}--\eqref{DEtoCOlast} is thus exactly what the reconstruction \eqref{eq:closedlamhat}--\eqref{eq:closedZ} returns from the tadpoles \eqref{DEtoCOfirst}--\eqref{eq:LamCOdict}. In particular, the two functions left free by the reconstruction, $f$ and $\gamma$, reduce to $f^{\rm c}$ and $0$ at $\Dz=0$, their first variation away from FLRW is controlled by $\tilde m_4^{2\rm c}$ and $\tilde m_6^{\rm c}$, and their full radial profile depends on the operators omitted in \eqref{CV}.

%%%%%%%%%%%%%%%%%%%%%%%%%%%%%%%%%%%%%%%
\section{Screening}
\label{sec:application}
%%%%%%%%%%%%%%%%%%%%%%%%%%%%%%%%%%%%%%%

A compact object is \emph{screened} when the scalar force it sources is suppressed relative to Newtonian gravity within a characteristic radius $r_V$; in the variables of Sec.~\ref{sec:staticbg}, $H\pi'\ll\nu'\sim\mu'$ for $r\lesssim r_V$. Focusing on cubic Horndeski theory, we now show that the equation governing screening follows from the background equations of Sec.~\ref{sec:staticbg} once the consistency relations are imposed.

In this case $\Ms^2 f=\Mpl^2$, $\alpha^\mu{}_\nu=\gamma^\mu{}_\nu=0$, and the only quadratic coefficients are $M_1^3$ and $m_2^4$. The consistency relations fix all coefficients in terms of two kinetic functions, $c_0$ and $\beta_{,\bar z}$, and the integration function in $\Lambda_0$, see Eq.~\eqref{eq:screen_cubic_structure}. For static configurations we can take $c_0=c_0(\bar z)$, $\beta=\beta(\bar z)$ and the integration function in $\Lambda_0$ constant. The quantities \eqref{eq:Bdef} reduce to ${\cal F}=0$, ${\cal B}=\beta'$ and $\mQ=\Mpl^2(\bar G^\tau{}_\tau-\bar G^r{}_r)+\bar\rho_{\rm m}+\bar p_{\rm m}$. Equating Eqs.~\eqref{eq:tadsolved} and \eqref{eq:scalarEOM} to \eqref{eq:screen_cubic_structure}, and replacing the equation for $\Lambda$ by its sum with $\bar z$ times the one for $c$, gives
\begin{align}
\mQ
&=-2\bar z^2e^{2\nu} \left( c_0+\beta_{,\bar z}\bar K \right) \;,
\label{eq:screen_cubic_matching1} \\
\Mpl^2\bar G^r{}_r
&=\bar p_{\rm m} - \Lambda_0-\bar z\,c_0 \;,
\label{eq:screen_cubic_rr}\\
\beta_{,\bar z}\bar z'
&=-2\left(c_0+\beta_{,\bar z}\bar K\right)e^{2\nu}\pi'(-\bar z)^{3/2} \;.
\label{eq:screen_cubic_profile_first}
\end{align}
Since $\alpha=0$ by \eqref{eq:tqid2sph}, the angular equation \eqref{eq:alphaODE} degenerates into ${\cal S}=0$, which follows from \eqref{eq:screen_cubic_matching1}--\eqref{eq:screen_cubic_profile_first} and \eqref{eq:hydrostatic} through the Bianchi identity (see Sec.~\ref{sec:genbg}). These three equations therefore determine the geometry and the scalar profile for given $c_0$, $\beta_{,\bar z}$, constant part of $\Lambda_0$ and matter. Conversely, given the profiles, they reconstruct $c_0$, $\beta_{,\bar z}$ and $\Lambda_0$; in this direction the consistency relation $(\Lambda_0+\bar z\,c_0)'=c_0\,\bar z'$ is no longer automatic and is equivalent to ${\cal S}=0$, the one condition on the input profile.

\subsection{Cosmological solution}

Before switching on a source, we derive the cosmological solution from
Eqs.~\eqref{eq:screen_cubic_matching1}--\eqref{eq:screen_cubic_profile_first},
assuming $\bar\rho_{\rm m} = \bar p_{\rm m} =0$.
We look for a solution with $\bar z=-1$ and $\pi'\neq0$ away from the centre,\footnote{The alternative $\pi'=0$ makes the constant-$\phi$ slices coincide with the static ones; a constant $\bar z$ then forces $\nu$ to be constant and $\bar K=0$, a branch that cannot approach FLRW.} and assume $\beta_{,\bar z}(-1)\neq0$.
Since $\bar z'=0$, Eq.~\eqref{eq:screen_cubic_profile_first} gives $c=c_0(-1)+\beta_{,\bar z}(-1)\,\bar K=0$, so that $\bar K$ is constant as well, and Eq.~\eqref{eq:screen_cubic_matching1} gives $\mQ=0$. By Eq.~\eqref{eq:screen_cubic_rr}, $\bar G^r{}_r$ is then a constant, which we denote by $-3H^2$, and the geometry is determined by
\be
\bar G^\tau{}_\tau=\bar G^r{}_r=-3H^2 \;.
\label{eq:screen_cubic_dS_G}
\ee

Using $\bar G^\tau{}_\tau = 4e^{-5\mu/2}\nabla^2 e^{\mu/2}$, the $\tau\tau$ component can be written as a Lane--Emden equation of index 5 for $e^{\mu/2}$, the $rr$ component is then linear in $\nu'$, and $\bar z=-1$ fixes $\pi'$ algebraically. Imposing $\mu(0)=0$, regularity at the centre and the expanding branch, we find
\be
e^{\nu_{\rm c}}=\frac{4-H^2r^2}{4+H^2r^2} \;, \qquad
e^{\mu_{\rm c}}=\frac{4}{4+H^2r^2} \;, \qquad
\pi_{\rm c}=\frac{1}{H} \ln\left(\frac{4-H^2r^2}{4+H^2r^2}\right) \;,
\label{eq:screen_cubic_dSexact}
\ee
i.e.\ de Sitter space in isotropic static coordinates, where the subscript ${\rm c}$ denotes the cosmological solution. For $r\ll H^{-1}$, $\pi'_{\rm c}\simeq-Hr$ is the Hubble flow of the flat FLRW slices. Substituting \eqref{eq:screen_cubic_dSexact} in \eqref{eq:exactblocks} gives $\bar K_{\rm c}=3H$. Defining
\be
\alpha_{\rm B}\equiv-\frac{\beta_{,\bar z}(-1)}{\Mpl^2H} \;,
\label{eq:alphaB_screen}
\ee
which by Eq.~\eqref{eq:betaEFTdic} coincides with \eqref{alphadefs} evaluated on this de Sitter solution, the conditions $c=0$ and $\bar G^r{}_r=-3H^2$ read
\be
c^{\rm c}=c_0(-1)-3\alpha_{\rm B}\Mpl^2H^2=0 \;, \qquad
\Lambda^{\rm c}=\Lambda_0(-1)-3\alpha_{\rm B}\Mpl^2H^2=3\Mpl^2H^{2} \;.
\label{eq:screen_cubic_dSconditions}
\ee
A vacuum energy in the matter sector, $\rho_{\rm m}^{\rm c} = -p_{\rm m}^{\rm c} = \Mpl^2 \Lambda_{\rm cc}$ with $\Lambda_{\rm cc}$ the bare cosmological constant, can be absorbed into the constant part of $\Lambda_0$.

\subsection{Subhorizon solution}

Using Eqs.~\eqref{eq:exactblocks} and \eqref{eq:nr} to express $\bar z$, $\bar z'$ and $\bar K$ in terms of $\nu$, $\mu$ and $\pi$, Eq.~\eqref{eq:screen_cubic_profile_first} becomes
\be
\beta_{,\bar z}(\bar z)
\left[
e^{-2\mu}
\left(2\mu'+\nu'+\frac2r\right)\pi'^2
-e^{-2\nu}\nu'
\right]
=
c_0(\bar z)\sqrt{-\bar z}\,\pi' \;,
\label{eq:screen_cubic_profile_exact}
\ee
with $\bar z=-e^{-2\nu}+e^{-2\mu}\pi'^2$. The terms containing $\pi''$ in $\bar z'$ and $\bar K$ cancel, so this is an algebraic equation for $\pi'$. Together with \eqref{eq:screen_cubic_matching1}, \eqref{eq:screen_cubic_rr}, \eqref{eq:hydrostatic} and an equation of state for matter, it gives a closed first-order system for $(\mu,\mu',\nu,\pi',\bar p_{\rm m})$, which can be integrated for relativistic sources.

In the subhorizon limit, $r\ll H^{-1}$, we expand around the cosmological solution, $\nu=\nu_{\rm c}+\delta\nu$, $\mu=\mu_{\rm c}+\delta\mu$ and $\pi=\pi_{\rm c}+\delta\pi$, with $\nu_{\rm c},\mu_{\rm c}={\cal O}(H^2r^2)$, $\pi_{\rm c}'\simeq-Hr$, $\partial_r\sim1/r$, $c_0,\Lambda_0\sim\Mpl^2H^2$ and $|\alpha_{\rm B}|\lesssim1$. We also work at leading order in the compactness of the source, as in the Newtonian limit of GR: the potentials are of order $G_{\rm N}m/r$, so that terms quadratic in them, the pressure, and the running $\beta_{,\bar z}=-\alpha_{\rm B}\Mpl^2H+{\cal O}(\Delta z)$, with
\be
\Delta z\simeq2(\delta\nu-Hr\,\delta\pi')+\delta\pi'^{2}={\cal O}(G_{\rm N}m/r) \;,
\label{eq:screen_cubic_Dz}
\ee
can be dropped. The scalar nonlinearity must instead be kept, because in the screened region $(2/r)\,\delta\pi'^{2}\sim G_{\rm N}m/r^{2}\sim\delta\nu'$. In this limit $c\simeq-\alpha_{\rm B}\Mpl^2H\,\Delta K$, with $\Delta K\equiv\bar K-3H\simeq-\nabla^{2}\delta\pi$ and $\nabla^{2}\delta\pi\equiv r^{-2}(r^{2}\delta\pi')'$, and Eqs.~\eqref{eq:screen_cubic_rr}, \eqref{eq:screen_cubic_matching1} and \eqref{eq:screen_cubic_profile_exact} reduce to
\begin{align}
(\delta\mu+\delta\nu)' &= 0 \;, \label{eq:screen_cubic_rr_weak}\\
\nabla^{2}\big(\delta\mu+\alpha_{\rm B}H\,\delta\pi\big) &= -\frac{\bar\rho_{\rm m}}{2\Mpl^2} \;, \label{eq:screen_cubic_tt_weak}\\
\frac{2}{r}\,\delta\pi'^{2}-H\,\delta\pi'-\delta\nu' &= 0 \;. \label{eq:screen_cubic_scalar_weak}
\end{align}
The cosmology enters through the term $-H\delta\pi'$, which combines the cross term $-2Hr\,\delta\pi'$ in $\bar z$ with $c_0(-1)=3\alpha_{\rm B}\Mpl^2H^2$, and through the boundary condition $\delta\nu\to0$ far from the source. The scalar enters the metric equations only through the total divergence $\alpha_{\rm B}H\,\nabla^{2}\delta\pi$, so \eqref{eq:screen_cubic_tt_weak} integrates once. With the enclosed mass $m(r)=4\pi\int_0^r\de\tilde r\,\tilde r^{2}\bar\rho_{\rm m}(\tilde r)$, $G_{\rm N}=1/(8\pi\Mpl^{2})$ and regularity at the centre, one finds
\be
\delta\nu' = -\delta\mu' = \frac{G_{\rm N} m(r)}{r^{2}}+\alpha_{\rm B}H\,\delta\pi' \;.
\label{eq:screen_cubic_potentials}
\ee
Substituting into \eqref{eq:screen_cubic_scalar_weak} gives a closed equation for the scalar gradient,
\be
\frac{2}{r}\,\delta\pi'^{2}-{\cal D}\,\delta\pi'-\frac{G_{\rm N} m(r)}{r^{2}}=0 \;, \qquad
{\cal D}\equiv (1+ \alpha_{\rm B} )H \;.
\label{eq:screen_cubic_polynomial}
\ee
For ${\cal D}>0$, the branch that vanishes when the source is removed, and hence matches the cosmological solution, is
\be
\delta\pi'(r)=\frac{{\cal D}r}{4}\left[1-\sqrt{1+\frac{8G_{\rm N} m(r)}{{\cal D}^{2}r^{3}}}\,\right] \;,
\label{eq:screen_cubic_solution}
\ee
both inside and outside the source. Outside, $m$ is constant and the two terms under the square root balance at the Vainshtein radius
\be
r_V\equiv 2 \left( \frac{G_{\rm N} m}{{\cal D}^{2}} \right)^{1/3}\;.
\label{eq:screen_cubic_rV}
\ee
For ${\cal D}\sim H$, $(Hr_V)^{3}\sim G_{\rm N} m H\ll1$, so $r_V\ll H^{-1}$ for any astrophysical object, and we assume the object to lie well inside its Vainshtein radius. 

Outside the Vainshtein radius, $r_V\ll r\ll H^{-1}$, the linear term dominates,
\be
\delta\pi' \simeq -\frac{G_{\rm N} m}{{\cal D}\,r^{2}} \;, \qquad
\delta \nu' \simeq \frac{G_{\rm N} m}{(1+\alpha_{\rm B} )r^2} \;,
\label{eq:pipoutside}
\ee
at leading order in $r_V/r$, which is the standard linear quasi-static result for cubic Horndeski theories~\cite{Gleyzes:2014rba}.\footnote{\label{footnote:alpha_B}This is the quasi-static result of \cite{Gleyzes:2014rba} [Eqs.~(139)--(140)], $8\pi G_{\rm eff}\Mpl^2=1+2\alpha_{\rm B}^2/(\hat\alpha\, c_s^2)$ with $\Psi=\Phi$ and $\hat\alpha\equiv\alpha_{\rm K}+6\alpha_{\rm B}^2$, evaluated for $\alpha_{\rm M}=\alpha_{\rm T}=0$ on de Sitter without background matter, where $\hat\alpha\, c_s^2=-2\alpha_{\rm B}(1+\alpha_{\rm B})$. Stability requires $\hat\alpha\, c_s^2>0$, i.e., $-1<\alpha_{\rm B}<0$, consistently with ${\cal D}>0$.}
Outside the source but inside the Vainshtein radius, $r\ll r_V$, the nonlinear term dominates and, at leading order in $r/r_V$, $\delta\pi'\simeq-\sqrt{G_{\rm N}m/(2r)}$. This is the characteristic cubic-Vainshtein scaling $r^{-1/2}$: the scalar contribution to \eqref{eq:screen_cubic_potentials} is suppressed by $(r/r_V)^{3/2}$, and GR is recovered.

\begin{figure}[t]
\centering
\includegraphics[width=0.57\textwidth]{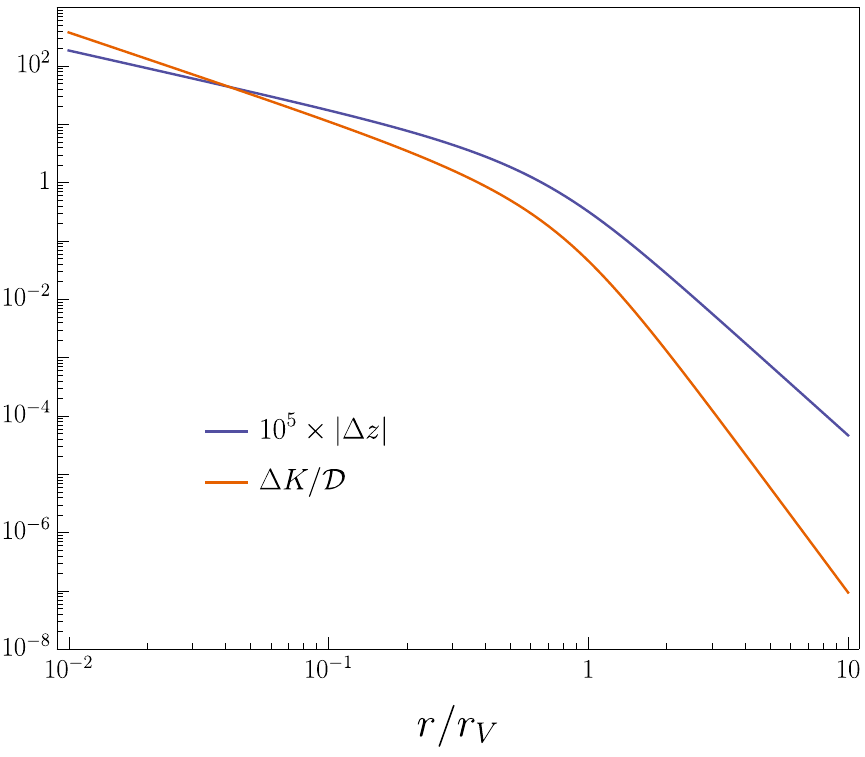}
\caption{~$10^5 \times |\Delta z|$ (blue) and $\Delta K/\mathcal{D}$ (orange) as functions of $r/r_V$, for $r_V \simeq 10^{-2} H^{-1}$ and $\alpha_{\rm B} \simeq -10^{-2}$ (within the range required for scalar gradient stability on de Sitter); $\Delta K/\mathcal{D}$ depends only on $r/r_V$, see Eq.~\eqref{eq:DeltaK_D}. Deep inside $r_V$, $\Delta K/\mathcal{D}$ becomes large while $\Delta z$ remains small.}
\label{fig:plot_Delta_z_Delta_K_alpha_B}
\end{figure}

The solution also determines how the EFT coefficients around the object depart from their cosmological values. Expanding Eq.~\eqref{eq:screen_cubic_structure} around $\bar z=-1$ and $\bar K=3H$, and using $c^{\rm c}=0$ one finds at leading order in $\Delta z$
\be
M_1^3\simeq2\alpha_{\rm B}\Mpl^2H-2\beta_{,\bar z\bar z}(-1)\,\Delta z \;, \qquad
c\simeq-\alpha_{\rm B}\Mpl^2H\,\Delta K \;, \qquad
m_2^4\simeq m_2^{4\,\rm c}-\beta_{,\bar z\bar z}(-1)\,\Delta K \;.
\label{eq:screen_cubic_coeffs}
\ee
Within the truncation \eqref{CV}, $\beta_{,\bar z\bar z}=0$, while a cubic interaction of the Galileon form, $\beta\propto(-\bar z)^{3/2}$ as in Eq.~\eqref{eq:cubictad}, gives $\beta_{,\bar z\bar z}(-1)=\alpha_{\rm B}\Mpl^2H/2$.
The deviation of $M_1^3$ is controlled by $\Delta z={\cal O}(G_{\rm N}m/r)$ and is therefore small for a weakly gravitating source.\footnote{Inside the Vainshtein radius $\Delta z\simeq-\tfrac32\,G_{\rm N}m/r$. Outside, the terms linear in $m$ cancel between $\delta\nu$ and $-Hr\,\delta\pi'$, so one must expand Eq.~\eqref{eq:screen_cubic_solution} to next order in $r_V^3/r^3$; this gives $\Delta z\simeq-3H(G_{\rm N}m)^2/({\cal D}^3r^4)$, up to $r\sim(r_V^3/H^2)^{1/5}$, beyond which the ${\cal O}(H^2r^2)$ corrections dominate.}
The deviations of $c$ and $m_2^4$ are instead controlled by $\Delta K$ which, outside the source, follows from Eq.~\eqref{eq:screen_cubic_solution},
\be\label{eq:DeltaK_D}
\frac{\Delta K}{\cal D}=\frac34\left[\frac{1+r_V^3/(2r^3)}{\sqrt{1+r_V^3/r^3}}-1\right]  \;.
\ee
For $r\gg r_V$, $\Delta K/{\cal D}\simeq\tfrac{3}{32}\,(r_V/r)^{6}$, so $c$ and $m_2^4$ quickly approach their cosmological values. For $r\ll r_V$, instead, $\Delta K/{\cal D}\simeq\tfrac38\,(r_V/r)^{3/2}\gg1$: the large background extrinsic curvature enhances $c$ and $m_2^4$ by a factor of order $(r_V/r)^{3/2}$ relative to their cosmological scale, $\sim \Mpl^2 H^2$, even though the metric potentials, and hence $\Delta z$, remain small (see Fig.~\ref{fig:plot_Delta_z_Delta_K_alpha_B}). The shift of $m_2^4$ comes from the cubic operator $(\delta z|_{\rm c})^2\,\delta K|_{\rm c}$, absent from Eq.~\eqref{CV}: operators of higher order around FLRW feed into lower-order coefficients around the object.

%%%%%%%%%%%%%%%%%%%%%%%%%%%%%%%%%%%%%%%%%%%%

\section{Conclusions}\label{sec:conc}

We have developed the effective field theory (EFT) of perturbations on generic compact-object backgrounds with a \textit{timelike} scalar profile. 
This framework extends the EFT of \cite{Mukohyama:2022enj,Mukohyama:2022skk} by including the nonlinear self-interactions of the scalar field that are responsible for screening mechanisms in scalar-tensor theories.
It thus provides a unified description of theories beyond GR from the scales of compact objects to cosmological ones, and it accommodates the screening effects previously found within the EFT of dark energy.

Our broader aim is to describe cosmological dynamics, large-scale structure, galaxies, compact objects such as black holes and neutron stars, and other phenomena across a wide range of scales within a common framework with a timelike scalar profile. A key step is to understand how the effects of different structures in the cosmic hierarchy are transmitted across scales. In the EFT of \cite{Mukohyama:2022enj,Mukohyama:2022skk}, the coefficients of the action satisfy nontrivial consistency relations dictated by the pattern of symmetry breaking. These are differential equations on the hypersurfaces of constant scalar field, and therefore require boundary conditions to fully determine the coefficients. In the present paper, we have formulated these boundary conditions as matching conditions between hierarchical levels. This allows local strong-gravity structures and the global cosmological background to be consistently incorporated into a single EFT.

Although our ultimate goal is not limited to two hierarchical levels, the two-level configuration considered here is a first controllable and observationally relevant realization. Our treatment of the consistency relations and boundary conditions is universal and can be extended to nested multiscale hierarchies, possibly with hierarchy-dependent strong-coupling scales. Furthermore, the screened compact objects and cosmological solutions studied here provide standard building blocks for the strong-gravity and cosmological levels, respectively. We expect that assembling these and other building blocks within a single framework, while imposing the constraints arising at and inherited from all levels of the hierarchy, will lay the groundwork for systematic tests of gravity beyond general relativity.

In Sec.~\ref{sec:EFTCO}, we have reviewed the unitary-gauge construction, in which spatial diffeomorphism invariance on an inhomogeneous background is enforced by consistency relations among the EFT coefficients.
In Sec.~\ref{sec:reconstruction}, we have shown that for generic spherically symmetric backgrounds the
background equations, the consistency relations and the GLPV structural identities determine
the quadratic EFT on a prescribed background in closed form, up to two free functions in
GLPV theories, one in quartic GLPV or full Horndeski, and none in quartic Horndeski. We have
checked the reconstruction on known solutions of cubic Galileon, quartic Horndeski and
quartic beyond-Horndeski theories. 
We emphasize that reconstructing the EFT of compact objects with nonlinear interactions requires both the consistency relations and the background equations.
In Sec.~\ref{sec:DEconnection}, to make the connection to cosmology explicit, we have constructed the EFT of compact objects corresponding to a given EFT of dark energy. In particular, we have derived the dictionary between the coefficients of the two EFTs within GLPV theories. This shows that the tadpole sector of the EFT of compact objects already contains all the nonlinearities of the EFT of dark energy that are responsible for screening mechanisms. 
Finally, in Sec.~\ref{sec:application}, we have applied our EFT to cubic Horndeski theory as an illustrative example. 
By solving the consistency relations (Sec.~\ref{sec:CR}) for the tadpole coefficients subject to cosmological boundary conditions and substituting the solutions into the background equations (Sec.~\ref{sec:staticbg}), we have obtained the exact background equations for the metric and $\pi(r)$ and solved them
around de Sitter; in the subhorizon and weak-field limits they reduce to the standard
screening equation of cubic Horndeski theory. We have also shown that, inside the Vainshtein radius, the tadpole $c$ and the quadratic coefficient $m_2^4$ are enhanced by the large background extrinsic curvature, by a factor of order $(r_V/r)^{3/2}$, even though $\Delta z$ remains small.

There are several directions we would like to explore. 
First, as a direct application of the present work, our EFT can be used to compute observables of compact objects, such as tidal Love numbers and quasinormal-mode spectra. The gravitomagnetic tidal Love numbers have been calculated in \cite{Kobayashi:2025bdh} for a specific DHOST model in which Vainshtein screening is partially broken inside stars. A natural next step is to reproduce these results within our EFT and to extend them to generic compact-object backgrounds, including the even-parity sector.
Second, it would be interesting to apply our EFT to backgrounds without spherical symmetry.\footnote{See \cite{Kobayashi:2026mnz} for a recent study of the Vainshtein mechanism in beyond-Horndeski theory with small deviations from spherical symmetry, which found that the multipole moments of the fifth force are generically unscreened.}
These include stationary and axisymmetric backgrounds, such as rotating black holes and neutron stars, for which our EFT would provide a unified framework to study perturbations.
Finally, it would be useful to relate our EFT coefficients to the parameters of the parametrized post-Newtonian (PPN) formalism, as has been done for the EFT of dark energy \cite{Saito:2024xdx,Renevey:2020tvr}.\footnote{See also \cite{Lin:2013tua} for the PPN formalism in Ho\v{r}ava--Lifshitz gravity with an extra U(1) symmetry.} 
This would provide a convenient tool to test whether a given theory of gravity is consistent with experiments in the post-Newtonian regime. 
We leave these investigations for future work.

%%%%%%%%%%%%%%%%%%%%%%%%%%%%%%%%%%%%%%%%%%%%%%%%%%%%%%%%%%%%%%%%%%%%%%%%%%%%%%%%%%%%
%%%%%%%%%%%%%%%%%%%%%%%%%%%%%%%%%%%%%%%%%%%%%%%%%%%%%%%%%%%%%%%%%%%%%%%%%%%%%%%%%%%%

\section*{Acknowledgments}
We thank P.~Creminelli, M.~Mirbabayi, T.~Queau, M.~Sasaki and G.~Tambalo  for useful discussions. 
This work was supported in part by World Premier International Research Center Initiative (WPI), MEXT, Japan.
S.M.~is supported in part by JSPS (Japan Society for the Promotion of Science) KAKENHI Grant No.\ JP24K07017. 
V.Y.~is supported in part by grants for development of new faculty staff, Ratchadaphiseksomphot Fund, Chulalongkorn University and by the National Science, Research and Innovation Fund (NSRF) via the Program Management Unit for Human Resources \& Institutional Development, Research and Innovation Grant No.~B39G690007.
All AI assisted outputs were critically reviewed and independently verified by the authors, who take full responsibility for the accuracy and content of this work.

%%%%%%%%%%%%%%%%%%%%%%%%%%%%%%%%%%%%%%%%%%%%%%%%%%%%%%%%%%%%%%%%%%%%%%%%%%%%%%%%%%%%
%%%%%%%%%%%%%%%%%%%%%%%%%%%%%%%%%%%%%%%%%%%%%%%%%%%%%%%%%%%%%%%%%%%%%%%%%%%%%%%%%%%%

\appendix

\section{Connection with covariant GLPV theories}
\label{app:GLPV}

Here we derive which operators appear in the EFT expanded around a generic background. The GLPV Lagrangian is given by
\begin{equation}
S= \int \de^4 x \sqrt{-g} \left[ A_2(\tau,z) +A_3 (\tau,z) K +A_4 (\tau,z) \Ktwo + B_4 (\tau,z) \R+A_5(\tau,z) \Kthree  + B_5 (\tau,z) \Gtwo \right] \;, \label{full_action}
\end{equation}
where
\begin{align}
\Ktwo &\equiv K^2 - K_{\mu \nu}K^{\mu \nu} \;, \\
\Kthree &\equiv K^3 - 3 K K_{\mu \nu}K^{\mu \nu} + 2  K_{\mu \nu}  K^{\mu \rho} K^\nu_{\ \rho}\;, \\
\Gtwo & \equiv K^{\mu \nu}  \R_{\mu \nu} - \frac12 K \R   \;.
\end{align}
In order to propagate a single degree of freedom, this Lagrangian should be supplied with a  degeneracy condition, 
\begin{equation}
3 A_5 ({A_4 + B_4 - 2 z B_{4,z}})
= A_4 ({3 A_5 + z B_{5,z}})\;,
\label{eq:covdeg}
\end{equation}
where here a comma refers to a derivative with respect to that variable.
Moreover, Horndeski conditions read
\be
A_4 + B_4 - 2 z B_{4,z} =0\,, \qquad  3 A_5 +   z B_{5,z} =0   \;.
\label{Horndeski}
\ee

Expanding this action up to quadratic perturbations around some unspecified background, we find Eq.~\eqref{eq:MY}.
The spacetime-dependent coefficients of the tadpole sector are given by
\begin{align}\label{eq:dict_tadpole_GLPV}
\begin{split}
\Ms^2 f &= 2 \bar B_4 - \frac13 \bar B_5 \bar K \;, \\
c & = - (\bar A_{2,z} +  \bar A _{3,z} \bar K +   \bar A_{4,z}  {\barKtwo} + \bar  B_{4,z}  {\barR} + \bar  A_{5,z} {\barKthree} + \bar  B_{5,z}  {\barGtwo} ) \;, \\
\beta & = - \bar  A_3 - \frac43 ( \bar A_4  + \bar B_4 ) \bar K  - \bar A_5  {\barKtwo} + \frac13  \bar B_5 \left( \frac12   {\barR} + \frac23  \bar K^2 \right) \;, \\
\alpha^\mu_\nu & = 2 \left( \bar A_4 + \bar B_4 + 3 \bar A_5 \bar K - \frac16 \bar B_5 \bar K \right) \bar \sigma^\mu_\nu - 6 \bar A_5  \bar K^{\langle \mu}_\rho \bar  K^\rho_{\nu \rangle} - \bar B_5 \bar r^\mu_\nu \;, \\
\gamma^\mu_\nu & = - \bar B_5 \bar \sigma^\mu_\nu  \;, \\
\Lambda & = \frac{\Ms^2}{2} f (\barR - \barKtwo) - c \bar z - \beta \bar K -  \alpha^\mu_\nu \bar \sigma_\mu^\nu - \gamma^\mu_\nu  \bar r_\mu^\nu - \bar {\cal L} \;.
\end{split}
\end{align}
For the quadratic perturbations we find
\begin{align}\label{eq:dict_quadra_GLPV}
\begin{split}
m_2^4 & = \bar A_{2,zz} + \bar A_{3,zz} \bar K +   \bar A_{4,zz}   \bar {\Ktwo}  + \bar B_{4,zz}  \barR + \bar A_{5,zz}  {\barKthree} + \bar B_{5,zz}  {\barGtwo} \;, \\
M_1^3 & =  2 \bar A_{3,z} + \frac83 \bar A_{4,z}  \bar K + 2 \bar A_{5,z} \barKtwo - \frac13 \bar B_{5,z}  {\barR} \;, \\
\lambda_1{}^\mu_\nu & =  - 2 (2 \bar A_{4,z} + 6 \bar A_{5,z} \bar K ) \bar \sigma^\mu _\nu + 12 \bar A_{5,z}  \bar K^{ \langle \mu}_\rho \bar K^\rho_{\nu \rangle}  +2 \bar B_{5,z} \bar r^\mu_\nu \;, \\
\mu_1^2 & = 2 \bar B_{4,z} - \frac13 \bar B_{5,z} \bar K \;, \\
\mu_2^2{}^\mu_\nu & =  2 \bar B_{5,z} \bar \sigma^\mu_\nu \;, \\
m_4^2 & = - 2( \bar A_4 + \bar B_4) - 2  \bar A_5 \bar K + \frac13 \bar B_{5} \bar K \; , \\
\mGtwo &= - \bar B_5 \;, \\
\hat \lambda^\mu_\nu &= - 6 \bar A_5 \bar \sigma^\mu_\nu \;.
\end{split}
\end{align}

Notice that the two
trace-free quadratic tensors $ \mu_2^2{}^\mu_\nu$ and $\hat\lambda^\mu_\nu$  are aligned with the background shear. We can use this and the relations above to rewrite 
Eq.~\eqref{eq:covdeg} in terms of the  parameters of the EFT of compact objects, see Eq.~\eqref{eq:EFTdegGeneral} in the main text. Moreover, in terms of these parameters the Horndeski conditions \eqref{Horndeski} read as Eq.~\eqref{eq:Horncond}.

%%%%%%%%%%%%%%%%%%%%%%%%%%%%%%%%%%%%%%%%%%%%%%%%%%%%%%%%%%%%%%%%%%

%%%%%%%%%%%%%%%%%%%%%%%%%%%%%%%%%%%%%%%%%%%%%%%%%%%%%%%%%%%%%%%%%

\section{Useful formulae}
\label{app:einstein}
In the main text the components of the background Einstein tensor were given in the
static limit, Eq.~\eqref{eq:Gstatic}. Here we give these expressions for the
general time-dependent metric \eqref{eq:metric4f}. These read:
\begin{align}
\bar G^\tau_{\ \tau} &= 2 \dot{A}_r A_r \dot{\mu} e^{- 2 \mu} + 2 A_r' \dot{\mu} e^{- 2 \mu} + A_r^{2} \dot{\mu}^{2} e^{- 2 \mu}  + 2 A_r^{2} \dot{\mu} \dot{\nu} e^{- 2 \mu} + 2 A_r \dot{\mu} \mu' e^{- 2 \mu} + 2 A_r \dot{\mu} \nu' e^{- 2 \mu} \nonumber  \\
& \hspace{4mm} + \frac{4 A_r \dot{\mu} e^{- 2 \mu}}{r} + 2 A_r \dot{\mu}' e^{- 2 \mu} - 3 \dot{\mu}^{2} e^{- 2 \nu} + \mu'^{2} e^{- 2 \mu} + \frac{4 \mu' e^{- 2 \mu}}{r} + 2 \mu'' e^{- 2 \mu} \;, \\[4pt]
\bar G^r_{\ \tau} &= 2 \left(A_r \dot{\mu} \dot{\nu} - A_r \ddot{\mu} + \dot{\mu} \nu' - \dot{\mu}'\right) e^{- 2 \mu} \;, \\[4pt]
\bar G^r_{\ r} &= 2 \dot{A}_r A_r \dot{\mu} e^{- 2 \mu} + 2 \dot{A}_r \mu' e^{- 2 \mu} + \frac{2 \dot{A}_r e^{- 2 \mu}}{r} + A_r^{2} \dot{\mu}^{2} e^{- 2 \mu} + 2 A_r^{2} \ddot{\mu} e^{- 2 \mu} + 2 A_r \dot{\mu} \mu' e^{- 2 \mu} \nonumber  \\
& \hspace{4mm} + \frac{2 A_r \dot{\mu} e^{- 2 \mu}}{r}  + 2 A_r \dot{\mu}' e^{- 2 \mu} + 2 A_r \mu' \dot{\nu} e^{- 2 \mu} + \frac{2 A_r \dot{\nu} e^{- 2 \mu}}{r}   - 3 \dot{\mu}^{2} e^{- 2 \nu} \nonumber \\
& \hspace{4mm} + 2 \dot{\mu} \dot{\nu} e^{- 2 \nu} - 2 \ddot{\mu} e^{- 2 \nu} + \mu'^{2} e^{- 2 \mu} + 2 \mu' \nu' e^{- 2 \mu} + \frac{2 \mu' e^{- 2 \mu}}{r} + \frac{2 \nu' e^{- 2 \mu}}{r} \;, \\[4pt]
\bar G^\theta_{\ \theta} &= \dot{A}_r^{2} e^{- 2 \mu} + \dot{A}_r A_r \dot{\mu} e^{- 2 \mu} + 3 \dot{A}_r A_r \dot{\nu} e^{- 2 \mu} + 2 \dot{A}_r \nu' e^{- 2 \mu} + \frac{\dot{A}_r e^{- 2 \mu}}{r} + \ddot{A}_r A_r e^{- 2 \mu}  + \dot{A}_r' e^{- 2 \mu} \nonumber \\
& \hspace{4mm} + A_r' \dot{\mu} e^{- 2 \mu} + A_r' \dot{\nu} e^{- 2 \mu} + A_r^{2} \ddot{\mu} e^{- 2 \mu} + A_r^{2} \dot{\nu}^{2} e^{- 2 \mu} + A_r^{2} \ddot{\nu} e^{- 2 \mu}  + \frac{A_r \dot{\mu} e^{- 2 \mu}}{r} + 2 A_r \dot{\mu}' e^{- 2 \mu} \nonumber \\
& \hspace{4mm} + 2 A_r \dot{\nu} \nu' e^{- 2 \mu} + \frac{A_r \dot{\nu} e^{- 2 \mu}}{r} + 2 A_r \dot{\nu}' e^{- 2 \mu} - 3 \dot{\mu}^{2} e^{- 2 \nu} + 2 \dot{\mu} \dot{\nu} e^{- 2 \nu} - 2 \ddot{\mu} e^{- 2 \nu} + \frac{\mu' e^{- 2 \mu}}{r}\nonumber  \\
& \hspace{4mm} + \mu'' e^{- 2 \mu} + \nu'^{2} e^{- 2 \mu} + \frac{\nu' e^{- 2 \mu}}{r} + \nu'' e^{- 2 \mu} \;.
\end{align}
In these four components every term containing the shift $A_r$ carries at
least one time derivative, so that in the static limit they reduce to their
$A_r$-independent forms, with $\bar G^r_{\ \tau}=0$. This reflects the fact that a static
shift $A_r=\pi'(r)$ is removed by the redefinition $t=\tau-\pi(r)$, which leaves these four
components unchanged.
The fifth non-vanishing mixed component, $\bar G^\tau_{\ r}$, follows from the four above through the
algebraic identity \eqref{eq:GtaurId}.

It is useful to record the static background building blocks for an arbitrary radial
parametrization. Writing the static
unitary-gauge metric as
\be
\de s^2 = - e^{2\nu(r)}\de\tau^2 + 2 e^{2\nu(r)} \pi'\, \de\tau\, \de r
+ B(r)\, \de r^2 + C(r)\, \de\Omega^2 \;,
\label{eq:genchartD}
\ee
the coefficient $B$ is by construction the induced radial metric,
$B = \bar h_{rr}$, and $C$ the area function, so that
$\de\ell^2 = B\,\de r^2 + C\,\de\Omega^2$ on the slices. The coordinates used for
\eqref{eq:metric4f} correspond to the case $B = e^{2\mu} - e^{2\nu}\pi'^2$, $C = e^{2\mu}r^2$.
The lapse is $N = (-\bar z)^{-1/2}$, with
\be
N^2 = e^{2\nu}\left( 1 + \frac{e^{2\nu}\pi'^2}{B} \right) \;, \qquad
\bar n^r = - \frac{e^{2\nu}\pi'\sqrt{-\bar z}}{B} \;,
\label{eq:genlapse}
\ee
and the extrinsic curvature and its trace-free part read
\be
\Kb = \frac{1}{N\sqrt{B}\,C}\Big( N\sqrt{B}\,C\; \bar n^r \Big)' \;, \qquad
\bar\sigma = \frac23 \left[ (\bar n^r)'
+ \left( \frac{\big(N\sqrt{B}\big)'}{N\sqrt{B}} - \frac{C'}{2C} \right) \bar n^r \right] \;,
\label{eq:genK}
\ee
where $N\sqrt{B}\,C = \sqrt{-\bar g}/\sin\theta$ is the volume weight. The intrinsic
curvature of the slices and its trace-free part are
\be
\barR = \frac{2}{C} - \frac{2C''}{BC} + \frac{(C')^2}{2BC^2} + \frac{B'C'}{B^2 C} \;,
\qquad
\bar r = \frac13 \left[ \frac{(C')^2}{BC^2} - \frac{C''}{BC} - \frac{2}{C}
+ \frac{B'C'}{2B^2C} \right] \;.
\label{eq:genR3}
\ee
On \eqref{eq:metric4f} one has $N\sqrt{B}\,C = e^{\nu+3\mu}r^2$ and
$\big(N\sqrt{B}\big)'/N\sqrt{B} - C'/2C = \nu' - 1/r$, so that
Eqs.~\eqref{eq:genlapse}--\eqref{eq:genK} reduce to Eq.~\eqref{eq:exactblocks}.

%%%%%%%%%%%%%%%%%%%%%%%%%%%%%%%%%%%%%%%%%%%%%%%%%%%%%%%%%%%%%%%%%
\section{Examples of EFT reconstruction}
\label{app:examples}
 
Here we apply the reconstruction of Sec.~\ref{sec:reconstruction} to three solutions from the literature: a cubic-Galileon relativistic star, whose dictionary was obtained in Sec.~\ref{sec:kessenceCR}; a quartic Horndeski model, which satisfies the closure \eqref{eq:fclosure} and whose stealth black hole makes the reconstruction rank deficient; and a quartic beyond-Horndeski star, which violates \eqref{eq:fclosure} and thus distinguishes the two quartic rows of Table~\ref{tab:counting}.
 
The three solutions are given in the Schwarzschild-like chart
\be
\de s^2 = -h(r)\,\de t^2 + \frac{\de r^2}{g(r)} + r^2 \de\Omega^2 \;, \qquad
\bar\phi = q\, t + \int^r \!\de\tilde r\; \frac{\chi(\tilde r)}{h(\tilde r)} \;.
\label{eq:extchart}
\ee
Passing to the unitary-gauge time $\tau = \bar\phi/q = t + \pi(r)$, with $\pi' = \chi/(qh)$, the metric \eqref{eq:extchart}
takes the general form \eqref{eq:genchartD} of App.~\ref{app:einstein} with
\be
e^{2\nu} = h \;, \qquad B = \frac1g - h\, \pi'^2 \;, \qquad C = r^2 \;,
\label{eq:exampleident}
\ee
so that every background invariant follows directly from
\eqref{eq:genlapse}--\eqref{eq:genR3}; in particular
$\bar z = -1/h + g\,\pi'^2$ and $\bar n^r = -g\,\pi'/\sqrt{-\bar z}$.\footnote{This is not the isotropic chart \eqref{eq:metric4f} of Secs.~\ref{sec:genbg}--\ref{sec:staticbg}, but no conversion is needed: every relation in \eqref{eq:closedlamhat}--\eqref{eq:closedZ} is a ratio of single radial derivatives, and is therefore invariant under $r \to \tilde r(r)$.} Equations
\eqref{eq:extchart} and \eqref{eq:exampleident} thus turn any profile
$\{h,g,\chi;\bar{\rho}_{\rm m},\bar{p}_{\rm m}\}$ directly into the variables required by the reconstruction.
 
All three models have $\gamma^\mu_\nu = 0$, so the quintic part of the inversion
collapses in the same way in each case: \eqref{eq:closedfirst} and \eqref{eq:closedmu2} give $\mGtwo = \mu_2 = 0$, and
\eqref{eq:closedlamhat} gives $\hat\lambda = 0$. What remains of
\eqref{eq:closedfirst}--\eqref{eq:closedZ} is
\be
\begin{split}
\mu_1^2 &= \frac{\Ms^2 f'}{\bar z'} \;, \qquad\qquad
m_4^2 = -\alpha \;, \qquad\qquad
\lambda_1 = \frac{2}{\bar z'}\big( \Ms^2 f' - \alpha' \big) \;, \\
M_1^3 &= -\frac{2}{\bar z'}\bigg( \beta' + \frac23  \Kb\, \Ms^2 f ' + \frac23 \alpha \Kb'    \bigg) \;, \\
m_2^4 &= -\frac{1}{\bar z'}\bigg( c' + \frac12 M_1^3\, \Kb'
+ \frac34 \lambda_1\,\bar\sigma\,\bar\sigma' + \frac12 \mu_1^2\, \barR' \bigg) \;.
\label{eq:quarticrecon}
\end{split}
\ee
Each example below therefore amounts to inserting its tadpole coefficients into
\eqref{eq:quarticrecon} and comparing the output with the direct expansion of the
covariant action.

\subsection{Cubic-Galileon relativistic star}
\label{sec:excubic}
 
Our first example is the asymptotically de Sitter relativistic star of \cite{Ogawa:2019gjc}, a solution of
\be
S = \int \de^4x \sqrt{-g} \Big[ \zeta \big( \Rfour - 2\Lambda_{\rm cc} \big)
- \eta\, (\partial_\mu \phi)^2 + \gamma_3\, (\partial_\mu \phi)^2 \Box\phi
+ {\cal L}_{\rm m} \Big] \;,
\label{eq:OKKaction}
\ee
with a polytropic fluid described by $\cal L_{\rm m}$. 
Here, $\zeta$, $\eta$ and $\gamma_3$ are constants, and $\Lambda_{\rm cc}$ is the bare cosmological constant. 
Using the results of App.~\ref{app:GLPV} we find\footnote{Comparing with Eq.~\eqref{full_action}, we find that \eqref{eq:OKKaction} corresponds to
$A_2 = -2\zeta\Lambda_{\rm cc} - \eta q^2 z$, $A_3 = \tfrac23 \gamma_3 q^3 (-z)^{3/2}$,
$A_4 = -\zeta$, $B_4 = \zeta$, $A_5 = B_5 = 0$: the model is cubic Horndeski, with no
quartic or quintic residual function.}
\be
\Ms^2 f = 2\zeta \;, \qquad
c = \eta q^2 + \gamma_3 q^3 \sqrt{-\bar z}\,\Kb \;, \qquad
\beta = -\frac23 \gamma_3 q^3 (-\bar z)^{3/2} \;, \qquad
\alpha = \gamma = 0 \;,
\label{eq:cubictadex}
\ee
together with $\Lambda = 2\zeta\Lambda_{\rm cc} + \gamma_3 q^3 (-\bar z)^{3/2}\Kb$. These are
\eqref{eq:cubictad}, with the bare cosmological constant restored.
 Thus, $\Ms^2 f$ is constant and $\alpha = 0$, so the first three equations of \eqref{eq:quarticrecon} give $\mu_1^2 = m_4^2 = \lambda_1 = 0$, while the last two, $M_1^3 = -2\beta'/\bar z'$ and $m_2^4 = -(c' + \tfrac12 M_1^3\Kb')/\bar z'$, return exactly \eqref{eq:cubicquad} with $q^3/\Lambda_3^3\to\gamma_3 q^3$: the coefficients obtained by reconstructing from the tadpoles agree with those obtained by expanding the covariant action directly.

Note that this solution has $\bar z' = 0$ both at the
centre at $r=0$, by regularity, and asymptotically at $r \to \infty$, where the background tends to the de Sitter
branch on which $X$ is constant. Since every relation in \eqref{eq:quarticrecon} divides by
$\bar z'$, the inversion  appears to fail there. However, the radial derivatives enter only
through a chain rule: the tadpoles \eqref{eq:cubictadex} depend on $r$ solely through the
invariants, so that $\beta' /\bar z' = \partial\beta/\partial\bar z$ remains finite.  
 
\subsection{Quartic Horndeski}
\label{sec:exjohn}
 
A second example is the shift-symmetric
quartic Horndeski model of \cite{Babichev:2013cya},
\be
S = \int \de^4x \sqrt{-g} \Big[ \zeta\, (\Rfour - 2\Lambda_{\rm cc}) - \eta\, (\partial_\mu \phi)^2
+ \beta_J\, G^{\mu\nu}\partial_\mu\phi\,\partial_\nu\phi  \Big] \;.
\label{eq:johnaction}
\ee
Using
$G_{\mu\nu}\bar n^\mu \bar n^\nu = \tfrac12(\R + \Ktwo)$ one finds
$A_2 = -2 \zeta \Lambda_{\rm cc} - \eta q^2 z$,
$A_4 = -\zeta - \tfrac12 b_J z$ and $B_4 = \zeta - \tfrac12 b_J z$, with $b_J \equiv \beta_J q^2$,
so that
\be
\Ms^2 f = 2\zeta - b_J \bar z \;, \qquad c = \eta q^2 + \frac12 \, b_J (\barR + \barKtwo) \;, \qquad 
\alpha = -2 b_J \bar z \;, \qquad
\beta = \frac43 \, b_J \bar z \Kb \;, \qquad \gamma = 0 \;,
\label{eq:johntad}
\ee
together with $\Lambda = 2 \zeta  \Lambda_{\rm cc} - \tfrac12 b_J \bar{z} \barR - \tfrac32 b_J \bar{z} \barKtwo$.
Unlike in the previous example, every relation in \eqref{eq:quarticrecon} is now nontrivial: in $M_1^3$ the three terms combine to $\tfrac23 b_J \bar z' \Kb$, and in $m_2^4$ the
$\barR'$, $\Kb\Kb'$ and $\bar\sigma\bar\sigma'$ pieces of $c'$ are cancelled exactly by the
$\mu_1^2\barR'$, $M_1^3\Kb'$ and $\lambda_1\bar\sigma\bar\sigma'$ terms, leaving
\be
\mu_1^2 = -b_J \;, \qquad m_4^2 = 2b_J \bar z \;, \qquad \lambda_1 = 2b_J \;, \qquad
M_1^3 = -\frac43 \, b_J \Kb \;, \qquad m_2^4 = 0 \;.
\label{eq:johnquad}
\ee
These agree with the direct expansion of the covariant action. The structural relations of
Sec.~\ref{sec:imposeCR} are likewise all satisfied: the
tadpole--quadratic identity \eqref{eq:tqid2sph} reads $\alpha = -m_4^2$, the Horndeski
condition \eqref{eq:Horncondsph} reads $m_4^2 = -2\bar z\mu_1^2$, and the closure
\eqref{eq:fclosure}, $\Ms^2 f' = \alpha \bar z'/(2\bar z)$, holds identically. 

The same theory illustrates the stealth degeneracy. Its Schwarzschild-like solution,
\be
h = g = 1 - \frac{2 G_{\rm N} m}{r} \;, \qquad
\pi' = \pm \frac{1}{h}\sqrt{1-h} \;,
\ee
has, by \eqref{eq:exampleident}, $\bar z = -1$ and hence $\bar z' = 0$ identically, as does its self-tuned Schwarzschild--de Sitter counterpart. Since the background samples a single value of $\bar z$, the coefficients \eqref{eq:johnquad}, although finite, can no longer be inferred from ratios such as $(\Ms^2 f)'/\bar z'$: $m_2^4=\bar{\cal L}_{zz}$ drops out of the consistency relations, while $M_1^3$, $\mu_1^2$ and $\lambda_1$ enter only through the single combination in \eqref{eq:CRsphB}. Only the structural identities survive: $m_4^2 = -\alpha$ from \eqref{eq:tqid2sph} and, since the model is Horndeski, $\mu_1^2 = -m_4^2/2\bar z$ from \eqref{eq:Horncondsph} at $\gamma=0$.

\subsection{A quartic beyond-Horndeski star}
\label{sec:exbH}
 
The third example is the relativistic star of \cite{Babichev:2016jom}, built on
\be
S = \int \de^4x \sqrt{-g}\left[ \frac{\Mpl^2}{2}\, \big(\Rfour - 2\Lambda_{\rm cc}\big)
- k_2 (\partial_\mu\phi)^2 + f_4\, {\cal L}_{4,\rm bH} \right] \;,
\ee
a pure quartic beyond-Horndeski interaction added to Einstein gravity and a standard canonical
kinetic term. In unitary gauge ${\cal L}_{4,\rm bH}$ reduces to $-X^2 \Ktwo$, so that with
$a \equiv f_4 q^4$ one has $A_2 = -\Mpl^2\Lambda_{\rm cc} - k_2 q^2 z$, $A_4 = -\Mpl^2/2 - a z^2$, $B_4 = \Mpl^2/2$, and
\be
\Ms^2 f = \Mpl^2 \;, \qquad
\alpha = -2 a \bar z^2 \;, \qquad
\beta = \frac43 a \bar z^2 \Kb \;, \qquad \gamma = 0 \;,
\ee
together with $c = k_2 q^2 + 2a\bar z\, \barKtwo$ and $\Lambda = \Mpl^2\Lambda_{\rm cc} - 3 a \bar{z}^2 \barKtwo$. 
Since $\Ms^2 f$ is  constant,
\eqref{eq:quarticrecon} gives $\mu_1^2 = 0$ but, in contrast to
Sec.~\ref{sec:excubic}, a nonvanishing anisotropic sector,
\be
m_4^2 = 2a\bar z^2 \;, \qquad
\lambda_1 = -\frac{2\alpha'}{\bar z'} = 8 a \bar z \;, \qquad
M_1^3 = -\frac{16}{3} a \bar z \Kb \;, \qquad
m_2^4 = -2a\,\barKtwo \;,
\ee
and $\mu_2 = \hat\lambda = 0$. The last of these is the least trivial: in $m_2^4$ the
$\Kb\Kb'$ and $\bar\sigma\bar\sigma'$ parts of $c' = 2a(\bar z'\barKtwo + \bar z\barKtwo')$
are cancelled by the $M_1^3\Kb'$ and $\lambda_1\bar\sigma\bar\sigma'$ terms of
\eqref{eq:quarticrecon}, leaving only the $\bar z'\barKtwo$ piece.
 
Comparing with Sec.~\ref{sec:exjohn}, the tadpole--quadratic identity
\eqref{eq:tqid2sph}, $\alpha = -m_4^2$, still holds---it is a property of quartic GLPV---but the Horndeski condition does not:
$m_4^2 = 2a\bar z^2$.
This model is the setting in which Vainshtein screening is broken inside matter
\cite{Kobayashi:2014ida,Babichev:2016jom}.

\section{Quadratic-sector dictionary and $\alpha$-parametrization}
\label{app:dictionary}

Here we collect the expressions of the dictionary of
Sec.~\ref{sec:GLPVdict} that are not needed in the main text: the quadratic-sector
coefficients, and the tadpole dictionary rewritten in terms of the $\alpha_i$ parameters,
together with the explicit check against the quasi-static action of
\cite{Crisostomi:2019yfo}.

For the quadratic sector the dictionary reads
\begin{align}
m_2^4&=m_2^{4{\rm c}} + \frac{\Ms^2 \dot f^{\rm c} \Kb}{4 (1-\Dz)^{3/2}}, \label{eq:quaddictfirst}\\
\mGtwo&=\tilde m_6^{\rm c}\,\Dz,\\
\mu_1^2&=\tilde m_4^{2{\rm c}}+\frac13\tilde m_6^{\rm c}\,\DK,\\
\mu_2^2{}^\mu_\nu&=-2\tilde m_6^{\rm c}\,\Dsig^\mu_\nu,\\
\hat\lambda^\mu_\nu&=2\big(m_6^{\rm c}+m_7^{\rm c}\Dz\big)\Dsig^\mu_\nu,\\
M_1^3&=-m_3^{3{\rm c}} + \frac{\Ms^2 \dot f^{\rm c}}{\sqrt{1- \Dz}} -\frac43 m_5^{2{\rm c}}\DK+\frac13\tilde m_6^{\rm c}\DR-\frac23 m_7^{\rm c}\DKtwo,\\
\lambda_1{}^\mu_\nu&=2m_5^{2{\rm c}}\Dsig^\mu_\nu-2\tilde m_6^{\rm c}\Dr^\mu_\nu
+4m_7^{\rm c}\bigg[\DK\,\Dsig^\mu_\nu-\DKKtl\bigg],\\
m_4^2&=2m_4^{2{\rm c}}+\big(m_5^{2{\rm c}}-\tilde m_4^{2{\rm c}}\big)\Dz
+\bigg[\frac23(m_6^{\rm c}+m_7^{\rm c}\Dz)-\frac13\tilde m_6^{\rm c}\Dz\bigg]\DK . \label{DEtoCOlast}
\end{align}
Note that the luminal tensor-speed conditions require $m_4^{2{\rm c}}=0$, $\tilde m_4^{2{\rm c}}=m_5^{2{\rm c}}$,
$m_6^{\rm c}=\tilde m_6^{\rm c}=m_7^{\rm c}=0$ translating, around the object, into
\begin{equation}
m_4^2=0,\qquad \mGtwo=\gamma^\mu_\nu=\mu_2^2{}^\mu_\nu=\hat\lambda^\mu_\nu=0,\qquad
\lambda_1{}^\mu_\nu=2m_5^{2{\rm c}}\Dsig^\mu_\nu,\qquad \mu_1^2=\tilde m_4^{2{\rm c}} .
\label{eq:luminalCO}
\end{equation}

We now make contact with the EFT of dark energy parametrization in terms of the $\alpha$ function. For simplicity,  we restrict to quartic GLPV theories, i.e.\ to the
tadpole action \eqref{eq:tadaction4}, for which $\gamma^\mu_\nu=\mGtwo=\mu_2^2{}^\mu_\nu
=\hat\lambda^\mu_\nu=0$ and $m_4^2=-\alpha$ on the object side, and
$m_6^{\rm c}=\tilde m_6^{\rm c}=m_7^{\rm c}=0$ on the cosmological side.
We trade the EFT of dark energy functions in \eqref{CV} for the effective Planck mass squared normalizing the graviton kinetic term,
\be
M^2 \equiv \Ms^2 f^{\rm c} + 2 m_4^{2\,{\rm c}} \;,
\label{Meffdef}
\ee
and the dimensionless parameters $\alpha_i$ \cite{Bellini:2014fua,Gleyzes:2014rba,Dima:2017pwp},\footnote{Our
$\alpha_{\rm B}$ follows the convention of \cite{Gleyzes:2014rba}, which differs by a
factor $-2$ from the one used in \cite{Bellini:2014fua}.}
\begin{align}
\alpha_{\rm K} &\equiv \frac{2 c^{\rm c} + 4 m_2^{4\,{\rm c}}}{M^2 H^2} \;, &
\alpha_{\rm B} &\equiv \frac{\Ms^2 \dot f^{\rm c} - m_3^{3\,{\rm c}}}{2 M^2 H} \;,   & \alpha_{\rm M} &\equiv \frac{\dot M^2}{H M^2} = \frac{\Ms^2 \dot f^{\rm c} + 2\, \dot m_4^{2\,\rm c}}{H M^2} \;, \nonumber \\[3pt]
\alpha_{\rm T} &\equiv - \frac{2\, m_4^{2\,{\rm c}}}{M^2} \;, &
\alpha_{\rm H} &\equiv \frac{2 \big( \tilde m_4^{2\,{\rm c}} - m_4^{2\,{\rm c}} \big)}{M^2} \;, &
\alpha_{\rm V} &\equiv - \frac{2\, m_5^{2\,{\rm c}}}{M^2} \;.
\label{alphadefs}
\end{align}
Inverting the definitions above we obtain\footnote{The two remaining functions $c^{\rm c}$ and $\Lambda^{\rm c}$ are not independent: they
are fixed in terms of the expansion history and the matter content, see \cite{Gleyzes:2013ooa,Gleyzes:2014rba}.}
\begin{align}
\Ms^2 f^{\rm c} &= M^2 (1+\alpha_{\rm T}) \;, \qquad 
m_4^{2\,{\rm c}} = -\frac{M^2}{2} \alpha_{\rm T} \;, \qquad
\tilde m_4^{2\,{\rm c}} = \frac{M^2}{2} \left( \alpha_{\rm H} - \alpha_{\rm T} \right) \;, \qquad
m_5^{2\,{\rm c}} = -\frac{M^2}{2} \alpha_{\rm V} \;, \nonumber\\[3pt]
m_2^{4\,{\rm c}} &= \frac{M^2 H^2}{4} \alpha_{\rm K} - \frac{c^{\rm c}}{2} \;, \qquad
m_3^{3\,{\rm c}} = M^2 \big[ H \alpha_{\rm M} (1+\alpha_{\rm T}) + \dot \alpha_{\rm T} - 2 H \alpha_{\rm B} \big] \;.
\label{inversealphas}
\end{align}

Rewriting the tadpole dictionary \eqref{DEtoCOfirst}--\eqref{eq:LamCOdict} in terms of the $\alpha_i$ parameters, using \eqref{inversealphas} and setting $m_6^{\rm c} = \tilde m_6^{\rm c} = m_7^{\rm c} = 0$, we find
%\footnote{The coefficient $\tfrac12$ of the $m_3^{3\,\rm c}$ terms follows directly from
%splitting $-\tfrac12 m_3^{3\rm c}\,\delta z|_{\rm c}\,\delta K|_{\rm c}$ with \eqref{eq:split},
%whose terms linear in the perturbations are $-\tfrac12 m_3^{3\rm c}(\DK\,\delta z+\Dz\,\delta K)$.}
\begin{align}
\Ms^2 f &= M^2 \bigg[ 1 + \alpha_{\rm T} + \frac12 \left( \alpha_{\rm H} - \alpha_{\rm T} \right) \Dz \bigg] \;, \label{alphaDEtoCOfirst} \\
c &= c^{\rm c} \bigg( 1 + \frac{\Dz}{2} \bigg) - M^2 \bigg\{ \frac{ \big[ H \alpha_{\rm M} (1+\alpha_{\rm T}) + \dot\alpha_{\rm T} \big] \Kb}{2\sqrt{1-\Dz}} + \frac{H^2 \alpha_{\rm K}}{4}\, \Dz \nonumber \\
& \hspace{3cm} - \frac12 \big[ H \alpha_{\rm M} (1+\alpha_{\rm T}) + \dot\alpha_{\rm T} - 2 H \alpha_{\rm B} \big] \DK + \frac{\alpha_{\rm H} - \alpha_{\rm T}}{4}\, \DR + \frac{\alpha_{\rm V}}{4}\, \DKtwo \bigg\} \;, \\
\beta &= M^2 \bigg\{ \big[ H \alpha_{\rm M} (1+\alpha_{\rm T}) + \dot\alpha_{\rm T} \big] \sqrt{1-\Dz} + \frac12 \big[ H \alpha_{\rm M} (1+\alpha_{\rm T}) + \dot\alpha_{\rm T} - 2 H \alpha_{\rm B} \big] \Dz \nonumber \\
& \hspace{7.2cm} - \frac{\alpha_{\rm H}-\alpha_{\rm T}}{3}\, \Kb\, \Dz - \frac{2 \alpha_{\rm T}}{3}\, \DK - \frac{\alpha_{\rm V}}{3}\, \Dz \DK \bigg\} \;, \\
\alpha  &= M^2 \bigg[ \alpha_{\rm T} + \frac12 \left( \alpha_{\rm H} - \alpha_{\rm T} + \alpha_{\rm V} \right) \Dz \bigg]   \;, \label{alphamunualpha} \\
\Lambda & = \frac{\Ms^2}{2}f \,\bRfourcal - c \bar z - \beta\Kb
- \alpha^\mu_\nu\sib^\nu_\mu - \bar{\mathcal L}_{\rm c} \;,
\end{align}
where  $\alpha$ is the scalar amplitude of $\alpha^\mu_\nu$ in Eq.~\eqref{eq:sigmabasis}, and
\begin{align}
\bar{\mathcal L}_{\rm c} =&\; \frac{M^2}{2} (1+\alpha_{\rm T})\, \bRfourcal - \Lambda^{\rm c} - c^{\rm c} \bar z - M^2 \big[ H \alpha_{\rm M} (1+\alpha_{\rm T}) + \dot\alpha_{\rm T} \big] \sqrt{1-\Dz}\; \Kb \nonumber \\
& + \Big( \frac{M^2 H^2 \alpha_{\rm K}}{8} - \frac{c^{\rm c}}{4} \Big) (\Dz)^2 - \frac{M^2}{2} \big[ H \alpha_{\rm M} (1+\alpha_{\rm T}) + \dot\alpha_{\rm T} - 2 H \alpha_{\rm B} \big] \Dz\, \DK \nonumber \\
& + \frac{M^2 \alpha_{\rm T}}{2}\, \DKtwo + \frac{M^2 \left(\alpha_{\rm H}-\alpha_{\rm T}\right)}{4}\, \Dz\, \DR + \frac{M^2 \alpha_{\rm V}}{4}\, \Dz\, \DKtwo \;.
\end{align}

We now check that this action reproduces Eq.~(3) of \cite{Crisostomi:2019yfo}, with $\beta_1=\beta_2=\beta_3=0$. Setting $z=-1/N^2$, $N=1+\dN$, $\sqrt{-g}=N\sqrt h$, and expanding around FLRW, one finds
\begin{align}
\sqrt{-g}\,\mathcal L_{\rm tad}\big[\Delta\to\delta\big]
=\;&\sqrt h\,\frac{M^2}{2}\Big[-(1+\dN)\pKtwo+c_T^2\,\R+4H\alpha_{\rm B}\,\dK\dN+(1+\alpha_{\rm H})\R\,\dN+\alpha_{\rm V}\,\dN\pKtwo\Big]\nonumber\\
&+\frac{M^2H^2\alpha_{\rm K}}{2}\sqrt h\,\dN^2 +\sqrt h\Big[T_0+A\,\dN+\Xi\,\dK(1+\dN)\Big]
+\cdots \,,
\label{master}
\end{align}
where 
\begin{equation}
\Xi=-\big(2HW+\dot W\big)\,,\qquad
A=-\big(3H^2W+\Lambda^{\rm c}+c^{\rm c}\big)\,,\qquad
T_0=c^{\rm c}-\Lambda^{\rm c}-3H^2W-3H\dot W\,,
\end{equation}
with $W\equiv M^2 (1+\alpha_{\rm T})$. The first line of \eqref{master} is precisely Eq.~(3) of \cite{Crisostomi:2019yfo}. The first term on the second line was dropped from the analysis of \cite{Crisostomi:2019yfo} because irrelevant in the quasi-static limit; the second term can be shown to be a total derivative, while the ellipses denote terms with lower spatial  derivatives, not included in \cite{Crisostomi:2019yfo}. 

%%%%%%%%%%%%%%%%%%%%%%%%%%%%%%%%%%%%%%%%%%%%%%%%%%%%%%%%%%%%%%%%%%%%%%%%%%%%%%%%%%%%

\bibliographystyle{utphys}
\bibliography{bib_v4}

@article{Cheng:2006us,
    author = "Cheng, Hsin-Chia and Luty, Markus A. and Mukohyama, Shinji and Thaler, Jesse",
    title = "{Spontaneous Lorentz breaking at high energies}",
    eprint = "hep-th/0603010",
    archivePrefix = "arXiv",
    reportNumber = "HUTP-06-A0006, UTAP-551",
    doi = "10.1088/1126-6708/2006/05/076",
    journal = "JHEP",
    volume = "05",
    pages = "076",
    year = "2006"
}

@article{Hui:2021cpm,
	archiveprefix = {arXiv},
	author = {Hui, Lam and Podo, Alessandro and Santoni, Luca and Trincherini, Enrico},
	doi = {10.1007/JHEP12(2021)183},
	eprint = {2111.02072},
	journal = {JHEP},
	pages = {183},
	primaryclass = {hep-th},
	title = {{Effective Field Theory for the perturbations of a slowly rotating black hole}},
	volume = {12},
	year = {2021}}

@article{Aoki:2023bmz,
	archiveprefix = {arXiv},
	author = {Aoki, Katsuki and Gorji, Mohammad Ali and Mukohyama, Shinji and Takahashi, Kazufumi and Yingcharoenrat, Vicharit},
	doi = {10.1088/1475-7516/2024/03/012},
	eprint = {2311.06767},
	journal = {JCAP},
	pages = {012},
	primaryclass = {hep-th},
	reportnumber = {YITP-23-138, IPMU23-0041},
	title = {{Effective field theory of black hole perturbations in vector-tensor gravity}},
	volume = {03},
	year = {2024}}

@article{Horndeski:1974wa,
	author = {Horndeski, Gregory Walter},
	doi = {10.1007/BF01807638},
	journal = {Int. J. Theor. Phys.},
	pages = {363--384},
	title = {{Second-order scalar-tensor field equations in a four-dimensional space}},
	volume = {10},
	year = {1974}}

@article{Gleyzes:2014dya,
	archiveprefix = {arXiv},
	author = {Gleyzes, J\'er\^ome and Langlois, David and Piazza, Federico and Vernizzi, Filippo},
	doi = {10.1103/PhysRevLett.114.211101},
	eprint = {1404.6495},
	journal = {Phys. Rev. Lett.},
	number = {21},
	pages = {211101},
	primaryclass = {hep-th},
	title = {{Healthy theories beyond Horndeski}},
	volume = {114},
	year = {2015}}

@article{Langlois:2015cwa,
	archiveprefix = {arXiv},
	author = {Langlois, David and Noui, Karim},
	doi = {10.1088/1475-7516/2016/02/034},
	eprint = {1510.06930},
	journal = {JCAP},
	pages = {034},
	primaryclass = {gr-qc},
	title = {{Degenerate higher derivative theories beyond Horndeski: evading the Ostrogradski instability}},
	volume = {02},
	year = {2016}}

@article{Arkani-Hamed:2003pdi,
	archiveprefix = {arXiv},
	author = {Arkani-Hamed, Nima and Cheng, Hsin-Chia and Luty, Markus A. and Mukohyama, Shinji},
	doi = {10.1088/1126-6708/2004/05/074},
	eprint = {hep-th/0312099},
	journal = {JHEP},
	pages = {074},
	reportnumber = {HUTP-03-A081, UMD-PPP-04-012},
	title = {{Ghost condensation and a consistent infrared modification of gravity}},
	volume = {05},
	year = {2004}}

@article{Arkani-Hamed:2003juy,
	archiveprefix = {arXiv},
	author = {Arkani-Hamed, Nima and Creminelli, Paolo and Mukohyama, Shinji and Zaldarriaga, Matias},
	doi = {10.1088/1475-7516/2004/04/001},
	eprint = {hep-th/0312100},
	journal = {JCAP},
	pages = {001},
	reportnumber = {HUTP-03-A079},
	title = {{Ghost inflation}},
	volume = {04},
	year = {2004}}

@article{Cheung:2007st,
	archiveprefix = {arXiv},
	author = {Cheung, Clifford and Creminelli, Paolo and Fitzpatrick, A. Liam and Kaplan, Jared and Senatore, Leonardo},
	doi = {10.1088/1126-6708/2008/03/014},
	eprint = {0709.0293},
	journal = {JHEP},
	pages = {014},
	primaryclass = {hep-th},
	reportnumber = {IC-2007-032},
	title = {{The Effective Field Theory of Inflation}},
	volume = {03},
	year = {2008}}

@article{Gubitosi:2012hu,
	archiveprefix = {arXiv},
	author = {Gubitosi, Giulia and Piazza, Federico and Vernizzi, Filippo},
	doi = {10.1088/1475-7516/2013/02/032},
	eprint = {1210.0201},
	journal = {JCAP},
	pages = {032},
	primaryclass = {hep-th},
	title = {{The Effective Field Theory of Dark Energy}},
	volume = {02},
	year = {2013}}

@article{Bloomfield:2012ff,
	archiveprefix = {arXiv},
	author = {Bloomfield, Jolyon K. and Flanagan, \'Eanna \'E. and Park, Minjoon and Watson, Scott},
	doi = {10.1088/1475-7516/2013/08/010},
	eprint = {1211.7054},
	journal = {JCAP},
	pages = {010},
	primaryclass = {astro-ph.CO},
	title = {{Dark energy or modified gravity? An effective field theory approach}},
	volume = {08},
	year = {2013}}

@article{Gleyzes:2013ooa,
	archiveprefix = {arXiv},
	author = {Gleyzes, Jerome and Langlois, David and Piazza, Federico and Vernizzi, Filippo},
	doi = {10.1088/1475-7516/2013/08/025},
	eprint = {1304.4840},
	journal = {JCAP},
	pages = {025},
	primaryclass = {hep-th},
	title = {{Essential Building Blocks of Dark Energy}},
	volume = {08},
	year = {2013}}

@article{Gleyzes:2014rba,
	archiveprefix = {arXiv},
	author = {Gleyzes, J\'er\^ome and Langlois, David and Vernizzi, Filippo},
	doi = {10.1142/S021827181443010X},
	eprint = {1411.3712},
	journal = {Int. J. Mod. Phys. D},
	number = {13},
	pages = {1443010},
	primaryclass = {hep-th},
	title = {{A unifying description of dark energy}},
	volume = {23},
	year = {2015}}

@article{Aoki:2021wew,
	archiveprefix = {arXiv},
	author = {Aoki, Katsuki and Gorji, Mohammad Ali and Mukohyama, Shinji and Takahashi, Kazufumi},
	doi = {10.1088/1475-7516/2022/01/059},
	eprint = {2111.08119},
	journal = {JCAP},
	number = {01},
	pages = {059},
	primaryclass = {hep-th},
	reportnumber = {YITP-21-132, IPMU21-0079},
	title = {{The effective field theory of vector-tensor theories}},
	volume = {01},
	year = {2022}}

@article{Mukohyama:2022enj,
	archiveprefix = {arXiv},
	author = {Mukohyama, Shinji and Yingcharoenrat, Vicharit},
	doi = {10.1088/1475-7516/2022/09/010},
	eprint = {2204.00228},
	journal = {JCAP},
	pages = {010},
	primaryclass = {hep-th},
	reportnumber = {YITP-22-27, IPMU22-0012},
	title = {{Effective field theory of black hole perturbations with timelike scalar profile: formulation}},
	volume = {09},
	year = {2022}}

@article{Khoury:2022zor,
	archiveprefix = {arXiv},
	author = {Khoury, Justin and Noumi, Toshifumi and Trodden, Mark and Wong, Sam S. C.},
	doi = {10.1088/1475-7516/2023/04/035},
	eprint = {2208.02823},
	journal = {JCAP},
	pages = {035},
	primaryclass = {hep-th},
	title = {{Stability of hairy black holes in shift-symmetric scalar-tensor theories via the effective field theory approach}},
	volume = {04},
	year = {2023}}

@article{Mukohyama:2022skk,
	archiveprefix = {arXiv},
	author = {Mukohyama, Shinji and Takahashi, Kazufumi and Yingcharoenrat, Vicharit},
	doi = {10.1088/1475-7516/2022/10/050},
	eprint = {2208.02943},
	journal = {JCAP},
	pages = {050},
	primaryclass = {gr-qc},
	reportnumber = {YITP-22-78, IPMU22-0039},
	title = {{Generalized Regge-Wheeler equation from Effective Field Theory of black hole perturbations with a timelike scalar profile}},
	volume = {10},
	year = {2022}}

@article{Mukohyama:2023xyf,
	archiveprefix = {arXiv},
	author = {Mukohyama, Shinji and Takahashi, Kazufumi and Tomikawa, Keitaro and Yingcharoenrat, Vicharit},
	doi = {10.1088/1475-7516/2023/07/050},
	eprint = {2304.14304},
	journal = {JCAP},
	pages = {050},
	primaryclass = {gr-qc},
	reportnumber = {YITP-23-45, IPMU23-0007, RUP-23-8},
	title = {{Quasinormal modes from EFT of black hole perturbations with timelike scalar profile}},
	volume = {07},
	year = {2023}}

@article{Langlois:2018dxi,
	archiveprefix = {arXiv},
	author = {Langlois, David},
	doi = {10.1142/S0218271819420069},
	eprint = {1811.06271},
	journal = {Int. J. Mod. Phys. D},
	number = {05},
	pages = {1942006},
	primaryclass = {gr-qc},
	title = {{Dark energy and modified gravity in degenerate higher-order scalar\textendash{}tensor (DHOST) theories: A review}},
	volume = {28},
	year = {2019}}

@article{Motohashi:2019ymr,
	archiveprefix = {arXiv},
	author = {Motohashi, Hayato and Mukohyama, Shinji},
	doi = {10.1088/1475-7516/2020/01/030},
	eprint = {1912.00378},
	journal = {JCAP},
	pages = {030},
	primaryclass = {gr-qc},
	reportnumber = {YITP-19-98, IPMU19-0156},
	title = {{Weakly-coupled stealth solution in scordatura degenerate theory}},
	volume = {01},
	year = {2020}}

@article{Takahashi:2021bml,
	archiveprefix = {arXiv},
	author = {Takahashi, Kazufumi and Motohashi, Hayato},
	doi = {10.1088/1475-7516/2021/08/013},
	eprint = {2106.07128},
	journal = {JCAP},
	pages = {013},
	primaryclass = {gr-qc},
	reportnumber = {YITP-21-38},
	title = {{Black hole perturbations in DHOST theories: master variables, gradient instability, and strong coupling}},
	volume = {08},
	year = {2021}}

@article{Dima:2017pwp,
	archiveprefix = {arXiv},
	author = {Dima, Alexandru and Vernizzi, Filippo},
	doi = {10.1103/PhysRevD.97.101302},
	eprint = {1712.04731},
	journal = {Phys. Rev.},
	number = {10},
	pages = {101302},
	primaryclass = {gr-qc},
	slaccitation = {%%CITATION = ARXIV:1712.04731;%%},
	title = {{Vainshtein Screening in Scalar-Tensor Theories before and after GW170817: Constraints on Theories beyond Horndeski}},
	volume = {D97},
	year = {2018}}

@article{Langlois:2017dyl,
	archiveprefix = {arXiv},
	author = {Langlois, David and Saito, Ryo and Yamauchi, Daisuke and Noui, Karim},
	doi = {10.1103/PhysRevD.97.061501},
	eprint = {1711.07403},
	journal = {Phys. Rev.},
	number = {6},
	pages = {061501},
	primaryclass = {gr-qc},
	slaccitation = {%%CITATION = ARXIV:1711.07403;%%},
	title = {{Scalar-tensor theories and modified gravity in the wake of GW170817}},
	volume = {D97},
	year = {2018}}

@article{Crisostomi:2017lbg,
	archiveprefix = {arXiv},
	author = {Crisostomi, Marco and Koyama, Kazuya},
	doi = {10.1103/PhysRevD.97.021301},
	eprint = {1711.06661},
	journal = {Phys. Rev.},
	number = {2},
	pages = {021301},
	primaryclass = {astro-ph.CO},
	slaccitation = {%%CITATION = ARXIV:1711.06661;%%},
	title = {{Vainshtein mechanism after GW170817}},
	volume = {D97},
	year = {2018}}

@article{Cusin:2017mzw,
	archiveprefix = {arXiv},
	author = {Cusin, Giulia and Lewandowski, Matthew and Vernizzi, Filippo},
	doi = {10.1088/1475-7516/2018/04/061},
	eprint = {1712.02782},
	journal = {JCAP},
	number = {04},
	pages = {061},
	primaryclass = {astro-ph.CO},
	slaccitation = {%%CITATION = ARXIV:1712.02782;%%},
	title = {{Nonlinear Effective Theory of Dark Energy}},
	volume = {1804},
	year = {2018}}

@article{Creminelli:2017sry,
	archiveprefix = {arXiv},
	author = {Creminelli, Paolo and Vernizzi, Filippo},
	doi = {10.1103/PhysRevLett.119.251302},
	eprint = {1710.05877},
	journal = {Phys. Rev. Lett.},
	number = {25},
	pages = {251302},
	primaryclass = {astro-ph.CO},
	slaccitation = {%%CITATION = ARXIV:1710.05877;%%},
	title = {{Dark Energy after GW170817 and GRB170817A}},
	volume = {119},
	year = {2017}}

@article{Babichev:2013usa,
	archiveprefix = {arXiv},
	author = {Babichev, Eugeny and Deffayet, C{\'e}dric},
	doi = {10.1088/0264-9381/30/18/184001},
	eprint = {1304.7240},
	journal = {Class. Quant. Grav.},
	pages = {184001},
	primaryclass = {gr-qc},
	reportnumber = {LPT-ORSAY-13-45},
	slaccitation = {%%CITATION = ARXIV:1304.7240;%%},
	title = {{An introduction to the Vainshtein mechanism}},
	volume = {30},
	year = {2013}}

@article{Vainshtein:1972sx,
	author = {Vainshtein, A. I.},
	doi = {10.1016/0370-2693(72)90147-5},
	journal = {Phys. Lett.},
	pages = {393-394},
	slaccitation = {%%CITATION = PHLTA,39B,393;%%},
	title = {{To the problem of nonvanishing gravitation mass}},
	volume = {39B},
	year = {1972}}

@article{BenAchour:2016fzp,
	archiveprefix = {arXiv},
	author = {Ben Achour, Jibril and Crisostomi, Marco and Koyama, Kazuya and Langlois, David and Noui, Karim and Tasinato, Gianmassimo},
	doi = {10.1007/JHEP12(2016)100},
	eprint = {1608.08135},
	journal = {JHEP},
	pages = {100},
	primaryclass = {hep-th},
	slaccitation = {%%CITATION = ARXIV:1608.08135;%%},
	title = {{Degenerate higher order scalar-tensor theories beyond Horndeski up to cubic order}},
	volume = {12},
	year = {2016}}

@article{Babichev:2016jom,
	archiveprefix = {arXiv},
	author = {Babichev, Eugeny and Koyama, Kazuya and Langlois, David and Saito, Ryo and Sakstein, Jeremy},
	doi = {10.1088/0264-9381/33/23/235014},
	eprint = {1606.06627},
	journal = {Class. Quant. Grav.},
	number = {23},
	pages = {235014},
	primaryclass = {gr-qc},
	reportnumber = {YITP-16-76, LPT-ORSAY-16-46},
	slaccitation = {%%CITATION = ARXIV:1606.06627;%%},
	title = {{Relativistic Stars in Beyond Horndeski Theories}},
	volume = {33},
	year = {2016}}

@article{Gleyzes:2014qga,
	archiveprefix = {arXiv},
	author = {Gleyzes, J{\'e}r{\^o}me and Langlois, David and Piazza, Federico and Vernizzi, Filippo},
	doi = {10.1088/1475-7516/2015/02/018},
	eprint = {1408.1952},
	journal = {JCAP},
	pages = {018},
	primaryclass = {astro-ph.CO},
	slaccitation = {%%CITATION = ARXIV:1408.1952;%%},
	title = {{Exploring gravitational theories beyond Horndeski}},
	volume = {1502},
	year = {2015}}

@article{Crisostomi:2016czh,
	archiveprefix = {arXiv},
	author = {Crisostomi, Marco and Koyama, Kazuya and Tasinato, Gianmassimo},
	doi = {10.1088/1475-7516/2016/04/044},
	eprint = {1602.03119},
	journal = {JCAP},
	number = {04},
	pages = {044},
	primaryclass = {hep-th},
	slaccitation = {%%CITATION = ARXIV:1602.03119;%%},
	title = {{Extended Scalar-Tensor Theories of Gravity}},
	volume = {1604},
	year = {2016}}

@article{Kobayashi:2014ida,
	archiveprefix = {arXiv},
	author = {Kobayashi, Tsutomu and Watanabe, Yuki and Yamauchi, Daisuke},
	doi = {10.1103/PhysRevD.91.064013},
	eprint = {1411.4130},
	journal = {Phys. Rev.},
	number = {6},
	pages = {064013},
	primaryclass = {gr-qc},
	reportnumber = {RUP-14-15, RESCEU-47-14},
	slaccitation = {%%CITATION = ARXIV:1411.4130;%%},
	title = {{Breaking of Vainshtein screening in scalar-tensor theories beyond Horndeski}},
	volume = {D91},
	year = {2015}}

@article{Gleyzes:2015pma,
	archiveprefix = {arXiv},
	author = {Gleyzes, J{\'e}r{\^o}me and Langlois, David and Mancarella, Michele and Vernizzi, Filippo},
	doi = {10.1088/1475-7516/2015/08/054},
	eprint = {1504.05481},
	journal = {JCAP},
	number = {08},
	pages = {054},
	primaryclass = {astro-ph.CO},
	slaccitation = {%%CITATION = ARXIV:1504.05481;%%},
	title = {{Effective Theory of Interacting Dark Energy}},
	volume = {1508},
	year = {2015}}

@article{Piazza:2013coa,
	archiveprefix = {arXiv},
	author = {Piazza, Federico and Vernizzi, Filippo},
	doi = {10.1088/0264-9381/30/21/214007},
	eprint = {1307.4350},
	journal = {Class.Quant.Grav.},
	pages = {214007},
	slaccitation = {%%CITATION = ARXIV:1307.4350;%%},
	title = {{Effective Field Theory of Cosmological Perturbations}},
	volume = {30},
	year = {2013}}

@article{Creminelli:2006xe,
	archiveprefix = {arXiv},
	author = {Creminelli, Paolo and Luty, Markus A. and Nicolis, Alberto and Senatore, Leonardo},
	doi = {10.1088/1126-6708/2006/12/080},
	eprint = {hep-th/0606090},
	journal = {JHEP},
	pages = {080},
	primaryclass = {hep-th},
	reportnumber = {HUTP-06-A0019, MIT-CTP-3738, IC-2006-034},
	slaccitation = {%%CITATION = HEP-TH/0606090;%%},
	title = {{Starting the Universe: Stable Violation of the Null Energy Condition and Non-standard Cosmologies}},
	volume = {0612},
	year = {2006}}

@article{Bellini:2014fua,
	archiveprefix = {arXiv},
	author = {Bellini, Emilio and Sawicki, Ignacy},
	doi = {10.1088/1475-7516/2014/07/050},
	eprint = {1404.3713},
	journal = {JCAP},
	pages = {050},
	primaryclass = {astro-ph.CO},
	slaccitation = {%%CITATION = ARXIV:1404.3713;%%},
	title = {{Maximal freedom at minimum cost: linear large-scale structure in general modifications of gravity}},
	volume = {1407},
	year = {2014}}

@article{Babichev:2013cya,
	archiveprefix = {arXiv},
	author = {Babichev, Eugeny and Charmousis, Christos},
	doi = {10.1007/JHEP08(2014)106},
	eprint = {1312.3204},
	journal = {JHEP},
	pages = {106},
	primaryclass = {gr-qc},
	reportnumber = {LPT-ORSAY-13-105},
	title = {{Dressing a black hole with a time-dependent Galileon}},
	volume = {08},
	year = {2014}}

@article{deRham:2019gha,
	archiveprefix = {arXiv},
	author = {de Rham, Claudia and Zhang, Jun},
	doi = {10.1103/PhysRevD.100.124023},
	eprint = {1907.00699},
	journal = {Phys. Rev. D},
	number = {12},
	pages = {124023},
	primaryclass = {hep-th},
	reportnumber = {Imperial/TP/2019/CdR/03},
	title = {{Perturbations of stealth black holes in degenerate higher-order scalar-tensor theories}},
	volume = {100},
	year = {2019}}

@article{Finelli:2018upr,
	archiveprefix = {arXiv},
	author = {Finelli, Bernardo and Goon, Garrett and Pajer, Enrico and Santoni, Luca},
	doi = {10.1088/1475-7516/2018/05/060},
	eprint = {1802.01580},
	journal = {JCAP},
	pages = {060},
	primaryclass = {hep-th},
	title = {{The Effective Theory of Shift-Symmetric Cosmologies}},
	volume = {05},
	year = {2018}}

@article{Kobayashi:2019hrl,
    author = "Kobayashi, Tsutomu",
    title = "{Horndeski theory and beyond: a review}",
    eprint = "1901.07183",
    archivePrefix = "arXiv",
    primaryClass = "gr-qc",
    reportNumber = "RUP-19-3",
    doi = "10.1088/1361-6633/ab2429",
    journal = "Rept. Prog. Phys.",
    volume = "82",
    number = "8",
    pages = "086901",
    year = "2019"
}

@article{Barura:2024uog,
    author = "Barura, Chams Gharib Ali and Kobayashi, Hajime and Mukohyama, Shinji and Oshita, Naritaka and Takahashi, Kazufumi and Yingcharoenrat, Vicharit",
    title = "{Tidal Love numbers from EFT of black hole perturbations with timelike scalar profile}",
    eprint = "2405.10813",
    archivePrefix = "arXiv",
    primaryClass = "gr-qc",
    reportNumber = "YITP-24-62, IPMU24-0018, RIKEN-iTHEMS-Report-24",
    doi = "10.1088/1475-7516/2024/09/001",
    journal = "JCAP",
    volume = "09",
    pages = "001",
    year = "2024"
}

@article{Koyama:2015vza,
    author = "Koyama, Kazuya",
    title = "{Cosmological Tests of Modified Gravity}",
    eprint = "1504.04623",
    archivePrefix = "arXiv",
    primaryClass = "astro-ph.CO",
    doi = "10.1088/0034-4885/79/4/046902",
    journal = "Rept. Prog. Phys.",
    volume = "79",
    number = "4",
    pages = "046902",
    year = "2016"
}

@article{Ferreira:2019xrr,
    author = "Ferreira, Pedro G.",
    title = "{Cosmological Tests of Gravity}",
    eprint = "1902.10503",
    archivePrefix = "arXiv",
    primaryClass = "astro-ph.CO",
    doi = "10.1146/annurev-astro-091918-104423",
    journal = "Ann. Rev. Astron. Astrophys.",
    volume = "57",
    pages = "335--374",
    year = "2019"
}

@article{Mukohyama:2025owu,
    author = "Mukohyama, Shinji and Takahashi, Kazufumi and Tomikawa, Keitaro and Yingcharoenrat, Vicharit",
    title = "{Spherical black hole perturbations in EFT of scalar-tensor gravity with timelike scalar profile}",
    eprint = "2503.00520",
    archivePrefix = "arXiv",
    primaryClass = "gr-qc",
    reportNumber = "YITP-25-30, IPMU25-0009",
    month = "3",
    year = "2025"
}

@article{Mukohyama:2024pqe,
    author = "Mukohyama, Shinji and Seraille, Emeric and Takahashi, Kazufumi and Yingcharoenrat, Vicharit",
    title = "{Bridging dark energy and black holes with EFT: frame transformation and gravitational wave speed}",
    eprint = "2407.15123",
    archivePrefix = "arXiv",
    primaryClass = "gr-qc",
    reportNumber = "YITP-24-86, IPMU24-0030",
    doi = "10.1088/1475-7516/2025/01/085",
    journal = "JCAP",
    volume = "01",
    pages = "085",
    year = "2025"
}

@article{Babichev:2009ee,
    author = "Babichev, E. and Deffayet, C. and Ziour, R.",
    title = "{k-Mouflage gravity}",
    eprint = "0905.2943",
    archivePrefix = "arXiv",
    primaryClass = "hep-th",
    doi = "10.1142/S0218271809016107",
    journal = "Int. J. Mod. Phys. D",
    volume = "18",
    pages = "2147--2154",
    year = "2009"
}

@article{Kobayashi:2025bdh,
    author = "Kobayashi, Tsutomu",
    title = "{Gravitomagnetic tidal response of relativistic stars in partially screened scalar-tensor theories}",
    eprint = "2501.10659",
    archivePrefix = "arXiv",
    primaryClass = "gr-qc",
    reportNumber = "RUP-25-1",
    doi = "10.1103/PhysRevD.111.084053",
    journal = "Phys. Rev. D",
    volume = "111",
    number = "8",
    pages = "084053",
    year = "2025"
}

@article{Kuntz:2019plo,
    author = "Kuntz, Adrien",
    title = "{Two-body potential of Vainshtein screened theories}",
    eprint = "1905.07340",
    archivePrefix = "arXiv",
    primaryClass = "gr-qc",
    doi = "10.1103/PhysRevD.100.024024",
    journal = "Phys. Rev. D",
    volume = "100",
    number = "2",
    pages = "024024",
    year = "2019"
}

@article{terHaar:2020xxb,
    author = "ter Haar, Lotte and Bezares, Miguel and Crisostomi, Marco and Barausse, Enrico and Palenzuela, Carlos",
    title = "{Dynamics of Screening in Modified Gravity}",
    eprint = "2009.03354",
    archivePrefix = "arXiv",
    primaryClass = "gr-qc",
    doi = "10.1103/PhysRevLett.126.091102",
    journal = "Phys. Rev. Lett.",
    volume = "126",
    pages = "091102",
    year = "2021"
}

@article{Cayuso:2024ppe,
    author = "Cayuso, Ramiro and Kuntz, Adrien and Bezares, Miguel and Barausse, Enrico",
    title = "{Scalar emission from neutron star-black hole binaries in scalar-tensor theories with kinetic screening}",
    eprint = "2410.16367",
    archivePrefix = "arXiv",
    primaryClass = "gr-qc",
    doi = "10.1103/PhysRevD.110.104071",
    journal = "Phys. Rev. D",
    volume = "110",
    number = "10",
    pages = "104071",
    year = "2024"
}

@article{Bezares:2021yek,
    author = "Bezares, Miguel and ter Haar, Lotte and Crisostomi, Marco and Barausse, Enrico and Palenzuela, Carlos",
    title = "{Kinetic screening in nonlinear stellar oscillations and gravitational collapse}",
    eprint = "2105.13992",
    archivePrefix = "arXiv",
    primaryClass = "gr-qc",
    doi = "10.1103/PhysRevD.104.044022",
    journal = "Phys. Rev. D",
    volume = "104",
    number = "4",
    pages = "044022",
    year = "2021"
}

@article{Shibata:2022gec,
    author = "Shibata, Masaru and Traykova, Dina",
    title = "{Properties of scalar wave emission in a scalar-tensor theory with kinetic screening}",
    eprint = "2210.12139",
    archivePrefix = "arXiv",
    primaryClass = "gr-qc",
    doi = "10.1103/PhysRevD.107.044068",
    journal = "Phys. Rev. D",
    volume = "107",
    number = "4",
    pages = "044068",
    year = "2023"
}

@article{Lara:2022gof,
    author = "Lara, Guillermo and Bezares, Miguel and Crisostomi, Marco and Barausse, Enrico",
    title = "{Robustness of kinetic screening against matter coupling}",
    eprint = "2207.03437",
    archivePrefix = "arXiv",
    primaryClass = "gr-qc",
    doi = "10.1103/PhysRevD.107.044019",
    journal = "Phys. Rev. D",
    volume = "107",
    number = "4",
    pages = "044019",
    year = "2023"
}

@article{Boskovic:2023dqk,
    author = "Bo{\v{s}}kovi{\'c}, Mateja and Barausse, Enrico",
    title = "{Two-body problem in theories with kinetic screening}",
    eprint = "2305.07725",
    archivePrefix = "arXiv",
    primaryClass = "gr-qc",
    doi = "10.1103/PhysRevD.108.064033",
    journal = "Phys. Rev. D",
    volume = "108",
    number = "6",
    pages = "064033",
    year = "2023"
}

@article{Brax:2014gra,
    author = "Brax, Philippe and Valageas, Patrick",
    title = "{Small-scale Nonlinear Dynamics of K-mouflage Theories}",
    eprint = "1408.0969",
    archivePrefix = "arXiv",
    primaryClass = "astro-ph.CO",
    doi = "10.1103/PhysRevD.90.123521",
    journal = "Phys. Rev. D",
    volume = "90",
    number = "12",
    pages = "123521",
    year = "2014"
}

@article{Brax:2012jr,
    author = "Brax, Philippe and Burrage, Clare and Davis, Anne-Christine",
    title = "{Screening fifth forces in k-essence and DBI models}",
    eprint = "1209.1293",
    archivePrefix = "arXiv",
    primaryClass = "hep-th",
    doi = "10.1088/1475-7516/2013/01/020",
    journal = "JCAP",
    volume = "01",
    pages = "020",
    year = "2013"
}

@article{Crisostomi:2019yfo,
    author = "Crisostomi, Marco and Lewandowski, Matthew and Vernizzi, Filippo",
    title = "{Vainshtein regime in scalar-tensor gravity: Constraints on degenerate higher-order scalar-tensor theories}",
    eprint = "1903.11591",
    archivePrefix = "arXiv",
    primaryClass = "gr-qc",
    doi = "10.1103/PhysRevD.100.024025",
    journal = "Phys. Rev. D",
    volume = "100",
    number = "2",
    pages = "024025",
    year = "2019"
}

@article{Ogawa:2019gjc,
    author = "Ogawa, Hiromu and Kobayashi, Tsutomu and Koyama, Kazuya",
    title = "{Relativistic stars in a cubic Galileon Universe}",
    eprint = "1911.01669",
    archivePrefix = "arXiv",
    primaryClass = "gr-qc",
    reportNumber = "RUP-19-29",
    doi = "10.1103/PhysRevD.101.024026",
    journal = "Phys. Rev. D",
    volume = "101",
    number = "2",
    pages = "024026",
    year = "2020"
}

@article{Saito:2024xdx,
    author = "Saito, Jin and Yao, Zhibang and Kobayashi, Tsutomu",
    title = "{PPN meets EFT of dark energy: post-Newtonian approximation in higher-order scalar-tensor theories}",
    eprint = "2402.10459",
    archivePrefix = "arXiv",
    primaryClass = "gr-qc",
    reportNumber = "RUP-24-3",
    doi = "10.1088/1475-7516/2024/06/040",
    journal = "JCAP",
    volume = "06",
    pages = "040",
    year = "2024"
}

@article{Kol:2007bc,
    author = "Kol, Barak and Smolkin, Michael",
    title = "{Non-Relativistic Gravitation: From Newton to Einstein and Back}",
    eprint = "0712.4116",
    archivePrefix = "arXiv",
    primaryClass = "hep-th",
    doi = "10.1088/0264-9381/25/14/145011",
    journal = "Class. Quant. Grav.",
    volume = "25",
    pages = "145011",
    year = "2008"
}

@article{Kol:2007rx,
    author = "Kol, Barak and Smolkin, Michael",
    title = "{Classical Effective Field Theory and Caged Black Holes}",
    eprint = "0712.2822",
    archivePrefix = "arXiv",
    primaryClass = "hep-th",
    doi = "10.1103/PhysRevD.77.064033",
    journal = "Phys. Rev. D",
    volume = "77",
    pages = "064033",
    year = "2008"
}

@article{Lin:2013tua,
    author = "Lin, Kai and Mukohyama, Shinji and Wang, Anzhong and Zhu, Tao",
    title = "{Post-Newtonian approximations in the Ho{\v{r}}ava-Lifshitz gravity with extra U(1) symmetry}",
    eprint = "1310.6666",
    archivePrefix = "arXiv",
    primaryClass = "hep-ph",
    reportNumber = "IPMU13-0207",
    doi = "10.1103/PhysRevD.89.084022",
    journal = "Phys. Rev. D",
    volume = "89",
    number = "8",
    pages = "084022",
    year = "2014"
}

@article{Kobayashi:2026mnz,
    author = "Kobayashi, Tsutomu and Takadera, Toshiki",
    title = "{Unscreened multipole moments of the fifth force in the EFT of dark energy}",
    eprint = "2607.09098",
    archivePrefix = "arXiv",
    primaryClass = "gr-qc",
    reportNumber = "RUP-26-15",
    month = "7",
    year = "2026"
}

@article{Mukohyama:2025jzk,
    author = "Mukohyama, Shinji and Seraille, Emeric and Takahashi, Kazufumi and Yingcharoenrat, Vicharit",
    title = "{Effective field theory of perturbations on arbitrary black hole backgrounds with spacelike scalar profile}",
    eprint = "2507.02066",
    archivePrefix = "arXiv",
    primaryClass = "gr-qc",
    reportNumber = "YITP-25-98, IPMU25-0036",
    doi = "10.1007/JHEP10(2025)128",
    journal = "JHEP",
    volume = "10",
    pages = "128",
    year = "2025"
}

@article{LIGOScientific:2025rid,
    author = "Abac, A. G. and others",
    collaboration = "LIGO Scientific, Virgo, KAGRA",
    title = "{GW250114: Testing Hawking{\textquoteright}s Area Law and the Kerr Nature of Black Holes}",
    eprint = "2509.08054",
    archivePrefix = "arXiv",
    primaryClass = "gr-qc",
    reportNumber = "LIGO-P2500421",
    doi = "10.1103/kw5g-d732",
    journal = "Phys. Rev. Lett.",
    volume = "135",
    number = "11",
    pages = "111403",
    year = "2025"
}

@article{LIGOScientific:2021qlt,
    author = "Abbott, R. and others",
    collaboration = "LIGO Scientific, KAGRA, VIRGO",
    title = "{Observation of Gravitational Waves from Two Neutron Star{\textendash}Black Hole Coalescences}",
    eprint = "2106.15163",
    archivePrefix = "arXiv",
    primaryClass = "astro-ph.HE",
    reportNumber = "LIGO Document P2000357",
    doi = "10.3847/2041-8213/ac082e",
    journal = "Astrophys. J. Lett.",
    volume = "915",
    number = "1",
    pages = "L5",
    year = "2021"
}

@article{LIGOScientific:2026wfs,
    author = "Abac, A. G. and others",
    collaboration = "LIGO Scientific, VIRGO, KAGRA",
    title = "{GWTC-5.0: Observations from the Second Part of the Fourth LIGO-Virgo-KAGRA Observing Run and Updates to the Gravitational-Wave Transient Catalog}",
    eprint = "2605.27225",
    archivePrefix = "arXiv",
    primaryClass = "gr-qc",
    reportNumber = "LIGO-P2600152",
    month = "5",
    year = "2026"
}

@article{LIGOScientific:2025brd,
    author = "Abac, A. G. and others",
    collaboration = "LIGO Scientific, Virgo, KAGRA",
    title = "{GW241011 and GW241110: Exploring Binary Formation and Fundamental Physics with Asymmetric, High-spin Black Hole Coalescences}",
    eprint = "2510.26931",
    archivePrefix = "arXiv",
    primaryClass = "astro-ph.HE",
    reportNumber = "LIGO-P2500402",
    doi = "10.3847/2041-8213/ae0d54",
    journal = "Astrophys. J. Lett.",
    volume = "993",
    number = "1",
    pages = "L21",
    year = "2025"
}

@article{Endlich:2012pz,
    author = "Endlich, Solomon and Nicolis, Alberto and Wang, Junpu",
    title = "{Solid Inflation}",
    eprint = "1210.0569",
    archivePrefix = "arXiv",
    primaryClass = "hep-th",
    doi = "10.1088/1475-7516/2013/10/011",
    journal = "JCAP",
    volume = "10",
    pages = "011",
    year = "2013"
}

@article{Khoury:2003aq,
    author = "Khoury, Justin and Weltman, Amanda",
    title = "{Chameleon fields: Awaiting surprises for tests of gravity in space}",
    eprint = "astro-ph/0309300",
    archivePrefix = "arXiv",
    doi = "10.1103/PhysRevLett.93.171104",
    journal = "Phys. Rev. Lett.",
    volume = "93",
    pages = "171104",
    year = "2004"
}

@article{Hirano:2019scf,
    author = "Hirano, Shin'ichi and Kobayashi, Tsutomu and Yamauchi, Daisuke",
    title = "{Screening mechanism in degenerate higher-order scalar-tensor theories evading gravitational wave constraints}",
    eprint = "1903.08399",
    archivePrefix = "arXiv",
    primaryClass = "gr-qc",
    reportNumber = "RUP-19-8",
    doi = "10.1103/PhysRevD.99.104073",
    journal = "Phys. Rev. D",
    volume = "99",
    number = "10",
    pages = "104073",
    year = "2019"
}

@article{Renevey:2020tvr,
    author = "Renevey, Cyril and Kennedy, Joe and Lombriser, Lucas",
    title = "{Parameterised post-Newtonian formalism for the effective field theory of dark energy via screened reconstructed Horndeski theories}",
    eprint = "2006.09910",
    archivePrefix = "arXiv",
    primaryClass = "gr-qc",
    doi = "10.1088/1475-7516/2020/12/032",
    journal = "JCAP",
    volume = "12",
    pages = "032",
    year = "2020"
}

@article{Takadera:2025oyf,
    author = "Takadera, Toshiki and Hiramatsu, Takashi and Kobayashi, Tsutomu",
    title = "{Spherical collapse in DHOST theories and EFT of dark energy}",
    eprint = "2504.12656",
    archivePrefix = "arXiv",
    primaryClass = "astro-ph.CO",
    reportNumber = "RUP-25-9",
    doi = "10.1088/1475-7516/2025/07/006",
    journal = "JCAP",
    volume = "07",
    pages = "006",
    year = "2025"
}

\end{document}